\IfFileExists{revtex4-2.cls}{%
  \documentclass[aps,prl,twocolumn,superscriptaddress,nofootinbib,longbibliography,floatfix]{revtex4-2}%
  \newif\ifrevtex\revtextrue
}{%
  \documentclass[twocolumn,10pt,letterpaper]{article}%
  \newif\ifrevtex\revtexfalse
}

\usepackage{amsmath,amssymb,mathtools}
\usepackage{bm}
\usepackage{microtype}
\usepackage{xcolor}
\usepackage{booktabs}
\usepackage{float}
\usepackage{graphicx}
\usepackage{tikz}
\usetikzlibrary{arrows.meta,positioning,calc}
\definecolor{linkblue}{rgb}{0,0,0.55}

\ifrevtex
\else
  \usepackage[letterpaper,textwidth=7.05in,textheight=9.3in,columnsep=0.25in,headsep=0pt,headheight=0pt]{geometry}
  \usepackage[numbers,sort&compress]{natbib}
  \usepackage{titlesec}
  \titleformat{\section}{\centering\normalsize\bfseries}{\thesection.}{0.6em}{}
  \titleformat{\subsection}{\centering\normalsize\bfseries}{\thesubsection.}{0.6em}{}
  \titlespacing*{\section}{0pt}{14pt plus 2pt minus 2pt}{8pt}
  \titlespacing*{\subsection}{0pt}{10pt plus 2pt minus 2pt}{6pt}
  \makeatletter
  \def\@affiliation{}
  \newcommand{\affiliation}[1]{\gdef\@affiliation{#1}}
  \def\@email{}
  \newcommand{\email}[1]{\gdef\@email{#1}}
  \newsavebox{\absbox}
  \renewenvironment{abstract}{\global\setbox\absbox\vbox\bgroup\hsize=0.84\textwidth\small\noindent\ignorespaces}{\par\egroup}
  \renewcommand{\maketitle}{%
    \twocolumn[%
      \begin{@twocolumnfalse}
        \begin{center}
          {\large\bfseries\@title\par}\vskip 10pt
          {\normalsize\@author\par}\vskip 3pt
          {\small\itshape\@affiliation\par}\vskip 2pt
          {\small Electronic address: \texttt{\@email}\par}\vskip 6pt
          {\small(Dated: \@date)\par}\vskip 9pt
          \usebox{\absbox}\par
        \end{center}
        \vskip 12pt
      \end{@twocolumnfalse}]%
  }
  \makeatother
  \newenvironment{acknowledgments}{\par\medskip\noindent\textit{Acknowledgments.---}\ignorespaces}{\par}
\fi

\usepackage[colorlinks=true,linkcolor=linkblue,citecolor=linkblue,urlcolor=linkblue]{hyperref}

\newcommand{\C}{\mathbb{C}}

\newcommand{\Z}{\mathbb{Z}}
\newcommand{\Q}{\mathbb{Q}}
\newcommand{\tr}{\operatorname{Tr}}
\newcommand{\id}{\mathrm{id}}
\newcommand{\rank}{\operatorname{rank}}
\newcommand{\SR}{\operatorname{SR}}
\newcommand{\SN}{\operatorname{SN}}
\newcommand{\supp}{\operatorname{supp}}
\newcommand{\diag}{\operatorname{diag}}
\newcommand{\ran}{\operatorname{ran}}
\newcommand{\PT}{\Gamma}
\newcommand{\Fd}{F_d}
\newcommand{\cZ}{\mathcal{Z}_{\mathrm{cert}}}
\newcommand{\cC}{\mathcal{C}}
\newcommand{\cS}{\mathcal{S}}
\newcommand{\cL}{\mathcal{L}}
\newcommand{\cM}{\mathcal{M}}
\newcommand{\cN}{\mathcal{N}}
\newcommand{\cA}{\mathcal{A}}
\newcommand{\cR}{\mathcal{R}}
\newcommand{\cT}{\mathcal{T}}
\newcommand{\cD}{\mathcal{D}}
\newcommand{\cE}{\mathcal{E}}

\newcommand{\cW}{\mathcal{W}}
\newcommand{\cB}{\mathcal{B}}
\newcommand{\cP}{\mathcal{P}}

\newcommand{\cF}{\mathcal{F}}
\newcommand{\cV}{\mathcal{V}}
\newcommand{\ED}{E_D}
\newcommand{\KD}{K_D}
\newcommand{\EC}{E_C}
\newcommand{\Qtw}{Q^{\leftrightarrow}}
\newcommand{\Ptw}{P^{\leftrightarrow}}
\newcommand{\seed}{\rho_\ast}
\newcommand{\norm}[1]{\lVert #1\rVert}
\newcommand{\ket}[1]{|#1\rangle}
\newcommand{\bra}[1]{\langle #1|}
\newcommand{\braket}[2]{\langle #1|#2\rangle}
\newcommand{\ketbra}[2]{|#1\rangle\!\langle #2|}
\newcommand{\abs}[1]{\lvert #1\rvert}
\newcommand{\hb}{h_2}
\DeclareMathOperator{\CP}{CP}
\DeclareMathOperator{\SEP}{SEP}

\DeclareMathOperator{\vect}{vec}

\newcommand{\heading}[1]{\par\medskip\noindent\textit{#1.---}}

\newtheorem{theorem}{Theorem}
\newtheorem{lemma}{Lemma}
\newtheorem{proposition}{Proposition}
\newtheorem{corollary}{Corollary}
\newtheorem{definition}{Definition}
\newtheorem{conjecture}{Conjecture}
\newtheorem{problem}{Open Problem}
\newtheorem{remark}{Remark}
\newcommand{\qedsymbol}{\ensuremath{\square}}
\ifcsname proof\endcsname\else
\newenvironment{proof}[1][Proof]{\par\noindent{\itshape #1.}\hspace{0.5em}\ignorespaces}%
  {\leavevmode\unskip\penalty9999\hbox{}\nobreak\hfill\quad\hbox{\qedsymbol}\par\medskip}
\fi
\newenvironment{restate}[1]{\par\medskip\noindent\textbf{#1.}\hspace{0.5em}\itshape\ignorespaces}{\par\medskip}

\newcommand{\SMstart}{%
  \clearpage
  \ifrevtex\onecolumngrid\else\onecolumn\fi
  \setcounter{secnumdepth}{2} 
  \setcounter{section}{0}
  \renewcommand{\thesection}{S\arabic{section}}
  \renewcommand{\thesubsection}{S\arabic{section}.\arabic{subsection}}
  \setcounter{equation}{0}
  \renewcommand{\theequation}{S\arabic{equation}}
\setcounter{theorem}{0}
\renewcommand{\thetheorem}{S\arabic{theorem}}

\setcounter{lemma}{0}
\renewcommand{\thelemma}{S\arabic{lemma}}

\setcounter{proposition}{0}
\renewcommand{\theproposition}{S\arabic{proposition}}

\setcounter{corollary}{0}
\renewcommand{\thecorollary}{S\arabic{corollary}}

\setcounter{definition}{0}
\renewcommand{\thedefinition}{S\arabic{definition}}

\setcounter{conjecture}{0}
\renewcommand{\theconjecture}{S\arabic{conjecture}}

\setcounter{problem}{0}
\renewcommand{\theproblem}{S\arabic{problem}}

\setcounter{remark}{0}
\renewcommand{\theremark}{S\arabic{remark}}

\def\theHtheorem{SM.\arabic{theorem}}
\def\theHlemma{SM.\arabic{lemma}}
\def\theHproposition{SM.\arabic{proposition}}
\def\theHcorollary{SM.\arabic{corollary}}
\def\theHdefinition{SM.\arabic{definition}}
\def\theHconjecture{SM.\arabic{conjecture}}
\def\theHproblem{SM.\arabic{problem}}
\def\theHremark{SM.\arabic{remark}}
  \setcounter{figure}{0}
  \renewcommand{\thefigure}{S\arabic{figure}}
  \setcounter{table}{0}
  \renewcommand{\thetable}{S\arabic{table}}
}
\begin{document}

\title{The composition of any two PPT channels is key breaking}

\author{Siddhartha Das}
\email{das.seed@iiit.ac.in}
\affiliation{Centre for Quantum Science and Technology (CQST) and Center for Security, Theory and Algorithmic Research (CSTAR), International Institute of Information Technology, Hyderabad, Gachibowli, Telangana 500032, India}

\author{Stefan B\"{a}uml}
\email{stefan.baeuml@fu-berlin.de}
\affiliation{Dahlem Center for Complex Quantum Systems, Freie Universit{\"a}t Berlin, 14195 Berlin, Germany}

\author{Karol Horodecki}
\email{karol.horodecki@ug.edu.pl}
\affiliation{Institute of Informatics, National Quantum Information Centre, Faculty of Mathematics, Physics and Informatics, University of Gda\'{n}sk, Wita Stwosza 57, 80-308 Gda\'{n}sk, Poland}

\begin{abstract}
The PPT-squared conjecture, which asserted that the composition
of two positive-partial-transpose (PPT) channels is entanglement
breaking, was recently refuted. We settle its key-breaking
formulation in all finite dimensions: the composition of any
two PPT channels has zero secret-key-agreement capacity even
with unlimited two-way public communication. An explicit
certificate yields an exponential strong converse, although
the composed channel may have an entangled Choi state.
We also establish robust superactivation of two-way quantum
capacity among antidegradable channels. For any prescribed finite number of channel uses, we construct a four-dimensional negative-partial-transpose channel with uniformly positive private information for which no adaptive entanglement distillation protocol can succeed within that limit.
\end{abstract}

\maketitle

\heading{Introduction}
Bound entanglement, entanglement that cannot be distilled into singlets by local operations and classical communication (LOCC), was discovered in 1998 for states with a positive partial transpose (PPT)~\cite{HHH98}, and whether it also exists for states with a negative partial transpose (NPT) became one of the longest-standing open questions of quantum information theory~\cite{DSSTT00,DCLB00,HRZ22}. Faisal has now answered it~\cite{Faisal26}: the Werner state
\begin{equation}\label{eq:seed}
\seed=\frac{23\,I_{64}-3F_8}{1448}\quad\text{on }\C^8\otimes\C^8,
\end{equation}
with $F_8$ the swap operator, is NPT and undistillable. The proof is a finite rational certificate, and Blakaj, Horodecki, Poszwa, Theurer and Winczewski~\cite{Blakaj26} showed that the same certificate forbids distilling even secret key from $\seed$. Shortly before, OpenAI~\cite{OpenAI26} had refuted Christandl's PPT-squared conjecture~\cite{Christandl12}, which asserted that the composition of two PPT channels is always entanglement breaking, by exhibiting PPT maps on ten-dimensional systems whose composition has an entangled Choi matrix; and Blakaj, Theurer and Horodecki~\cite{BTH26} and He~\cite{He26} proved that an untrusted repeater holding one end of each of two PPT link states cannot help the endpoints distil key, strengthening the limitations of~\cite{BCHW15,CF17}.

\begin{figure}[t]
\centering
\begingroup
\def\PPTfigurewidth{\columnwidth}
\begingroup
\definecolor{pptInk}{RGB}{32,43,53}
\definecolor{pptBlue}{RGB}{47,91,132}
\definecolor{pptTeal}{RGB}{0,102,99}
\definecolor{pptGray}{RGB}{105,115,122}
\definecolor{pptSkin}{RGB}{250,229,211}
\definecolor{pptHair}{RGB}{78,57,47}
\resizebox{\PPTfigurewidth}{!}{%
\begin{tikzpicture}[
  x=1cm,y=1cm,
  font=\sffamily\fontsize{8}{9.5}\selectfont,
  text=pptInk,
  >={Latex[length=2.0mm,width=1.4mm]},
  quantum/.style={->,draw=pptInk,line width=0.75pt},
  channel/.style={
    draw=pptBlue,line width=0.85pt,fill=pptBlue!6,
    rounded corners=2pt,minimum width=14.5mm,
    minimum height=9mm,inner sep=1mm,align=center},
  person name/.style={
    font=\sffamily\bfseries\fontsize{8}{9.5}\selectfont,
    inner sep=0pt}
]
\path[use as bounding box] (0,-3.85) rectangle (8.45,1.30);

\draw[draw=pptBlue!55,fill=pptBlue!2,line width=0.6pt,
      rounded corners=3pt,dash pattern=on 2.3pt off 1.8pt]
  (1.60,-0.66) rectangle (6.85,0.70);
\node[font=\fontsize{10}{11.5}\selectfont] at (4.225,0.99)
  {$\mathcal N=\Psi\circ\Phi$};

\begin{scope}[shift={(0.50,0)},scale=0.90,
              draw=pptInk,line width=0.6pt,line cap=round,line join=round]
  \path[draw,fill=pptHair]
    (-0.29,0.77) .. controls (-0.48,0.65) and (-0.43,0.22) .. (-0.46,0.02)
    .. controls (-0.49,-0.13) and (-0.32,-0.16) .. (-0.20,-0.07)
    -- (0.23,-0.07)
    .. controls (0.39,-0.16) and (0.49,-0.10) .. (0.43,0.08)
    .. controls (0.46,0.43) and (0.43,0.72) .. (0.27,0.81)
    .. controls (0.09,0.93) and (-0.12,0.91) .. cycle;
  \path[draw,fill=pptBlue!28]
    (-0.44,-0.50) .. controls (-0.42,-0.22) and (-0.29,-0.15) .. (-0.14,-0.12)
    -- (0.14,-0.12)
    .. controls (0.29,-0.15) and (0.42,-0.22) .. (0.44,-0.50) -- cycle;
  \path[draw,fill=pptSkin]
    (-0.11,0.13) -- (-0.11,-0.12)
    .. controls (-0.07,-0.24) and (0.07,-0.24) .. (0.11,-0.12)
    -- (0.11,0.13) -- cycle;
  \path[draw,fill=pptSkin] (-0.30,0.40) ellipse (0.055 and 0.085);
  \path[draw,fill=pptSkin] (0.30,0.40) ellipse (0.055 and 0.085);
  \path[draw,fill=pptSkin] (0,0.43) ellipse (0.30 and 0.35);
  \path[draw,fill=pptHair]
    (-0.30,0.49) .. controls (-0.34,0.75) and (-0.13,0.87) .. (0.06,0.84)
    .. controls (0.29,0.85) and (0.39,0.66) .. (0.29,0.49)
    .. controls (0.17,0.53) and (0.12,0.66) .. (0.02,0.71)
    .. controls (-0.06,0.58) and (-0.17,0.53) .. cycle;
  \fill[pptInk] (-0.11,0.41) circle (0.020);
  \fill[pptInk] (0.11,0.41) circle (0.020);
  \draw[line width=0.4pt] (0,0.36) -- (-0.025,0.29) -- (0.02,0.29);
  \fill[red!18!pptSkin] (-0.19,0.30) ellipse (0.043 and 0.023);
  \fill[red!18!pptSkin] (0.19,0.30) ellipse (0.043 and 0.023);
  \draw (-0.10,0.23) .. controls (-0.04,0.17) and (0.04,0.17) .. (0.10,0.23);
  \draw[pptBlue,line width=0.5pt] (-0.29,-0.32) -- (-0.28,-0.50);
  \draw[pptBlue,line width=0.5pt] (0.29,-0.32) -- (0.28,-0.50);
\end{scope}
\node[person name] at (0.50,1.09) {Alice};
\coordinate (alice-quantum) at (1.02,0);
\coordinate (alice-public) at (0.50,-0.52);

\begin{scope}[shift={(7.95,0)},scale=0.90,
              draw=pptInk,line width=0.6pt,line cap=round,line join=round]
  \path[draw,fill=pptTeal!25]
    (-0.44,-0.50) .. controls (-0.42,-0.22) and (-0.29,-0.15) .. (-0.14,-0.12)
    -- (0.14,-0.12)
    .. controls (0.29,-0.15) and (0.42,-0.22) .. (0.44,-0.50) -- cycle;
  \path[draw,fill=pptSkin]
    (-0.11,0.13) -- (-0.11,-0.13) -- (0,-0.23)
    -- (0.11,-0.13) -- (0.11,0.13) -- cycle;
  \path[draw,fill=white] (-0.15,-0.12) -- (-0.04,-0.30)
    -- (0,-0.23) -- cycle;
  \path[draw,fill=white] (0.15,-0.12) -- (0.04,-0.30)
    -- (0,-0.23) -- cycle;
  \draw[pptTeal,line width=0.5pt] (0,-0.30) -- (0,-0.50);
  \path[draw,fill=pptSkin] (-0.31,0.40) ellipse (0.055 and 0.085);
  \path[draw,fill=pptSkin] (0.31,0.40) ellipse (0.055 and 0.085);
  \path[draw,fill=pptSkin] (0,0.43) ellipse (0.30 and 0.35);
  \path[draw,fill=pptInk]
    (-0.29,0.50) .. controls (-0.36,0.65) and (-0.31,0.77) .. (-0.18,0.78)
    -- (-0.27,0.87)
    .. controls (-0.14,0.92) and (-0.03,0.84) .. (0.03,0.84)
    .. controls (0.21,0.90) and (0.34,0.75) .. (0.31,0.58)
    -- (0.25,0.50)
    .. controls (0.20,0.62) and (0.16,0.65) .. (0.11,0.68)
    .. controls (-0.02,0.59) and (-0.14,0.60) .. (-0.24,0.57) -- cycle;
  \draw[line width=0.55pt] (-0.13,0.42) ellipse (0.105 and 0.087);
  \draw[line width=0.55pt] (0.13,0.42) ellipse (0.105 and 0.087);
  \draw[line width=0.55pt] (-0.025,0.43) -- (0.025,0.43);
  \draw[line width=0.55pt] (-0.235,0.45) -- (-0.29,0.47);
  \draw[line width=0.55pt] (0.235,0.45) -- (0.29,0.47);
  \fill[pptInk] (-0.13,0.42) circle (0.018);
  \fill[pptInk] (0.13,0.42) circle (0.018);
  \draw[line width=0.4pt] (0,0.36) -- (0.025,0.28) -- (-0.015,0.28);
  \draw (-0.10,0.22) .. controls (-0.04,0.16) and (0.04,0.16) .. (0.10,0.22);
  \draw[pptTeal,line width=0.5pt] (-0.29,-0.32) -- (-0.28,-0.50);
  \draw[pptTeal,line width=0.5pt] (0.29,-0.32) -- (0.28,-0.50);
\end{scope}
\node[person name] at (7.95,1.09) {Bob};
\coordinate (bob-quantum) at (7.43,0);
\coordinate (bob-public) at (7.95,-0.52);

\node[channel] (phi) at (2.70,0)
  {{\fontsize{12}{14}\selectfont $\Phi$}\\[-0.3mm]
   {\fontsize{8}{9}\selectfont PPT}};
\node[channel] (psi) at (5.75,0)
  {{\fontsize{12}{14}\selectfont $\Psi$}\\[-0.3mm]
   {\fontsize{8}{9}\selectfont PPT}};
\draw[quantum] (alice-quantum) -- node[above=1mm] {$A$} (phi.west);
\draw[quantum] (phi.east) -- node[above=1mm] {$B$} (psi.west);
\draw[quantum] (psi.east) -- node[above=1mm] {$C$} (bob-quantum);

\draw[<->,draw=pptGray,line width=0.65pt,dashed,rounded corners=2pt]
  (alice-public) -- (0.50,-1.00) -- (7.95,-1.00) -- (bob-public);
\node[fill=white,inner xsep=1.4mm,inner ysep=0.7mm,
      font=\sffamily\fontsize{8}{9.5}\selectfont]
  at (4.225,-1.00) {unlimited two-way public communication};

\node[text=pptTeal,font=\sffamily\bfseries\fontsize{9}{10.5}\selectfont]
  at (4.225,-1.49) {Modified PPT$^2$ theorem};

\draw[draw=pptTeal,line width=0.85pt,fill=pptTeal!4,
      rounded corners=3pt] (0.22,-3.15) rectangle (8.23,-1.76);
\node[text=pptTeal,font=\sffamily\bfseries\fontsize{10}{11.5}\selectfont]
  at (4.225,-2.04) {PPT $\circ$ PPT is always key breaking};
\node[font=\fontsize{14.4}{17}\selectfont] at (4.225,-2.51)
  {$P^{\leftrightarrow}(\Psi\circ\Phi)=0$};
\node[font=\sffamily\fontsize{8}{9.5}\selectfont]
  at (4.225,-2.95) {All finite dimensions; arbitrary adaptive protocols};

\node[font=\sffamily\fontsize{8}{9.5}\selectfont,align=center]
  at (4.225,-3.57)
  {The Choi state $J_{\Psi\circ\Phi}$ may still be entangled.};
\end{tikzpicture}%
}
\endgroup

\endgroup
\caption{Modified PPT-squared theorem.
For arbitrary finite-dimensional PPT channels $\Phi:A\to B$ and
$\Psi:B\to C$, the serial composition
$\mathcal N=\Psi\circ\Phi$ is key breaking:
$P^{\leftrightarrow}(\mathcal N)=0$ (Theorem~\ref{thm:main}).
This holds under arbitrary adaptive uses and unlimited
two-way public communication, with an exponential strong converse.
The intermediate system $B$ is an internal wire.
The Choi state $J_{\mathcal N}$ may still be entangled~\cite{OpenAI26}.}
\label{fig:scheme1}
\end{figure}
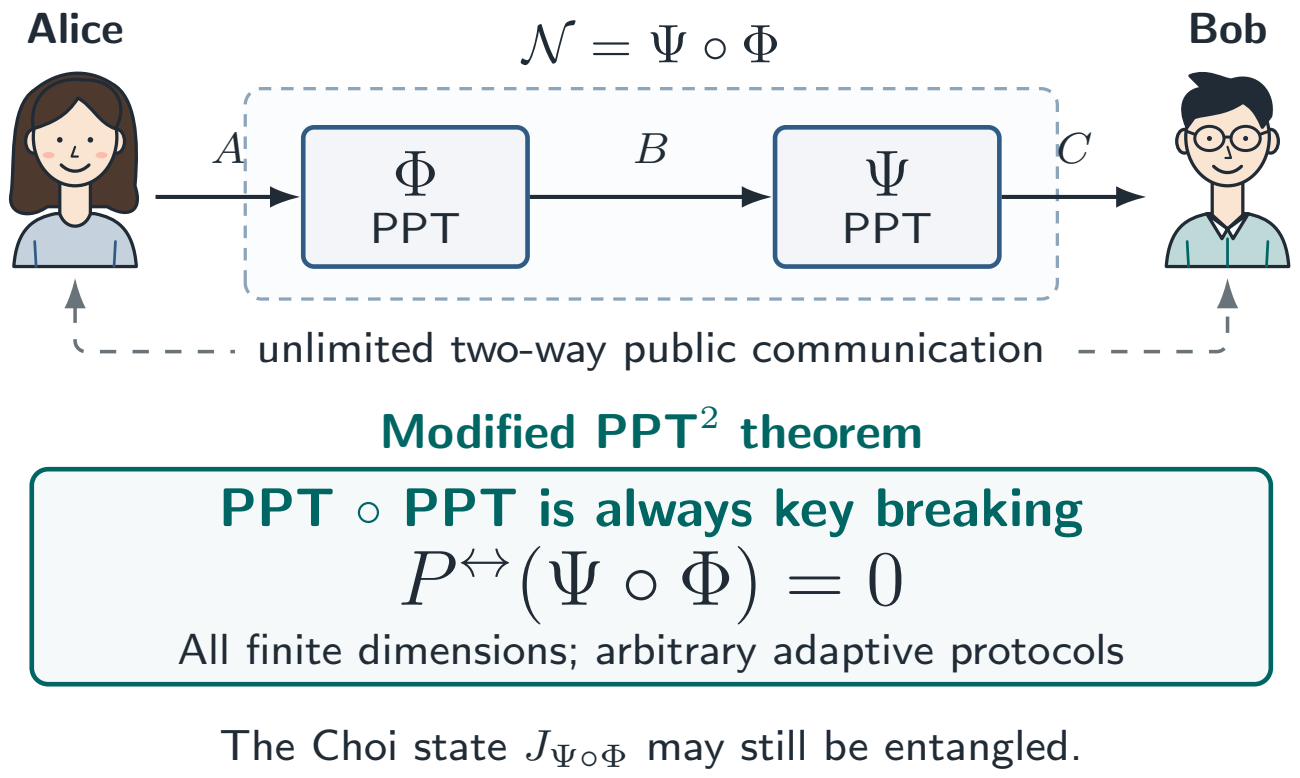

This Letter extracts the channel-theoretic content of these certificates and develops it further. The main result settles the key-breaking formulation of the
PPT-squared conjecture in all finite dimensions
(see Fig.~\ref{fig:scheme1}): two PPT channels in series need not be entanglement breaking, but they are always \emph{key breaking}, in the sense that the composed channel has zero secret-key-agreement capacity even with unlimited two-way public communication, with an exponential strong converse (Theorem~\ref{thm:main}). We then prove a privacy test that depends only on the rank of the shield and applies to every one-copy-undistillable state, hence to NPT states in every dimension (Theorem~\ref{thm:rank}); exhibit explicit NPT channels in every dimension $d\ge8$ whose four standard capacities vanish while their entanglement cost is positive (Theorem~\ref{thm:werner}); show robust two-way superactivation inside the antidegradable channels, where not even the joint one-way capacities are positive (Theorem~\ref{thm:act}); construct a four-dimensional NPT channel family with uniformly positive private information whose distillable entanglement is invisible to any prescribed number of uses, through a sharp two-copy Schmidt-rank-two margin (Theorem~\ref{thm:horizon}); prove that the natural candidate for NPT bound entanglement with positive key is one-copy undistillable and reduce its remaining question to a tensor-stable positivity statement (Proposition~\ref{prop:cand}); prove continuity of the two-way capacities at every zero-capacity channel (Theorem~\ref{thm:cont}); and determine exact distributed-extendibility regions (Theorem~\ref{thm:pq}). Complete proofs, further results and all finite data are in the Supplemental Material (SM).

\heading{Setting}
All systems are finite dimensional and logarithms are binary. The normalised Choi state of a channel $\cN\colon\cB(\C^a)\to\cB(\C^b)$ is $J_\cN=(\id\otimes\cN)(\Phi_a)$, where $\Phi_a=\ketbra{\phi_a}{\phi_a}$ is maximally entangled; $\cN$ is PPT if $J_\cN$ is PPT, equivalently if $T\circ\cN$ is completely positive ($T$ is the transpose). $Q$ and $P$ denote the quantum and private capacities~\cite{Lloyd97,Devetak05}, and $\Qtw$ and $\Ptw$ their two-way-assisted versions, in which unlimited public classical communication is free; $\Ptw$ is the secret-key-agreement capacity. PPT channels have $\Qtw=0$~\cite{HHH00} but may have $\Ptw>0$, since PPT states can carry key~\cite{HHHO05}. For states, $\ED$ and $\KD$ are the distillable entanglement and the distillable key. A private state of key dimension $K$ is defined as $\gamma=U(\Phi_K\otimes\sigma_S)U^\dagger$ with a twisting unitary $U=\sum_{ij}\ketbra{ij}{ij}\otimes U_{ij}$ on a shield $S$; its privacy test is $\Pi_K=U(\Phi_K\otimes I_S)U^\dagger$, and $\KD$ is the optimal rate of private-state distillation~\cite{HHHO09}. A state $\sigma$ is one-copy undistillable if $\bra v\sigma^{\PT}\ket v\ge0$ for all vectors of Schmidt rank at most two, where $\PT$ is the partial transpose; $\ED(\sigma)>0$ if and only if some tensor power fails this test~\cite{HHH98}.

\heading{Certificates}
We use the certified family $\cZ$ of~\cite{Blakaj26}. A certificate for a positive operator $R\ne0$ on $A\otimes B$ consists of completely positive (CP) maps $L\colon\cB(A_0)\to\cB(A)$ and $M\colon\cB(B_0)\to\cB(B)$, a vector $\chi\in A_0\otimes B_0$ and a Hermiticity-preserving map $\cS$ such that, with $\cC=L\otimes M$,
\begin{equation}\label{eq:cert}
\cC\pm\cS\ \text{are CP},\quad \cS\circ T\ \text{is CP},\quad \cS(\ketbra\chi\chi)=\cC(\ketbra\chi\chi)=R,
\end{equation}
where $T$ is the transpose on $A_0\otimes B_0$; $\cZ$ is the closure of the set of normalised certified operators. Faisal's certificate for $\seed$ consists of explicit integer $4096\times4096$ matrices (SM, Sec.~\ref{sec:smcert}). Three facts from~\cite{Blakaj26} are used throughout: $\cZ$ contains all separable states, is convex and closed under tensor products; every normalised output of a separable operation applied to a state in $\cZ$ lies in $\cZ$; and every $\omega\in\cZ$ obeys
\begin{equation}\label{eq:PT}
\tr(\Pi_K\omega)\le\frac{1+\sqrt K}{2K}
\end{equation}
for every privacy test $\Pi_K$ with key dimension $K$ and arbitrary shields. Hence $\KD=\ED=0$ on $\cZ$. In the SM we give a direct proof, through Eve's conditional states, that every output of a finite LOCC protocol on copies of a certified state is at trace distance at least $1/10$ from every ideal secret bit (Theorem~\ref{thm:zerokey}), and we show that the sharp ceiling on the overlap of such outputs with $\Phi_m$ is $1/m$ (Corollary~\ref{cor:bell}).

Two further tools transfer these state statements to channels. The first is a heralded Choi substitution (Lemma~\ref{lem:choi}): a Bell projection at the sender reproduces one use of $\cN$, with its environment, from one copy of $J_\cN$ with input-independent probability $a^{-2}$, so that every adaptive protocol with $n$ uses of $\cN$ is reproduced exactly, on a heralded branch, by a separable operation on $J_\cN^{\otimes n}$. The second is the \emph{transpose-Kraus map} of a channel $\Phi(X)=\sum_jA_jXA_j^\dagger$,
\begin{equation}\label{eq:tk}
\Phi^{\top}(Y)=\sum_jA_j^{T}\,Y\,\overline{A_j}=T\circ\Phi^\dagger\circ T(Y),
\end{equation}
which is CP, and PPT whenever $\Phi$ is.

\heading{Main result}
The following theorem establishes a key-breaking analogue of the PPT-squared conjecture: the composition of any two PPT channels has zero two-way secret-key capacity.

\begin{theorem}[PPT$\circ$PPT is key breaking]\label{thm:main}
Let $\Phi\colon\cB(\C^a)\to\cB(\C^b)$ and $\Psi\colon\cB(\C^b)\to\cB(\C^c)$ be PPT channels, with $b$ arbitrary. Then
\begin{equation}\label{eq:comp}
J_{\Psi\circ\Phi}=\frac ba\,(\Phi^{\top}\otimes\Psi)(\Phi_b)\in\cZ ,
\end{equation}
and $\Ptw(\Psi\circ\Phi)=\Qtw(\Psi\circ\Phi)=P(\Psi\circ\Phi)=Q(\Psi\circ\Phi)=0$. More precisely, every normalised output of every adaptive protocol that uses such compositions any number of times, interleaved with arbitrary LOCC, local memories and postselection, obeys \eqref{eq:PT} and is at trace distance at least $1/10$ from every secret bit; at key dimension $2^{nR}$ the acceptance of any privacy test decays at least as $2^{-nR/2}$.
\end{theorem}

\begin{proof}
Expanding $\Phi(\ketbra ij)$ in matrix units and using \eqref{eq:tk},
\begin{equation*}
\sum_{i,j}\ketbra ij\otimes\Psi\bigl(\Phi(\ketbra ij)\bigr)=\sum_{k,l}\Phi^{\top}(\ketbra kl)\otimes\Psi(\ketbra kl),
\end{equation*}
which is \eqref{eq:comp} up to normalisation. Put $L=\Phi^\top$, $M=\Psi$, $\cC=L\otimes M$, $\cS=\cC$ and $\chi=\sum_k\ket{kk}$. Then $\cC+\cS=2\cC$ and $\cC-\cS=0$ are CP, and $\cS\circ T=(\Phi^\top\circ T)\otimes(\Psi\circ T)$ is CP because both channels are PPT; so \eqref{eq:cert} holds and $J_{\Psi\circ\Phi}\in\cZ$. By the heralded Choi substitution, every output of an adaptive protocol is a separable-operation output of tensor products of such Choi states and of separable initial states, hence lies in $\cZ$; now apply \eqref{eq:PT}, Theorem~\ref{thm:zerokey}, and $(1+\sqrt K)/(2K)\le K^{-1/2}$.
\end{proof}

\begin{figure}[t]
\centering
\begin{tikzpicture}[>=Latex,node distance=6mm,
 box/.style={draw,rounded corners,minimum width=11mm,minimum height=7mm,fill=gray!12},
 party/.style={draw,circle,minimum size=7mm,inner sep=0pt,fill=white}]
\node[party] (A) {$A$};
\node[box,right=of A] (Phi) {$\Phi$};
\node[party,right=of Phi] (B) {$B$};
\node[box,right=of B] (Psi) {$\Psi$};
\node[party,right=of Psi] (Cn) {$C$};
\draw[->] (A)--(Phi); \draw[->] (Phi)--(B); \draw[->] (B)--(Psi); \draw[->] (Psi)--(Cn);
\node[above=1.5mm of Phi,font=\scriptsize] {PPT};
\node[above=1.5mm of Psi,font=\scriptsize] {PPT};
\draw[<->,dashed] (A.south) to[bend right=28] node[below,font=\scriptsize]{two-way public communication, $n$ uses} (Cn.south);
\node[below=11mm of B,align=center,font=\scriptsize]
 {entanglement across $A\colon C$: possible~\cite{OpenAI26}\\ secret key across $A\colon C$: never (Theorem~\ref{thm:main})};
\end{tikzpicture}
\caption{Two PPT channels in series. The composed channel can have an entangled Choi state, so the PPT-squared conjecture fails~\cite{OpenAI26}; by Theorem~\ref{thm:main} its secret-key-agreement capacity is nevertheless zero, uniformly in the intermediate dimension, with every protocol output at trace distance at least $1/10$ from a secret bit.}
\label{fig:scheme}
\end{figure}
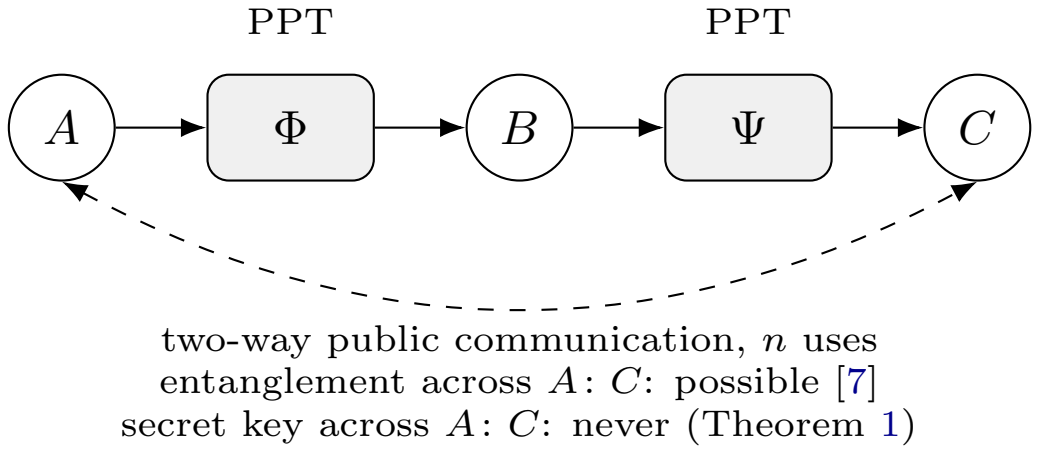

Three comments put Theorem~\ref{thm:main} in context. (i)~The composition in \eqref{eq:comp} is PPT, so its two-way \emph{quantum} capacity vanishes trivially; the content is that a composition of two PPT channels, each of which may have positive private capacity, has zero two-way \emph{private} capacity, even though its Choi state may be entangled: by~\cite{OpenAI26} there are PPT maps $M_{10}\to M_6\to M_{10}$ with an entangled composition, and a trace-preserving PPT channel on $M_{21}$ whose square is not entanglement breaking (Fig.~\ref{fig:scheme}); Sec.~\ref{sec:smppt2} reproduces this construction with an independent exact certificate. For a PPT channel $\Phi$ on $\cB(\C^a)$, the index $\min\{m:\Ptw(\Phi^m)=0\}$ is therefore $1$ or $2$, and it equals $2$ exactly when $\Ptw(\Phi)>0$; both values occur. (ii)~The state-level statements of~\cite{BTH26,He26} concern a repeater holding one end of each of two PPT link states; Theorem~\ref{thm:main} is the corresponding statement for channels and adaptive protocols, and its certificate \eqref{eq:comp} is the local CP/co-CP mechanism of~\cite{OpenAI26}, which Definition \eqref{eq:cert} contains as the special case $\cS=\cC$. In Sec.~\ref{sec:smcomp} we extend the repeater statement to arbitrary key dimension, to links that are undistillable only through a finite number of copies, and to networks: if every edge touching an endpoint is a PPT channel, the end-to-end secret-key capacity is zero with the stations included in the adversary, in agreement with the threshold of~\cite{He26} for link states. (iii)~The reference state $\seed$ is NPT and therefore \emph{not} of the form \eqref{eq:comp}; its certificate needs $\cS\ne\cC$. The activator of Theorem~\ref{thm:act} below is PPT but at diamond distance at least $1/286$ from every composition of two PPT channels (Proposition~\ref{prop:witness}).

\heading{A privacy test from one-copy undistillability}
The results above need the full certificate. The following bound needs only that $\sigma^{\PT}$ be $2$-block positive, so it applies to PPT states, to NPT states within any horizon in which they are entanglement undistillable, and to the outputs of all separable operations on such states. Let the key systems have dimension $K\ge2$, let $A'B'$ be an arbitrary shield, let $U_1,\dots,U_K$ be unitaries on $A'B'$, and for a projector $Q$ of rank $r$ on the shield set $\Pi_Q=\frac1K\sum_{i,j}\ketbra{ii}{jj}\otimes U_iQU_j^\dagger$; a private state $\gamma$ with shield state $\vartheta$ satisfies $\tr(\Pi_Q\gamma)=1$ when $Q=\supp\vartheta$.

\begin{theorem}[Rank-dependent privacy test]\label{thm:rank}
If $\sigma$ on $AA'\colon BB'$ is one-copy entanglement undistillable, then
\begin{equation}\label{eq:rank}
\tr(\Pi_Q\sigma)\le\frac{\sqrt r}{K-1+\sqrt r}.
\end{equation}
Hence, if $\sigma$ is within trace distance $\epsilon<1$ of a private state with key dimension $K$ and shield state $\vartheta$, then $\rank\vartheta\ge[(K-1)(1-\epsilon)/\epsilon]^2$ and $S(\vartheta)\ge2[\log K-\bar\epsilon\log(K-1)-\hb(\bar\epsilon)]$, $\bar\epsilon=\min\{\epsilon,1-1/K\}$. Consequently, coherent generation of private states at key rate $R$ from a state (or channel) all of whose tensor powers (uses) are one-copy undistillable requires shield entropy rate, and shield log-rank rate, at least $2R$.
\end{theorem}

The proof (Sec.~\ref{sec:smrank}) compresses $\sigma^{\PT}$ to the span of two product vectors, which has Schmidt rank two, and obtains $\norm{\bra{ii}\sigma\ket{jj}}_2^2\le p_{ij}p_{ji}$ for the shield blocks, where $p_{ij}$ is the weight of key outcome $(i,j)$; a Cauchy--Schwarz step then gives \eqref{eq:rank}. Dimension-dependent distance bounds between PPT states and private states are known~\cite{BHHJS14,SWRH20}; \eqref{eq:rank} depends on the shield rank rather than its dimension and is the only constraint we know on NPT bound entanglement in dimensions four to seven, where no certificate exists (Sec.~\ref{sec:smopen}).

\heading{NPT channels without capacity}
For $d\ge2$ and $-1\le f\le1$ let $\cW_{d,f}(X)=[(d-f)\tr(X)I_d+(df-1)X^T]/(d^2-1)$, the Werner channel, whose Choi state is the Werner state $W_d(f)$ with swap expectation $f$~\cite{Werner89}; the reference channel is $\cN_\ast=\cW_{8,-1/181}$, with $J_{\cN_\ast}=\seed$.

\begin{theorem}[Certified Werner channels]\label{thm:werner}
For every $d\ge8$ and $-1/181\le f<0$, the channel $\cW_{d,f}$ has an NPT Choi state in $\cZ$, is antidegradable, and
\begin{equation}
Q(\cW_{d,f})=P(\cW_{d,f})=\Qtw(\cW_{d,f})=\Ptw(\cW_{d,f})=0 ,
\end{equation}
while its entanglement cost of simulation satisfies $\EC(\cW_{d,f})\ge1-\hb\bigl(\tfrac{1+f}{2}\bigr)>0$; at the reference channel $\cN_\ast$, $\EC(\cN_\ast)>2.2\times10^{-5}$ ebits per use. The same conclusions hold on full-dimensional diamond-norm balls, of radius $1/1496$ around an explicit channel in dimension eight, and for invertibly filtered channels without Werner symmetry.
\end{theorem}

Antidegradability comes from an explicit three-party symmetric extension of $W_d(f)$, the certified interval from local isometric embedding and twirling of $\seed$, the balls from the Gurvits--Barnum separable ball~\cite{GB02} and convexity of $\cZ$, and the cost bound from a moment inequality against PPT states (Sec.~\ref{sec:smwerner}). Thus a strictly positive entanglement cost of channel simulation coexists with the vanishing of all four capacities on an open set of channels. Because $\cN_\ast\otimes\cS$ is antidegradable for every antidegradable $\cS$, the reference channel cannot serve as the private factor of the Smith--Yard construction~\cite{SmithYard08}; it can nevertheless be activated.

\heading{Robust activation inside the antidegradable channels}
Let $A_1,B_1\simeq\C^d$ and $A_2,B_2\simeq\C^2$ and, in the grouping $(A_1B_1)(A_2B_2)$ with physical cut $A_1A_2\colon B_1B_2$,
\begin{equation}\label{eq:eta}
\eta_d=\frac{(I+F_d)\otimes I_4+\bigl[2I-(2+\tfrac4d)F_d\bigr]\otimes\Phi_2}{2(d+1)(3d-2)} ,
\end{equation}
a compact form of the Vollbrecht--Wolf activator~\cite{VW02}. It is PPT with marginal $I/(2d)$, hence the Choi state of a PPT channel $\cA_d$ on $\cB(\C^d\otimes\C^2)$.

\begin{theorem}[Robust two-way superactivation]\label{thm:act}
$\eta_d$ has an explicit symmetric extension, so $\cA_d$ is antidegradable. For $d\ge8$ and $-1/181\le f<0$,
\begin{align}
&\Qtw(\cW_{d,f})=\Ptw(\cW_{d,f})=\Qtw(\cA_d)=0,\nonumber\\
&Q(\cW_{d,f}\otimes\cA_d)=P(\cW_{d,f}\otimes\cA_d)=0,\nonumber\\
&\Qtw(\cW_{d,f}\otimes\cA_d)>0,
\end{align}
with $\Qtw(\cN_\ast\otimes\cA_8)\ge\tfrac{241}{1019392}\bigl(\tfrac5{18}\bigr)^{120}\tfrac3{10}$. The same holds, with a uniform rate, for all channels within diamond distance $1/5000$ of $\cW_{8,-1/362}$ and $10^{-6}$ of a of the smoothed activator $A_\delta$, whose normalized Choi state is $\zeta = (1 - \delta)\eta 8 + \delta I_{256}/256$, with $\delta =10^{-3}$ (see Supplemental Material, Sec. \ref{S63}); consequently the zero set of $\Qtw$ is nonconvex inside the antidegradable channels of fixed dimensions, and a fixed LOCC protocol on $2^{90}$ copies of the two Choi states prepares, on a heralded branch, a two-qubit state violating CHSH, although neither Choi state violates CHSH after any finite-copy stochastic LOCC preprocessing.
\end{theorem}

The mechanism is a Bell contraction (Lemma~\ref{lem:contraction}): projecting the shields of $\eta_d$ onto the two systems of a state $\rho$ with $\tr(F_d\rho)=f$ leaves a two-qubit state whose partial transpose has singlet expectation $2(1+1/d)f/[d^2\cdot2(d+1)(3d-2)]$, negative for every $f<0$. Because a one-sided local filter makes the swap expectation of \emph{every} NPT state negative, $\rho\otimes\eta_d$ is distillable for every NPT $\rho$ (Theorem~\ref{thm:universal}), and the three statements ``NPT bound entanglement exists'', ``$\Qtw$ is superactivatable'' and ``the zero set of $\Qtw$ is nonconvex'' are equivalent (Theorem~\ref{thm:equiv}), making the conditional results of~\cite{SST01} unconditional. Theorem~\ref{thm:act} differs from the superactivation of $Q$~\cite{SmithYard08} in that it takes place where even the joint one-way capacities vanish, and from the nonconvexity of $P$~\cite{ES16} in that it concerns $\Qtw$ and holds on open sets. Whether $\KD(\eta_8)=0$, which would make Theorem~\ref{thm:act} a superactivation of key, is open; the simplest key protocol on $\eta_d$ fails exactly (Proposition~\ref{prop:immediate}).

Earlier work demonstrated nonlocality activation through entanglement swapping \cite{sen2005entanglement} and CHSH
activation by tensoring states \cite{navascues2011activation}. In our setting each constituent remains CHSH-nonviolating under
arbitrary stochastic LOCC preprocessing of any finite number of copies. By Masanes’s equivalence
\cite{Masanes06}, this stronger condition reflects the individual undistillability of both constituents.

\heading{Private information with a finite distillation horizon}
Distillable states may need arbitrarily many copies before any distillation test succeeds~\cite{Watrous04}, and a channel's quantum capacity may be invisible to any prescribed number of uses~\cite{CEMOPS15}. We construct, in fixed local dimension four, NPT channels whose \emph{private} information is uniformly positive while no adaptive protocol with at most $N$ uses can produce even an entangled two-qubit state. Let $\tau_0$ be the four-dimensional PPT key state of~\cite{HPHH08}, whose one-way key is $k_0=1-\hb(2-\sqrt2)>1/50$, rotated on one shield qubit so that it annihilates $\ket{\phi_4}$; let $\theta=W_4(0)$, $\nu=W_4(-4/29)$, $a=1/12000$, and
\begin{equation}\label{eq:xi}
\xi_p=(1-a-p)\tau_0+a\theta+p\nu,\qquad 0<p\le a ,
\end{equation}
the Choi state of a channel $\cM_p$ on $\cB(\C^4)$. Then $\xi_p$ has full rank and exactly one negative partial-transpose eigenvalue, $-p/29$. The horizon is governed by the Schmidt-rank-two margins
\begin{equation}\label{eq:mn}
m_n(d)=\min\{\bra v(I-\Phi_d)^{\otimes n}\ket v:\ \norm v=1,\ \SR(v)\le2\} .
\end{equation}

\begin{theorem}[Finite distillation horizon]\label{thm:horizon}
\textup{(a)} $m_1(d)=1-\tfrac2d$, $m_2(d)=(1-\tfrac2d)(1-\tfrac1d)$, and $m_n\ge m_{n-1}^2/9$ for all $d\ge3$. \textup{(b)} For every $0<p\le a$, $P(\cM_p)\ge P^{(1)}(\cM_p)>1549/150000>1/100$, attained by a prepare-and-measure ensemble without backward communication. \textup{(c)} With $A=1/180000$, $\underline m_n$ the bounds of \textup{(a)} and $p_N=A^N\underline m_N(4)/(4N)$, no stochastic LOCC protocol on at most $N$ copies of $\xi_{p_N}$, and no adaptive protocol with at most $N$ uses of $\cM_{p_N}$, produces an NPT two-qubit state; every such output has overlap at most $1/m$ with $\Phi_m$, obeys \eqref{eq:rank}, and $Q^{(1)}(\cM_{p_N}^{\otimes n})=0$ for $n\le N$. \textup{(d)} $\norm{T\circ\cM_p}_\diamond=1+2p/29$, so $Q(\cM_p)\le\Qtw(\cM_p)\le\log(1+2p/29)$, which is also the exact PPT simulation cost of $\cM_p$, while its LOCC simulation cost exceeds $1549/150000$.
\end{theorem}

The two-copy value in (a) follows from the partial-trace inequality $\norm{\tr_1Z}_2^2+\norm{\tr_2Z}_2^2\le r\norm Z_2^2+\abs{\tr Z}^2/r$ for operators of rank $r$~\cite{FHPV26,BGH26,SongChen26,FuGaoPark26,CostaRico25}, and the recursion from an Eckart--Young argument (Sec.~\ref{sec:smkernel}). We conjecture $m_n(d)=(1-\tfrac2d)(1-\tfrac1d)^{n-1}$, i.e.\ that entanglement across copies never helps; a gradient search over Schmidt-rank-two vectors confirms this to seven digits for $(d,n)\in\{(3,2),(4,2),(3,3),(4,3),(3,4),(5,3),(4,4)\}$. Part (d) shows that no constant $c$ satisfies $P\le c\,\Qtw$ on full-rank NPT channels of dimension four; a half-erasure helper restores a uniform coherent-information gap, $Q^{(1)}(\cM_p\otimes\cE_{1/2})>1549/300000$ (Theorem~\ref{thm:erasure}), whereas for $\Qtw$ we prove the exact additivity $\Qtw(\cN\otimes\cE_{\lambda,d})=\Qtw(\cN)+\lambda\log d$ for every channel $\cN$ and erasure channel $\cE_{\lambda,d}$ (Proposition~\ref{prop:interior}). Two oriented copies of $\cM_{p_{4N}}$ give an NPT instance of the finite-horizon repeater bound: each link has private capacity above $1/100$, yet through an untrusted station no protocol with at most $N$ link pairs comes closer than trace distance $(3-\sqrt{2+\sqrt3})/4>0.267$ to a private bit (Corollary~\ref{cor:nptrepeater}).

\heading{Towards NPT bound entanglement with key}
The remaining existence question raised in~\cite{Blakaj26} is whether an NPT state can have $\ED=0$ and $\KD>0$. The natural candidate is $\Omega=\seed\otimes\tau_0$, which is NPT with $\KD(\Omega)\ge k_0>1/50$.

\begin{proposition}[The candidate $\seed\otimes\tau_0$]\label{prop:cand}
$\tau_0$ has Schmidt number at most three, by an explicit decomposition into vectors of Schmidt rank two and three. If $X$ is $rs$-block positive and $Y\ge0$ has Schmidt number at most $s$, then $X\otimes Y$ is $r$-block positive. Since $\seed^{\PT}$ is $7$-block positive, $\Omega$ is one-copy undistillable, and every output of a one-copy LOCC protocol on $\Omega$ obeys \eqref{eq:rank}. Moreover, with $\cP_8=T\circ\cN_\ast$ and $\cN_\tau$ the PPT channel with Choi state $\tau_0$,
\begin{equation}\label{eq:OP}
\ED(\Omega)=0\iff(\cP_8\otimes\cN_\tau)^{\otimes n}\ \text{is $2$-positive for all }n ,
\end{equation}
and the right side holds for $n=1$.
\end{proposition}

A weighted gradient search over Schmidt-rank-two vectors on two copies found no distillation witness (minimum ratio $1.3\times10^{-4}>0$), consistent with $\ED(\Omega)=0$. The map $\cP_8$ is unital, completely copositive, $7$-positive but not $8$-positive, and every tensor power of it is $2$-positive and hence satisfies the Kadison--Schwarz inequality (Proposition~\ref{prop:schwarz}); \eqref{eq:OP} shows that the positive-key problem is an exact operator-cone inclusion, and that any proof must use more than the Schmidt number of $\tau_0^{\otimes n}$.

\heading{Continuity at zero capacity}
Continuity of the unassisted capacities is due to Leung and Smith~\cite{LeungSmith09}, and continuity of $\ED$ was proved very recently by Schmitt and Sutter~\cite{SchmittSutter26}; neither transfers automatically to $\Qtw$ or $\Ptw$, because an adaptive protocol with $n$ uses tolerates only a per-use error $o(1/n)$.

\begin{theorem}[Continuity at zero capacity]\label{thm:cont}
Let $\cN,\cM\colon\cB(\C^a)\to\cB(\C^b)$ and $\epsilon=\norm{\cM-\cN}_\diamond$. If $\Qtw(\cN)=0$ then
\begin{equation}\label{eq:cont}
\Qtw(\cM)\le\log\bigl(1+\tfrac{ab}{2}\epsilon\bigr),
\end{equation}
and every $n$-use protocol for $\cM$ has overlap at most $(1+ab\epsilon/2)^n/m$ with $\Phi_m$; if $J_\cN\in\cZ$ then $\Ptw(\cM)\le2\log(1+ab\epsilon/2)$. For $\cN=\cN_\ast$, $\Qtw(\cM)\le\log(1+32\epsilon)$. For states, $\KD(\rho)\le2\delta\log d+2(1+\delta)\hb(\tfrac{\delta}{1+\delta})$ whenever $\rho$ is within trace distance $\delta$ of a certified state.
\end{theorem}

The proof compares complete adaptive protocols in the completely positive order: $J_\cM\le(1+ab\epsilon/2)J_{\widetilde\cN}$ for the mixture $\widetilde\cN$ of $\cN$ with a replacement channel, so every output for $\cM$ is dominated by $(1+ab\epsilon/2)^n$ times an output for $\widetilde\cN$, whose Bell overlap is at most $1/m$ (Sec.~\ref{sec:smcont}). No rank assumption is needed, in contrast with the interior-point method of~\cite{LeungSmith09}, which we also adapt to prove local Lipschitz bounds at full-rank channels. The two natural shortcuts fail: there is no identity $\Qtw(\cN)=\ED(J_\cN)$ (an explicit counterexample with $\ED(J)=1/2$ and $Q=1$), and the amortised distillable entanglement of $\cN_\ast$ is positive although $\Qtw(\cN_\ast)=0$ (Proposition~\ref{prop:obstructions}).

\heading{Distributed extendibility}
A state $\rho_{AB}$ is $(p,q)$-extendible~\cite{AhmedSmith26} if there is an extension $\Omega_{AC_1\cdots C_{p+q}}$ from which every $q$ of the shares recover $\rho_{AB}$ by a local decoder; $k$-extendibility is the case of $k$ shares with $q=1$. Castro-Landolt, Ahmed and Smith~\cite{CAS26} proved $\tr(\Phi_d\rho)\le[1+(d-1)q/(p+q)]/d$ for every $(p,q)$-extendible $\rho$. The extendibility of a quantum state limits its one-way entanglement distillation rate~\cite{KDWW19,KDWW21,CAS26}.

\begin{theorem}[Distributed extendibility]\label{thm:pq}
The isotropic state of fidelity $F$ on $\C^d\otimes\C^d$ is symmetrically $(p,q)$-extendible if and only if $F\le[1+(d-1)q/(p+q)]/d$; the depolarising channel $\cD_s$ is $(p,q)$-extendible if and only if $s\le[1+dq/(p+q)]/(d+1)$; the two-qubit Werner state $W_2(f)$ is $(p,q)$-extendible if and only if $f\ge-q/(p+q)$. The endpoints are attained by a single-excitation extension $\ket\Psi\propto\ket0_A\ket0^{\otimes N}+\sqrt{q/N}\sum_{j=1}^{d-1}\ket j_A\ket{W^{(j)}_N}$ with $W$-type codewords, followed by a finite isotropic twirl.
\end{theorem}

Thus the distributed-monogamy converse of~\cite{CAS26} is tight. We also give a self-contained proof, with an explicit extension built from the Jucys--Murphy element of $S_{k+1}$, of the Werner $k$-extendibility threshold $f\ge-\min\{1,(d-1)/k\}$ of~\cite{JV13}; the reference state $\seed$ is $1267$-extendible but not $1268$-extendible, and every certified Werner channel is $2$-extendible, so that only two-way protocols are relevant to its (zero) key. For Werner states with $d\ge3$ the $(p,q)$ region is determined only in part (Sec.~\ref{sec:smext}).

\heading{Discussion}
The PPT-squared conjecture asked whether two PPT channels in series lose all entanglement. They do not~\cite{OpenAI26}, but by Theorem~\ref{thm:main} they lose all secret key, in every dimension and against every adaptive protocol; this is the channel form of the statement that secrecy, unlike entanglement, cannot be swapped through PPT resources~\cite{BCHW15,CF17,BTH26,He26}. Several questions remain. NPT bound entanglement is known only from dimension eight upward, and no separable operation on one or two copies of $\seed$ produces an NPT state below dimension eight (Proposition~\ref{prop:compression}); the shield bound of Theorem~\ref{thm:rank} is the only constraint available in dimensions four to seven. Whether an NPT bound entangled state with positive key exists reduces, for the candidate $\Omega$, to the tensor-stable two-positivity statement \eqref{eq:OP}. Whether the activator $\eta_8$ has zero key would decide whether two-way key can be superactivated. The margin conjecture $m_n(d)=(1-\tfrac2d)(1-\tfrac1d)^{n-1}$ would replace the recursion in Theorem~\ref{thm:horizon} by exponentially larger horizon parameters. Finally, the PPT-squared conjecture is true in dimension three~\cite{CMW19,CYT19} and false in dimension ten; dimensions four to nine are open, and so is the existence of a tensor-stable positive map that is neither CP nor co-CP~\cite{MRW16}, both consequences of which are now known to hold. 

\begin{acknowledgments}
\textit{Acknowledgements}. SD acknowledges funding from the National Quantum Mission, an initiative of the Department of Science and Technology, Govt of India. SD acknowledges support provided by the Foundation for QC Innovation (FQCI), DST-NQM T-Hub at IISc Bengaluru, in facilitating this project. The author also acknowledges support from the Ministry of Electronics and Information Technology (MeitY), Government of India, under Grant No. 4(3)/2024-ITEA. SB was supported by the BMFTR project QuantenRepeater.Net (QR.N). KH acknowledges National Science Centre grant Opus 25 no.~UMO-2023/49/B/ST2/02468.

The authors acknowledge the use of large language models for assistance with mathematical derivations, figure preparation, and manuscript drafting. The authors take full responsibility for the correctness of the results and the integrity of this work.
\end{acknowledgments}

\ifrevtex
  \bibliographystyle{apsrev4-2}
\else
  \IfFileExists{apsmimic.bst}{\bibliographystyle{apsmimic}}{\bibliographystyle{unsrtnat}}
\fi
\bibliography{refs}

@article{HHH98,
  author  = {Horodecki, Micha{\l} and Horodecki, Pawe{\l} and Horodecki, Ryszard},
  title   = {Mixed-state entanglement and distillation: Is there a ``bound'' entanglement in nature?},
  journal = {Phys. Rev. Lett.},
  volume  = {80},
  pages   = {5239--5242},
  year    = {1998},
  doi     = {10.1103/PhysRevLett.80.5239}
}

@article{HHH97,
  author  = {Horodecki, Micha{\l} and Horodecki, Pawe{\l} and Horodecki, Ryszard},
  title   = {Inseparable two spin-1/2 density matrices can be distilled to a singlet form},
  journal = {Phys. Rev. Lett.},
  volume  = {78},
  pages   = {574--577},
  year    = {1997},
  doi     = {10.1103/PhysRevLett.78.574}
}

@article{HH99,
  author  = {Horodecki, Micha{\l} and Horodecki, Pawe{\l}},
  title   = {Reduction criterion of separability and limits for a class of distillation protocols},
  journal = {Phys. Rev. A},
  volume  = {59},
  pages   = {4206--4216},
  year    = {1999},
  doi     = {10.1103/PhysRevA.59.4206}
}

@article{HHH00,
  author  = {Horodecki, Pawe{\l} and Horodecki, Micha{\l} and Horodecki, Ryszard},
  title   = {Binding entanglement channels},
  journal = {J. Mod. Opt.},
  volume  = {47},
  pages   = {347--354},
  year    = {2000},
  doi     = {10.1080/09500340008244047}
}

@article{HRZ22,
  author  = {Horodecki, Pawe{\l} and Rudnicki, {\L}ukasz and {\.Z}yczkowski, Karol},
  title   = {Five open problems in quantum information theory},
  journal = {PRX Quantum},
  volume  = {3},
  pages   = {010101},
  year    = {2022},
  doi     = {10.1103/PRXQuantum.3.010101}
}

@misc{Faisal26,
  author = {Faisal, Islam},
  title  = {Bound entanglement with negative partial transpose exists},
  year   = {2026},
  note   = {v1, 25 November 2026},
  howpublished = {\href{https://arxiv.org/abs/2611.34921}{arXiv:2611.34921}}
}

@misc{Blakaj26,
  author = {Blakaj, Vjosa and Horodecki, Karol and Poszwa, Szymon and Theurer, Thomas and Winczewski, Marek},
  title  = {{NPT} states with zero distillable secret key},
  year   = {2026},
  note   = {v1, 27 November 2026},
  howpublished = {\href{https://arxiv.org/abs/2611.37775}{arXiv:2611.37775}}
}

@misc{BTH26,
  author = {Blakaj, Vjosa and Theurer, Thomas and Horodecki, Karol},
  title  = {Secret key cannot be repeated through jointly undistillable states},
  year   = {2026},
  note   = {v1, 27 November 2026},
  howpublished = {\href{https://arxiv.org/abs/2611.37916}{arXiv:2611.37916}}
}

@misc{SchmittSutter26,
  author = {Schmitt, Lukas and Sutter, David},
  title  = {Distillable entanglement is continuous},
  year   = {2026},
  note   = {v1, 26 October 2026},
  howpublished = {\href{https://arxiv.org/abs/2610.35722}{arXiv:2610.35722}}
}

@misc{FHPV26,
  author = {Fraser, Thomas C. and Huber, Felix and Pozsgay, Bal{\'a}zs and Vona, Istv{\'a}n},
  title  = {On the two-copy distillability of {W}erner states and a new partial trace inequality},
  year   = {2026},
  howpublished = {\href{https://arxiv.org/abs/2607.24309}{arXiv:2607.24309}}
}

@misc{BGH26,
  author = {Bharti, Kishor and Gajjala, Rishikesh and Haug, Tobias},
  title  = {Two-copy nondistillability of {W}erner states: sharp partial-trace inequalities and finite-copy extensions},
  year   = {2026},
  howpublished = {\href{https://arxiv.org/abs/2607.24479}{arXiv:2607.24479}}
}

@misc{SongChen26,
  author = {Song, Zhiwei and Chen, Lin},
  title  = {A partial-trace matrix inequality and {W}erner-state distillability},
  year   = {2026},
  howpublished = {\href{https://arxiv.org/abs/2607.23416}{arXiv:2607.23416}}
}

@misc{FuGaoPark26,
  author = {Fu, Jianxin and Gao, Li and Park, Sang-Jun},
  title  = {A solution to 2-copy distillability of {W}erner states},
  year   = {2026},
  howpublished = {\href{https://arxiv.org/abs/2607.21367}{arXiv:2607.21367}}
}

@article{CostaRico25,
  author  = {Costa Rico, Pablo},
  title   = {New partial trace inequalities and distillability of {W}erner states},
  journal = {Lett. Math. Phys.},
  volume  = {115},
  pages   = {47},
  year    = {2025},
  doi     = {10.1007/s11005-025-01935-y}
}

@misc{TCH26,
  author = {Tabia, Gelo Noel M. and Chen, Kai-Siang and Hsieh, Min-Hsiu},
  title  = {Two-copy distillability of one-copy-undistillable negative-partial-transpose states in every dimension},
  year   = {2026},
  howpublished = {\href{https://arxiv.org/abs/2608.08836}{arXiv:2608.08836}}
}

@misc{CAS26,
  author = {Castro-Landolt, Carlos and Ahmed, Rabsan Galib and Smith, Graeme},
  title  = {Optimal fidelity over zero-capacity erasure channels},
  year   = {2026},
  note   = {v1, 23 November 2026},
  howpublished = {\href{https://arxiv.org/abs/2611.30902}{arXiv:2611.30902}}
}

@misc{AhmedSmith26,
  author = {Ahmed, Rabsan Galib and Smith, Graeme},
  title  = {Distributed monogamy of entanglement limits quantum channel simulation},
  year   = {2026},
  howpublished = {\href{https://arxiv.org/abs/2607.08591}{arXiv:2607.08591}}
}

@misc{TWMAH26,
  author = {Takagi, Ryuji and Watanabe, Kaito and Matsuura, Takaya and Arai, Hayato and Hayashi, Masahito},
  title  = {Universal distillation of quantum entanglement},
  year   = {2026},
  howpublished = {\href{https://arxiv.org/abs/2609.40215}{arXiv:2609.40215}}
}

@article{VW02,
  author  = {Vollbrecht, Karl Gerd H. and Wolf, Michael M.},
  title   = {Activating distillation with an infinitesimal amount of bound entanglement},
  journal = {Phys. Rev. Lett.},
  volume  = {88},
  pages   = {247901},
  year    = {2002},
  doi     = {10.1103/PhysRevLett.88.247901}
}

@article{SST01,
  author  = {Shor, Peter W. and Smolin, John A. and Terhal, Barbara M.},
  title   = {Nonadditivity of bipartite distillable entanglement follows from a conjecture on bound entangled {W}erner states},
  journal = {Phys. Rev. Lett.},
  volume  = {86},
  pages   = {2681--2684},
  year    = {2001},
  doi     = {10.1103/PhysRevLett.86.2681}
}

@article{HHHO05,
  author  = {Horodecki, Karol and Horodecki, Micha{\l} and Horodecki, Pawe{\l} and Oppenheim, Jonathan},
  title   = {Secure key from bound entanglement},
  journal = {Phys. Rev. Lett.},
  volume  = {94},
  pages   = {160502},
  year    = {2005},
  doi     = {10.1103/PhysRevLett.94.160502}
}

@article{HHHO09,
  author  = {Horodecki, Karol and Horodecki, Micha{\l} and Horodecki, Pawe{\l} and Oppenheim, Jonathan},
  title   = {General paradigm for distilling classical key from quantum states},
  journal = {IEEE Trans. Inf. Theory},
  volume  = {55},
  pages   = {1898--1929},
  year    = {2009},
  doi     = {10.1109/TIT.2008.2009798}
}

@article{HPHH08,
  author  = {Horodecki, Karol and Pankowski, {\L}ukasz and Horodecki, Micha{\l} and Horodecki, Pawe{\l}},
  title   = {Low-dimensional bound entanglement with one-way distillable cryptographic key},
  journal = {IEEE Trans. Inf. Theory},
  volume  = {54},
  pages   = {2621--2625},
  year    = {2008},
  doi     = {10.1109/TIT.2008.921709}
}

@article{JV13,
  author  = {Johnson, Peter D. and Viola, Lorenza},
  title   = {Compatible quantum correlations: Extension problems for {W}erner and isotropic states},
  journal = {Phys. Rev. A},
  volume  = {88},
  pages   = {032323},
  year    = {2013},
  doi     = {10.1103/PhysRevA.88.032323}
}

@article{KDWW21,
  author  = {Kaur, Eneet and Das, Siddhartha and Wilde, Mark M. and Winter, Andreas},
  title   = {Resource theory of unextendibility and nonasymptotic quantum capacity},
  journal = {Phys. Rev. A},
  volume  = {104},
  pages   = {022401},
  year    = {2021},
  doi     = {10.1103/PhysRevA.104.022401}
}

@article{KDWW19,
  title = {Extendibility Limits the Performance of Quantum Processors},
  author = {Kaur, Eneet and Das, Siddhartha and Wilde, Mark M. and Winter, Andreas},
  journal = {Phys. Rev. Lett.},
  volume = {123},
  issue = {7},
  pages = {070502},
  numpages = {7},
  year = {2019},
  month = {Aug},
  publisher = {American Physical Society},
  doi = {10.1103/PhysRevLett.123.070502},
  url = {https://link.aps.org/doi/10.1103/PhysRevLett.123.070502}
}

@article{DBWH21,
  title = {Universal Limitations on Quantum Key Distribution over a Network},
  author = {Das, Siddhartha and B{\"a}uml, Stefan and Winczewski, Marek and Horodecki, Karol},
  journal = {Phys. Rev. X},
  volume = {11},
  issue = {4},
  pages = {041016},
  numpages = {38},
  year = {2021},
  month = {Oct},
  publisher = {American Physical Society},
  doi = {10.1103/PhysRevX.11.041016},
  url = {https://link.aps.org/doi/10.1103/PhysRevX.11.041016}
}

@article{LeungSmith09,
  author  = {Leung, Debbie and Smith, Graeme},
  title   = {Continuity of quantum channel capacities},
  journal = {Commun. Math. Phys.},
  volume  = {292},
  pages   = {201--215},
  year    = {2009},
  doi     = {10.1007/s00220-009-0833-1}
}

@article{Shirokov17,
  author  = {Shirokov, M. E.},
  title   = {Tight uniform continuity bounds for the quantum conditional mutual information, for the {H}olevo quantity, and for capacities of quantum channels},
  journal = {J. Math. Phys.},
  volume  = {58},
  pages   = {102202},
  year    = {2017},
  doi     = {10.1063/1.4987135}
}

@article{Werner89,
  author  = {Werner, Reinhard F.},
  title   = {Quantum states with {E}instein--{P}odolsky--{R}osen correlations admitting a hidden-variable model},
  journal = {Phys. Rev. A},
  volume  = {40},
  pages   = {4277--4281},
  year    = {1989},
  doi     = {10.1103/PhysRevA.40.4277}
}

@article{Lloyd97,
  author  = {Lloyd, Seth},
  title   = {Capacity of the noisy quantum channel},
  journal = {Phys. Rev. A},
  volume  = {55},
  pages   = {1613--1622},
  year    = {1997},
  doi     = {10.1103/PhysRevA.55.1613}
}

@article{Devetak05,
  author  = {Devetak, Igor},
  title   = {The private classical capacity and quantum capacity of a quantum channel},
  journal = {IEEE Trans. Inf. Theory},
  volume  = {51},
  pages   = {44--55},
  year    = {2005},
  doi     = {10.1109/TIT.2004.839515}
}

@article{DW05,
  author  = {Devetak, Igor and Winter, Andreas},
  title   = {Distillation of secret key and entanglement from quantum states},
  journal = {Proc. R. Soc. A},
  volume  = {461},
  pages   = {207--235},
  year    = {2005},
  doi     = {10.1098/rspa.2004.1372}
}

@article{AF04,
  author  = {Alicki, Robert and Fannes, Mark},
  title   = {Continuity of quantum conditional information},
  journal = {J. Phys. A: Math. Gen.},
  volume  = {37},
  pages   = {L55--L57},
  year    = {2004},
  doi     = {10.1088/0305-4470/37/5/L01}
}

@article{Winter16,
  author  = {Winter, Andreas},
  title   = {Tight uniform continuity bounds for quantum entropies: conditional entropy, relative entropy distance and energy constraints},
  journal = {Commun. Math. Phys.},
  volume  = {347},
  pages   = {291--313},
  year    = {2016},
  doi     = {10.1007/s00220-016-2609-8}
}

@article{BDSW96,
  author  = {Bennett, Charles H. and DiVincenzo, David P. and Smolin, John A. and Wootters, William K.},
  title   = {Mixed-state entanglement and quantum error correction},
  journal = {Phys. Rev. A},
  volume  = {54},
  pages   = {3824--3851},
  year    = {1996},
  doi     = {10.1103/PhysRevA.54.3824}
}

@article{BBPSSW96,
  author  = {Bennett, Charles H. and Brassard, Gilles and Popescu, Sandu and Schumacher, Benjamin and Smolin, John A. and Wootters, William K.},
  title   = {Purification of noisy entanglement and faithful teleportation via noisy channels},
  journal = {Phys. Rev. Lett.},
  volume  = {76},
  pages   = {722--725},
  year    = {1996},
  doi     = {10.1103/PhysRevLett.76.722}
}

@article{PLOB17,
  author  = {Pirandola, Stefano and Laurenza, Riccardo and Ottaviani, Carlo and Banchi, Leonardo},
  title   = {Fundamental limits of repeaterless quantum communications},
  journal = {Nat. Commun.},
  volume  = {8},
  pages   = {15043},
  year    = {2017},
  doi     = {10.1038/ncomms15043}
}

@article{ML09,
  author  = {Myhr, Geir Ove and L{\"u}tkenhaus, Norbert},
  title   = {Spectrum conditions for symmetric extendible states},
  journal = {Phys. Rev. A},
  volume  = {79},
  pages   = {062307},
  year    = {2009},
  doi     = {10.1103/PhysRevA.79.062307}
}

@article{SSW08,
  author  = {Smith, Graeme and Smolin, John A. and Winter, Andreas},
  title   = {The quantum capacity with symmetric side channels},
  journal = {IEEE Trans. Inf. Theory},
  volume  = {54},
  pages   = {4208--4217},
  year    = {2008},
  doi     = {10.1109/TIT.2008.928269}
}

@article{SmithYard08,
  author  = {Smith, Graeme and Yard, Jon},
  title   = {Quantum communication with zero-capacity channels},
  journal = {Science},
  volume  = {321},
  pages   = {1812--1815},
  year    = {2008},
  doi     = {10.1126/science.1162242}
}

@article{GB02,
  author  = {Gurvits, Leonid and Barnum, Howard},
  title   = {Largest separable balls around the maximally mixed bipartite quantum state},
  journal = {Phys. Rev. A},
  volume  = {66},
  pages   = {062311},
  year    = {2002},
  doi     = {10.1103/PhysRevA.66.062311}
}

@article{MRW16,
  author  = {M{\"u}ller-Hermes, Alexander and Reeb, David and Wolf, Michael M.},
  title   = {Positivity of linear maps under tensor powers},
  journal = {J. Math. Phys.},
  volume  = {57},
  pages   = {015202},
  year    = {2016},
  doi     = {10.1063/1.4927070}
}

@article{CMW19,
  author  = {Christandl, Matthias and M{\"u}ller-Hermes, Alexander and Wolf, Michael M.},
  title   = {When do composed maps become entanglement breaking?},
  journal = {Ann. Henri Poincar{\'e}},
  volume  = {20},
  pages   = {2295--2322},
  year    = {2019},
  doi     = {10.1007/s00023-019-00774-7}
}

@article{CYT19,
  author  = {Chen, Lin and Yang, Yu and Tang, Wai-Shing},
  title   = {Positive-partial-transpose square conjecture for $n=3$},
  journal = {Phys. Rev. A},
  volume  = {99},
  pages   = {012337},
  year    = {2019},
  doi     = {10.1103/PhysRevA.99.012337}
}

@article{RJP18,
  author  = {Rahaman, Mizanur and Jaques, Samuel and Paulsen, Vern I.},
  title   = {Eventually entanglement breaking maps},
  journal = {J. Math. Phys.},
  volume  = {59},
  pages   = {062201},
  year    = {2018},
  doi     = {10.1063/1.5024385}
}

@article{Choi74,
  author  = {Choi, Man-Duen},
  title   = {A {S}chwarz inequality for positive linear maps on {$C^*$}-algebras},
  journal = {Illinois J. Math.},
  volume  = {18},
  pages   = {565--574},
  year    = {1974}
}

@article{CGL99,
  author  = {Cleve, Richard and Gottesman, Daniel and Lo, Hoi-Kwong},
  title   = {How to share a quantum secret},
  journal = {Phys. Rev. Lett.},
  volume  = {83},
  pages   = {648--651},
  year    = {1999},
  doi     = {10.1103/PhysRevLett.83.648}
}

@article{Masanes06,
  author  = {Masanes, Llu{\'\i}s},
  title   = {Asymptotic violation of {B}ell inequalities and distillability},
  journal = {Phys. Rev. Lett.},
  volume  = {97},
  pages   = {050503},
  year    = {2006},
  doi     = {10.1103/PhysRevLett.97.050503}
}

@article{Maurer93,
  author  = {Maurer, Ueli M.},
  title   = {Secret key agreement by public discussion from common information},
  journal = {IEEE Trans. Inf. Theory},
  volume  = {39},
  pages   = {733--742},
  year    = {1993},
  doi     = {10.1109/18.256484}
}

@article{VidalWerner02,
  author  = {Vidal, Guifr{\'e} and Werner, Reinhard F.},
  title   = {Computable measure of entanglement},
  journal = {Phys. Rev. A},
  volume  = {65},
  pages   = {032314},
  year    = {2002},
  doi     = {10.1103/PhysRevA.65.032314}
}

@article{HolevoWerner01,
  author  = {Holevo, Alexander S. and Werner, Reinhard F.},
  title   = {Evaluating capacities of bosonic {G}aussian channels},
  journal = {Phys. Rev. A},
  volume  = {63},
  pages   = {032312},
  year    = {2001},
  doi     = {10.1103/PhysRevA.63.032312}
}

@article{APE03,
  author  = {Audenaert, Koenraad and Plenio, Martin B. and Eisert, Jens},
  title   = {Entanglement cost under positive-partial-transpose-preserving operations},
  journal = {Phys. Rev. Lett.},
  volume  = {90},
  pages   = {027901},
  year    = {2003},
  doi     = {10.1103/PhysRevLett.90.027901}
}

@article{WangWilde23,
  author  = {Wang, Xin and Wilde, Mark M.},
  title   = {Exact entanglement cost of quantum states and channels under positive-partial-transpose-preserving operations},
  journal = {Phys. Rev. A},
  volume  = {107},
  pages   = {012429},
  year    = {2023},
  note    = {See also the authors' errata (Zenodo technical note, version 2, 2024)},
  doi     = {10.1103/PhysRevA.107.012429}
}

@article{Wilde18,
  author  = {Wilde, Mark M.},
  title   = {Entanglement cost and quantum channel simulation},
  journal = {Phys. Rev. A},
  volume  = {98},
  pages   = {042338},
  year    = {2018},
  doi     = {10.1103/PhysRevA.98.042338}
}

@article{AEJPVD01,
  author  = {Audenaert, Koenraad and Eisert, Jens and Jan{\'e}, Enric and Plenio, Martin B. and Virmani, Shashank and De Moor, Bart},
  title   = {Asymptotic relative entropy of entanglement},
  journal = {Phys. Rev. Lett.},
  volume  = {87},
  pages   = {217902},
  year    = {2001},
  doi     = {10.1103/PhysRevLett.87.217902}
}

@article{Watrous04,
  author  = {Watrous, John},
  title   = {Many copies may be required for entanglement distillation},
  journal = {Phys. Rev. Lett.},
  volume  = {93},
  pages   = {010502},
  year    = {2004},
  doi     = {10.1103/PhysRevLett.93.010502}
}

@article{CEMOPS15,
  author  = {Cubitt, Toby and Elkouss, David and Matthews, William and Ozols, Maris and P{\'e}rez-Garc{\'\i}a, David and Strelchuk, Sergii},
  title   = {Unbounded number of channel uses may be required to detect quantum capacity},
  journal = {Nat. Commun.},
  volume  = {6},
  pages   = {6739},
  year    = {2015},
  doi     = {10.1038/ncomms7739}
}

@phdthesis{Kretschmann07,
  author = {Kretschmann, Dennis},
  title  = {Information transfer through quantum channels},
  school = {Technische Universit{\"a}t Braunschweig},
  year   = {2007}
}

@article{HN09,
  author  = {Horodecki, Pawe{\l} and Nowakowski, Marcin L.},
  title   = {Simple test for quantum channel capacity},
  journal = {J. Phys. A: Math. Theor.},
  volume  = {42},
  pages   = {135306},
  year    = {2009},
  note    = {The arXiv version-2 comments withdraw the earlier channel-continuity claim},
  doi     = {10.1088/1751-8113/42/13/135306}
}

@article{BHHJS14,
  author  = {Badzi{\c{a}}g, Piotr and Horodecki, Karol and Horodecki, Micha{\l} and Jenkinson, Justin and Szarek, Stanis{\l}aw J.},
  title   = {Bound entangled states with extremal properties},
  journal = {Phys. Rev. A},
  volume  = {90},
  pages   = {012301},
  year    = {2014},
  doi     = {10.1103/PhysRevA.90.012301}
}

@article{SWRH20,
  author  = {Sakarya, Omer and Winczewski, Marek and Rutkowski, Adam and Horodecki, Karol},
  title   = {Hybrid quantum network design against unauthorized secret-key generation, and its memory cost},
  journal = {Phys. Rev. Research},
  volume  = {2},
  pages   = {043022},
  year    = {2020},
  doi     = {10.1103/PhysRevResearch.2.043022}
}

@article{ES16,
  author  = {Elkouss, David and Strelchuk, Sergii},
  title   = {Nonconvexity of private capacity and classical environment-assisted capacity of a quantum channel},
  journal = {Phys. Rev. A},
  volume  = {94},
  pages   = {040301},
  year    = {2016},
  doi     = {10.1103/PhysRevA.94.040301}
}

@misc{OpenAI26,
  author = {{OpenAI}},
  title  = {Entanglement with zero distillable secret key in local dimension ten},
  year   = {2026},
  note   = {manuscript of 27 September 2026, family 272},
  howpublished = {\href{https://github.com/openai/math}{github.com/openai/math}}
}

@misc{Pullagurla26,
  author = {Pullagurla, Aditya Reddy},
  title  = {Trace-preserving {PPT} channels in dimensions 17 and 16 from the dimension-ten pair of {OpenAI}, with squares that are not entanglement breaking if {OpenAI}'s {T}heorem 1.2 holds},
  year   = {2026},
  note   = {Zenodo preprint}
}

@book{Cox12,
  author    = {Cox, David A.},
  title     = {Galois Theory},
  edition   = {2nd},
  publisher = {Wiley},
  address   = {Hoboken},
  year      = {2012}
}

@article{DSSTT00,
  author  = {DiVincenzo, David P. and Shor, Peter W. and Smolin, John A. and Terhal, Barbara M. and Thapliyal, Ashish V.},
  title   = {Evidence for bound entangled states with negative partial transpose},
  journal = {Phys. Rev. A},
  volume  = {61},
  pages   = {062312},
  year    = {2000},
  doi     = {10.1103/PhysRevA.61.062312}
}

@article{DCLB00,
  author  = {D{\"u}r, Wolfgang and Cirac, J. Ignacio and Lewenstein, Maciej and Bru{\ss}, Dagmar},
  title   = {Distillability and partial transposition in bipartite systems},
  journal = {Phys. Rev. A},
  volume  = {61},
  pages   = {062313},
  year    = {2000},
  doi     = {10.1103/PhysRevA.61.062313}
}

@misc{Christandl12,
  author = {Christandl, Matthias},
  title  = {{PPT} square conjecture},
  year   = {2012},
  howpublished = {Problem session, Banff International Research Station workshop ``Operator structures in quantum information theory''},
  note   = {Problem G}
}

@misc{He26,
  author = {He, Zixuan},
  title  = {Arbitrarily large link key, zero repeater key: two {PPT} barriers in quantum networks},
  year   = {2026},
  howpublished = {Zenodo preprint, \href{https://doi.org/10.5281/zenodo.23200366}{doi:10.5281/zenodo.23200366}},
  note   = {7 October 2026}
}

@article{BCHW15,
  author  = {B{\"a}uml, Stefan and Christandl, Matthias and Horodecki, Karol and Winter, Andreas},
  title   = {Limitations on quantum key repeaters},
  journal = {Nat. Commun.},
  volume  = {6},
  pages   = {6908},
  year    = {2015},
  doi     = {10.1038/ncomms7908}
}

@article{CF17,
  author  = {Christandl, Matthias and Ferrara, Roberto},
  title   = {Private states, quantum data hiding, and the swapping of perfect secrecy},
  journal = {Phys. Rev. Lett.},
  volume  = {119},
  pages   = {220506},
  year    = {2017},
  doi     = {10.1103/PhysRevLett.119.220506}
}

@article{Smith08,
  author  = {Smith, Graeme},
  title   = {Private classical capacity with a symmetric side channel and its application to quantum cryptography},
  journal = {Phys. Rev. A},
  volume  = {78},
  pages   = {022306},
  year    = {2008},
  doi     = {10.1103/PhysRevA.78.022306}
}

@article{leditzky2017useful,
  title={Useful states and entanglement distillation},
  author={Leditzky, Felix and Datta, Nilanjana and Smith, Graeme},
  journal={IEEE Transactions on Information Theory},
  volume={64},
  number={7},
  pages={4689--4708},
  year={2017},
  publisher={IEEE}
}

@article{AlickiFannes2004,
  author        = {Alicki, Robert and Fannes, Mark},
  title         = {Continuity of quantum conditional information},
  journal       = {Journal of Physics A: Mathematical and General},
  volume        = {37},
  number        = {5},
  pages         = {L55--L57},
  year          = {2004},
  doi           = {10.1088/0305-4470/37/5/L01},
  eprint        = {quant-ph/0312081},
  archivePrefix = {arXiv}
}

@article{Winter2016,
  author        = {Winter, Andreas},
  title         = {Tight Uniform Continuity Bounds for Quantum Entropies:
                   Conditional Entropy, Relative Entropy Distance
                   and Energy Constraints},
  journal       = {Communications in Mathematical Physics},
  volume        = {347},
  number        = {1},
  pages         = {291--313},
  year          = {2016},
  doi           = {10.1007/s00220-016-2609-8},
  eprint        = {1507.07775},
  archivePrefix = {arXiv},
  primaryClass  = {quant-ph}
}

@article{sen2005entanglement,
  title={Entanglement swapping of noisy states: A kind of superadditivity in nonclassicality},
  author={Sen, Aditi and Sen, Ujjwal and Brukner, {\v{C}}aslav and Bu{\v{z}}ek, Vladim{\'\i}r and {\.Z}ukowski, Marek},
  journal={Physical Review A—Atomic, Molecular, and Optical Physics},
  volume={72},
  number={4},
  pages={042310},
  year={2005},
  publisher={APS}
}

@article{navascues2011activation,
  title={Activation of nonlocal quantum resources},
  author={Navascu{\'e}s, Miguel and V{\'e}rtesi, Tam{\'a}s},
  journal={Physical Review Letters},
  volume={106},
  number={6},
  pages={060403},
  year={2011},
  publisher={APS}
}
\SMstart
\begin{center}
{\large\bfseries Supplemental Material}\\[4pt]
{\bfseries Secret key cannot pass through two positive-partial-transpose channels}\\[2pt]
Siddhartha Das, Stefan B\"auml, Karol Horodecki
\end{center}
\medskip

\noindent This Supplemental Material contains complete proofs of the results stated in the Letter, together with a number of further results, the finite data behind every all-copy statement, and the open problems. Theorem numbers of the form ``Theorem~1'' refer to the Letter; results proved only here are numbered S1, S2, \dots\ Sections~\ref{sec:smprelim} and~\ref{sec:smcertificates} set up the certificate method; Sec.~\ref{sec:smcomp} proves Theorem~\ref{thm:main} and its repeater and network extensions; Sec.~\ref{sec:smrank} proves Theorem~\ref{thm:rank}; Secs.~\ref{sec:smwerner}--\ref{sec:smext} prove Theorems~\ref{thm:werner}--\ref{thm:pq} and Proposition~\ref{prop:cand}; Secs.~\ref{sec:smkernel}--\ref{sec:smppt2} contain the kernel recursion, the certificate for $\seed$, and the dimension-ten PPT-composition counterexample with an exact certificate; Sec.~\ref{sec:smopen} collects open problems. Every all-copy statement rests on exactly two imported inputs: the all-copy undistillability of $\seed$~\cite{Faisal26} and the zero-key theorem for the certified family~\cite{Blakaj26}. Finite-copy and finite-horizon statements are proved from scratch.

\section{Conventions and two tools}\label{sec:smprelim}

All Hilbert spaces are finite dimensional and logarithms are to base two; $\hb(x)=-x\log x-(1-x)\log(1-x)$. On $\C^d\otimes\C^d$ we write $\Fd$ for the swap operator, $\ket{u_d}=\sum_i\ket{ii}$, $\ket{\phi_d}=\ket{u_d}/\sqrt d$, $\Phi_d=\ketbra{\phi_d}{\phi_d}$, and $P^{\pm}_d=(I\pm\Fd)/2$ for the symmetric and antisymmetric projectors, of ranks $d(d\pm1)/2$. The partial transpose on Bob's systems is $X^{\PT}$; thus $\Fd^{\PT}=\ketbra{u_d}{u_d}=d\Phi_d$. A state is PPT if $\rho^{\PT}\ge0$ and NPT otherwise. The Schmidt rank of a vector is $\SR(v)$, and the Schmidt number $\SN(\tau)$ of a positive operator is the minimum over decompositions $\tau=\sum_j\ketbra{v_j}{v_j}$ of $\max_j\SR(v_j)$. A Hermitian operator $H$ is \emph{$r$-block positive} if $\bra vH\ket v\ge0$ whenever $\SR(v)\le r$. Trace, Hilbert--Schmidt, operator and diamond norms are $\norm\cdot_1,\norm\cdot_2,\norm\cdot_\infty,\norm\cdot_\diamond$; the trace distance is $\delta(\rho,\sigma)=\tfrac12\norm{\rho-\sigma}_1$, and diamond-norm distances carry no factor $\tfrac12$ unless stated.

\paragraph{Werner states.} For $-1\le f\le1$,
\begin{equation}\label{eq:werner}
W_d(f)=\frac{1+f}{2}\,\frac{P^+_d}{d(d+1)/2}+\frac{1-f}{2}\,\frac{P^-_d}{d(d-1)/2}=\frac{(d-f)I+(df-1)\Fd}{d(d^2-1)},\qquad \tr(\Fd W_d(f))=f .
\end{equation}
Its partial transpose $W_d(f)^{\PT}=[(d-f)I+(df-1)d\Phi_d]/[d(d^2-1)]$ has eigenvalue $f/d$ on $\phi_d$; so $W_d(f)$ is NPT if and only if $f<0$, and separable if and only if $f\ge0$~\cite{Werner89}. In the parametrisation $W_d(\beta)=(I-\beta\Fd)/(d^2-d\beta)$ of~\cite{Faisal26}, $f=(1-d\beta)/(d-\beta)$. The reference state \eqref{eq:seed} is $W_8(-1/181)$; its eigenvalues are $20/1448$ (multiplicity $36$) and $26/1448$ (multiplicity $28$), it has full rank, and $\seed^{\PT}=(23I-24\Phi_8)/1448$ has the single negative eigenvalue $-1/1448$.

\paragraph{Distillation, key and private states.} $\ED(\rho)$ and $\KD(\rho)$ are the optimal asymptotic rates of ebits and of secret bits obtainable from $\rho^{\otimes n}$ by LOCC with vanishing error, where Eve holds a purification of the input and the public transcript. Measuring ebits yields secret bits, so $0\le\ED\le\KD$. A private state of key dimension $m$ is $\gamma_m=U(\Phi_m\otimes\sigma_S)U^\dagger$ with a twisting unitary $U=\sum_{a,b}\ketbra{ab}{ab}\otimes U_{ab}$ on the shield $S=S_AS_B$~\cite{HHHO05,HHHO09}; its privacy test is $\Pi_m=U(\Phi_m\otimes I_S)U^\dagger$, and $\KD$ equals the optimal rate of private-state distillation, with shields allowed to grow with the block length~\cite{HHHO09}. The distillability criterion of~\cite{HHH98} reads
\begin{equation}\label{eq:distcrit}
\ED(\rho)>0\iff\exists\,n\ge1,\ \exists\,v\ \text{with}\ \SR(v)\le2:\ \bra v(\rho^{\PT})^{\otimes n}\ket v<0 .
\end{equation}
We call $\rho$ \emph{$n$-undistillable} if $(\rho^{\PT})^{\otimes n}$ is $2$-block positive. Local product filters and sums of product-Kraus branches preserve $n$-undistillability, because the adjoint of a product operator maps Schmidt-rank-two vectors to Schmidt-rank-two vectors.

\paragraph{Channels and capacities.} The normalised Choi state of $\cN\colon\cB(\C^a)\to\cB(\C^b)$ is $J_\cN=(\id\otimes\cN)(\Phi_a)$, with $\tr_BJ_\cN=I/a$ and $\cN(X)=a\tr_A[(X^T\otimes I)J_\cN]$. $Q$ and $P$ are the unassisted quantum and private capacities~\cite{Lloyd97,Devetak05}; $\Qtw$ and $\Ptw$ allow unlimited two-way public classical communication and no preshared entanglement or key, so that $\Ptw$ is the secret-key-agreement capacity. $Q^{(1)}(\cN)=\max_\rho[S(\cN(\rho))-S(\cN^c(\rho))]$ and $P^{(1)}(\cN)=\sup\{I(X;B)-I(X;E)\}$ are the one-letter quantities, with $Q\ge Q^{(1)}$ and $P\ge P^{(1)}$. A channel is antidegradable if its complement can simulate it; antidegradable channels have $Q=P=0$~\cite{Smith08}, and tensor products of antidegradable channels are antidegradable. A channel is PPT if $J_\cN$ is PPT, equivalently if $T\circ\cN$ is completely positive; PPT channels have $\Qtw=0$~\cite{HHH00}.

\begin{lemma}[Heralded Choi substitution]\label{lem:choi}
Let $U_\cN\colon A\to BE$ be a Stinespring isometry of $\cN$, let $a=\dim A$, and let $\ket{\Psi_\cN}=(\id\otimes U_\cN)\ket{\phi_a}$. For every state $\ket\psi_{RA}$,
\begin{equation}
(\bra{\phi_a}_{AA'}\otimes I_{RBE})\bigl(\ket\psi_{RA}\otimes\ket{\Psi_\cN}_{A'BE}\bigr)=a^{-1}(\id_R\otimes U_\cN)\ket\psi_{RA}.
\end{equation}
Hence a local Bell projection at the sender reproduces one channel use, including its environment, with input-independent probability $a^{-2}$. Replacing every use in a fixed $n$-use adaptive protocol by such a projection reproduces the exact global output of the protocol, conditioned on all projections succeeding, as the output of a separable operation applied to $J_\cN^{\otimes n}$ and the initial state, with success probability $a^{-2n}$.
\end{lemma}
\begin{proof}
Expand $\ket\psi=\sum_i\ket{r_i}\ket i$ and $\ket{\Psi_\cN}=a^{-1/2}\sum_k\ket k\,U_\cN\ket k$; the Bell contraction gives $a^{-1}\delta_{ik}$.
\end{proof}

The substitution is probabilistic, not a deterministic teleportation simulation; its success probability must be tracked whenever positive rates are compared, but it transfers every obstruction that holds on each nonzero branch, which is all that is needed below.
\section{From a finite certificate to zero key}\label{sec:smcertificates}

This section isolates the finite object behind the results of~\cite{Faisal26,Blakaj26} and derives its all-copy consequences in the shortest form we know. Later sections use it only through Theorem~\ref{thm:zerokey}, Proposition~\ref{prop:FE}, Corollary~\ref{cor:bell} and Theorems~\ref{thm:choi}--\ref{thm:adaptive}.

\subsection{Certificates and the family \texorpdfstring{$\cZ$}{Zcert}}

\begin{definition}[Certificate~\cite{Blakaj26}]\label{def:cert}
A \emph{certificate} for a positive operator $R\neq0$ on $A\otimes B$ consists of auxiliary spaces $A_0,B_0$, CP maps $L\colon\cB(A_0)\to\cB(A)$ and $M\colon\cB(B_0)\to\cB(B)$, a vector $\chi\in A_0\otimes B_0$ and a Hermiticity-preserving map $\cS\colon\cB(A_0\otimes B_0)\to\cB(A\otimes B)$ such that, with $\cC=L\otimes M$ and $T$ the transpose on $A_0\otimes B_0$,
\begin{equation}\label{eq:C}
\cC+\cS\ \text{and}\ \cC-\cS\ \text{are CP},\qquad \cS\circ T\ \text{is CP},\qquad \cS(\ketbra\chi\chi)=\cC(\ketbra\chi\chi)=R .
\end{equation}
The state $R/\tr R$ is then called \emph{represented}, and $\cZ$ is the trace-norm closure of the set of represented states.
\end{definition}

The transpose in \eqref{eq:C} acts on the whole auxiliary input, not on $B_0$ alone, and the vector $\chi$ is part of the representation rather than a resource available to the parties. In the input-first Choi convention $J_\cA=\sum_{a,b}\ketbra ab\otimes\cA(\ketbra ab)$, condition \eqref{eq:C} reads
\begin{equation}\label{eq:CJ}
J_\cC\pm Q\ge0,\qquad Q^{\PT_{\mathrm{in}}}\ge0,\qquad (J_\cC-Q)(\ket{\bar\chi}\otimes I)=0 ,
\end{equation}
with $Q=J_\cS$; this is the form in which the certificate for $\seed$ is recorded in Sec.~\ref{sec:smcert}.

\begin{lemma}[Matching]\label{lem:matching}
Let $D=\cC-\cS=\sum_\mu K_\mu(\cdot)K_\mu^\dagger$. Then $K_\mu\chi=0$ for every $\mu$. Hence $D(\ketbra v\chi)=D(\ketbra\chi v)=0$ for every vector $v$, and for every decomposition $\chi=v+w$,
\begin{equation}\label{eq:match}
D(\ketbra vv)=D(\ketbra ww)=-D(\ketbra vw)=-D(\ketbra wv)=:Z\ge0 .
\end{equation}
\end{lemma}
\begin{proof}
$0=D(\ketbra\chi\chi)=\sum_\mu\ketbra{K_\mu\chi}{K_\mu\chi}$ forces $K_\mu\chi=0$. Expanding $0=D(\ketbra v\chi)=D(\ketbra vv)+D(\ketbra vw)$ and $0=D(\ketbra\chi w)=D(\ketbra vw)+D(\ketbra ww)$ gives \eqref{eq:match}.
\end{proof}

\begin{proposition}[Closure properties~\cite{Blakaj26}]\label{prop:closure}
$\cZ$ contains all separable states, is convex, is closed under tensor products, and contains every normalised nonzero output $\Lambda(\rho)/\tr\Lambda(\rho)$ of a separable CP map $\Lambda$ applied to $\rho\in\cZ$.
\end{proposition}
\begin{proof}
A product state $\ketbra aa\otimes\ketbra bb$ is represented with $A_0=B_0=\C$, $\chi=1$, $L(x)=x\ketbra aa$, $M(y)=y\ketbra bb$ and $\cS=\cC$. Given two certificates, put $\cA_i=(\cC_i+\cS_i)/2$ and $\cB_i=(\cC_i-\cS_i)/2$; then
\begin{equation}
\cC_1\otimes\cC_2+\cS_1\otimes\cS_2=2(\cA_1\otimes\cA_2+\cB_1\otimes\cB_2),\qquad
\cC_1\otimes\cC_2-\cS_1\otimes\cS_2=2(\cA_1\otimes\cB_2+\cB_1\otimes\cA_2)
\end{equation}
are CP, $(\cS_1\otimes\cS_2)\circ T$ is CP, and both sides of \eqref{eq:C} agree on $\chi_1\otimes\chi_2$; so represented operators are closed under tensor products. For nonnegative sums $\sum_it_iR_i$ take direct sums $A_0=\bigoplus_iA_0^{(i)}$, $B_0=\bigoplus_iB_0^{(i)}$ with inclusions $V_i,W_i$, and put $L=\sum_iL_i\circ\mathrm{Ad}_{V_i^\dagger}$, $M=\sum_iM_i\circ\mathrm{Ad}_{W_i^\dagger}$, $\cS=\sum_i\cS_i\circ\mathrm{Ad}_{(V_i\otimes W_i)^\dagger}$ and $\chi=\sum_i\sqrt{t_i}(V_i\otimes W_i)\chi_i$. On a matched sector $(i,i)$ the map $\cC\pm\cS$ equals $\cC_i\pm\cS_i$, on an unmatched sector $(i,j)$ it equals $L_i\otimes M_j$; all are CP, $\cS\circ T$ is CP, and $\cC(\ketbra\chi\chi)=\sum_it_iR_i=\cS(\ketbra\chi\chi)$ because the cross terms $\ketbra{\chi_i}{\chi_j}$ with $i\neq j$ are annihilated both by $\cS$ (block diagonal) and by $\cC=L\otimes M$ (which discards off-diagonal sectors). Convexity follows by normalisation. A product Kraus branch $X\mapsto(K_A\otimes K_B)X(K_A\otimes K_B)^\dagger$ composed after $L$, $M$ and $\cS$ gives a certificate for the branch output, and sums of branches use the cone property. Trace-norm limits preserve all statements proved below, since both sides of every inequality are continuous.
\end{proof}

\subsection{Block inequalities}

\begin{lemma}[Block Cauchy--Schwarz]\label{lem:blockCS}
If $\bigl(\begin{smallmatrix}A&Z\\Z^\dagger&B\end{smallmatrix}\bigr)\ge0$ and $P_0,P_1\ge0$, then $\norm{\sqrt{P_0}Z\sqrt{P_1}}_1\le\sqrt{\tr(P_0A)\tr(P_1B)}$.
\end{lemma}
\begin{proof}
Positivity gives $Z=UV^\dagger$ with $A=UU^\dagger$ and $B=VV^\dagger$, so $\sqrt{P_0}Z\sqrt{P_1}=(\sqrt{P_0}U)(\sqrt{P_1}V)^\dagger$, and $\norm{XY^\dagger}_1\le\norm X_2\norm Y_2$.
\end{proof}

\begin{lemma}[Reflected block inequality]\label{lem:reflected}
For every certificate and every decomposition $\chi=v+w$,
\begin{equation}\label{eq:RB}
\begin{pmatrix}\cC(\ketbra ww)&\cC(\ketbra vw)\\ \cC(\ketbra wv)&\cC(\ketbra vv)\end{pmatrix}\ge0 .
\end{equation}
\end{lemma}
\begin{proof}
Since $(\ketbra vw)^T=\ketbra{\bar w}{\bar v}$, complete positivity of $\cS\circ T$ applied to the positive block matrix with entries $\ketbra{\bar x}{\bar y}$, $x,y\in\{w,v\}$, gives $\bigl(\begin{smallmatrix}\cS(\ketbra ww)&\cS(\ketbra vw)\\ \cS(\ketbra wv)&\cS(\ketbra vv)\end{smallmatrix}\bigr)\ge0$. By \eqref{eq:match}, $\cC=\cS+D$ adds $\bigl(\begin{smallmatrix}Z&-Z\\-Z&Z\end{smallmatrix}\bigr)\ge0$.
\end{proof}

The diagonal blocks in \eqref{eq:RB} appear in the order opposite to the one given by ordinary complete positivity of $\cC$; this reversal is what the certificate provides.

\begin{lemma}[Four-effect bound, raw form]\label{lem:raw}
Let $\rho\in\cZ$ on $A\otimes B$, let $X_0,X_1\ge0$ on $A$ and $Y_0,Y_1\ge0$ on $B$, and put $D_{ij}=X_i\otimes Y_j$, $p_{ij}=\tr(D_{ij}\rho)$ and $x=\norm{\sqrt{D_{00}}\rho\sqrt{D_{11}}}_1$. Then
\begin{equation}\label{eq:raw}
x\le\sqrt{p_{00}p_{01}}+\sqrt{p_{10}p_{11}}+2\sqrt{p_{01}p_{10}} .
\end{equation}
\end{lemma}
The four-effect inequality originates in~\cite{OpenAI26} for local PPT maps and in~\cite[Lemma~5]{Faisal26}; the form for the whole family $\cZ$ is due to~\cite{Blakaj26}. We include a proof for completeness.
\begin{proof}
By continuity it suffices to treat a represented $R$, the inequality being homogeneous. Pull the effects back, $E_i=L^\dagger(X_i)$ and $G_j=M^\dagger(Y_j)$, so that $p_{ij}=\bra\chi E_i\otimes G_j\ket\chi$. Let $H=E_0+E_1$, let $N=H^{-1/2}$ on $\supp H$ and $N=I$ on $\ker H$, and put $E_i'=NE_iN$. The operators $E_0',E_1'$ are positive and sum to the support projection of $H$, so they commute; let $P$ be the spectral projector of $E_0'-E_1'$ onto $[0,\infty)$ and set
\begin{equation}
v=(NPN^{-1}\otimes I)\chi,\qquad w=(N(I-P)N^{-1}\otimes I)\chi .
\end{equation}
With $a_{ij}=\bra vE_i\otimes G_j\ket v$ and $b_{ij}=\bra wE_i\otimes G_j\ket w$, the cross terms $\bra vE_i\otimes G_j\ket w$ vanish because $NE_iN=E_i'$ commutes with $P$, and $P(E_0'-E_1')P\ge0\ge(I-P)(E_0'-E_1')(I-P)$ gives
\begin{equation}\label{eq:split}
p_{ij}=a_{ij}+b_{ij},\qquad a_{0j}\ge a_{1j},\qquad b_{0j}\le b_{1j}.
\end{equation}
Now $R=\cC(\ketbra vv)+\cC(\ketbra ww)+\cC(\ketbra vw)+\cC(\ketbra wv)$. Lemma~\ref{lem:blockCS}, applied to the positive block matrix with all four blocks equal to $\cC(\ketbra vv)$ (respectively $\cC(\ketbra ww)$), bounds the two diagonal terms by $\sqrt{a_{00}a_{11}}$ and $\sqrt{b_{00}b_{11}}$. Complete positivity of $\cC$ gives $\bigl(\begin{smallmatrix}\cC(\ketbra ww)&\cC(\ketbra wv)\\ \cC(\ketbra vw)&\cC(\ketbra vv)\end{smallmatrix}\bigr)\ge0$, which together with \eqref{eq:RB} bounds each of the cross terms $\cC(\ketbra wv)$ and $\cC(\ketbra vw)$ by $\sqrt{b_{00}a_{11}}$. The triangle inequality and \eqref{eq:split} give
$x\le\sqrt{a_{00}a_{11}}+\sqrt{b_{00}b_{11}}+2\sqrt{b_{00}a_{11}}\le\sqrt{p_{00}p_{01}}+\sqrt{p_{10}p_{11}}+2\sqrt{p_{10}p_{01}}$, using $a_{11}\le a_{01}\le p_{01}$, $b_{00}\le b_{10}\le p_{10}$, $a_{00}\le p_{00}$ and $b_{11}\le p_{11}$.
\end{proof}

\subsection{Zero key through Eve's conditional states}

\begin{theorem}[Direct zero-key proof with a fixed gap]\label{thm:zerokey}
Let $\rho\in\cZ$. For every finite LOCC protocol acting on $\rho^{\otimes n}$ whose output contains one candidate secret bit held by each party, with Eve holding a purification of $\rho^{\otimes n}$ and the public transcript, the output is at trace-norm distance at least $1/5$ (trace distance at least $1/10$) from every ideal secret bit $\tfrac12\sum_i\ketbra{ii}{ii}\otimes\omega_E$. Consequently $\KD(\rho)=\ED(\rho)=0$ for every $\rho\in\cZ$.
\end{theorem}
The same constant $1/5$ appears in~\cite{He26} for the endpoint outputs of PPT links through a repeater.
\begin{proof}
Write $\varrho=\rho^{\otimes n}\in\cZ$ and purify it canonically, $\ket\psi=\sum_k\sqrt\varrho\ket k\otimes\ket k_E$. For a fixed transcript $t$, the complete operations of the two parties are products of CP maps, so the overall effects producing the bit values $i,j$ are products $X_{it}\otimes Y_{jt}$ of positive operators, and Eve's unnormalised conditional state is
\begin{equation}
E_{ijt}=\tr_{AB}\bigl[(X_{it}\otimes Y_{jt}\otimes I)\ketbra\psi\psi\bigr]=\bigl(\sqrt\varrho(X_{it}\otimes Y_{jt})\sqrt\varrho\bigr)^T .
\end{equation}
Let $f(A,B)=\norm{\sqrt A\sqrt B}_1$ denote the root fidelity of positive operators. The polar decomposition $\sqrt\varrho\sqrt D=\sqrt{\sqrt\varrho D\sqrt\varrho}\,V$ gives $f(E_{00t},E_{11t})=\norm{\sqrt{D_{00t}}\,\varrho\,\sqrt{D_{11t}}}_1$, which Lemma~\ref{lem:raw} bounds by $\sqrt{p_{00t}p_{01t}}+\sqrt{p_{10t}p_{11t}}+2\sqrt{p_{01t}p_{10t}}$. The transcript is an orthogonal classical register in Eve's hands, so $E_{ij}=\bigoplus_tE_{ijt}$, and root fidelity is additive over direct sums. Summing over $t$ and applying Cauchy--Schwarz to each of the three sums gives, with $p_{ij}=\sum_tp_{ijt}$ and $c=p_{01}+p_{10}$,
\begin{equation}\label{eq:fbound}
f(E_{00},E_{11})\le\sqrt{p_{00}p_{01}}+\sqrt{p_{10}p_{11}}+2\sqrt{p_{01}p_{10}}\le\sqrt{(1-c)c}+c .
\end{equation}
Correctness requires $c\to0$, while secrecy requires $E_{00},E_{11}\to\omega_E/2$, whose root fidelity is $1/2$; this already proves $\KD(\rho)=0$. For the explicit gap, let the trace-norm error to the ideal bit be $\epsilon=a+b+c$ with $a=\norm{E_{00}-\omega_E/2}_1$ and $b=\norm{E_{11}-\omega_E/2}_1$. Since $\tr E_{00}+\tr E_{11}=1-c$, we have $a+b\ge c$, so $c\le\epsilon/2$. The Fuchs--van de Graaf inequality for positive operators, $f(A,B)\ge\tfrac12(\tr A+\tr B-\norm{A-B}_1)$ (apply $\abs{p-q}\ge(\sqrt p-\sqrt q)^2$ to the measurement attaining the Bhattacharyya form of $f$), gives $f(E_{00},E_{11})\ge(1-c-a-b)/2=(1-\epsilon)/2$. If $\epsilon\ge1/2$ there is nothing to prove; otherwise $c\le\epsilon/2\le1/4$, the right side of \eqref{eq:fbound} is increasing on $[0,1/4]$, and
\begin{equation}
\frac{1-\epsilon}{2}\le\sqrt{\frac\epsilon2\Bigl(1-\frac\epsilon2\Bigr)}+\frac\epsilon2\iff1-2\epsilon\le\sqrt{2\epsilon-\epsilon^2}\iff(5\epsilon-1)(\epsilon-1)\le0 ,
\end{equation}
hence $\epsilon\ge1/5$. The bound is uniform in $n$, in the transcript, in the shield dimensions and in all success branches, so no positive key rate is achievable; $\ED\le\KD$ gives the last claim.
\end{proof}

The proof uses neither effect rescaling nor a tensor-power limit nor the private-state formulation. Those ingredients of~\cite{Blakaj26} give sharper constants, two of which are used later; we record them with short proofs.

\begin{proposition}[Optimised four-effect inequality and privacy-test bound~\cite{Blakaj26}]\label{prop:FE}
In the setting of Lemma~\ref{lem:raw},
\begin{equation}\label{eq:FE}
\norm{\sqrt{D_{00}}\rho\sqrt{D_{11}}}_1\le(p_{00}p_{01}p_{10}p_{11})^{1/4}.
\end{equation}
Consequently every $\omega\in\cZ$ on key systems of dimension $m$ with arbitrary shields obeys the privacy-test bound \eqref{eq:PT} of the Letter, $\tr(\Pi_m\omega)\le(1+\sqrt m)/(2m)$, and, with $E_{\mathrm{cert}}(\rho)=\inf_{\sigma\in\cZ}D(\rho\|\sigma)$ and $E^\infty_{\mathrm{cert}}$ its regularisation, $\KD(\rho)\le2E^\infty_{\mathrm{cert}}(\rho)\le2E_{\mathrm{cert}}(\rho)$ for every state $\rho$.
\end{proposition}
\begin{proof}
Replacing $X_0,X_1$ by $tX_0,t^{-1}X_1$ in \eqref{eq:raw} leaves $x$ unchanged and multiplies $p_{0j},p_{1j}$ by $t,t^{-1}$; minimising over $t>0$ gives $x\le2g+2h$ with $g=(p_{00}p_{01}p_{10}p_{11})^{1/4}$ and $h=\sqrt{p_{01}p_{10}}$. Applying this to $\rho^{\otimes r}$ with effects $D_{ij}^{\otimes r}$ gives $x^r\le2g^r+2h^r$, hence $x\le\max(g,h)$. Ordinary positivity gives $x\le\sqrt{p_{00}p_{11}}=g^2/h$ when $h>0$; if $h\le g$ the first bound gives $x\le g$, and if $h>g$ the second gives $x<g$. Zero weights follow by limits.

For the privacy-test bound, write $X_{ab,ce}=\bra{ab}\omega\ket{ce}$ for the shield blocks and $p_{ab}=\tr X_{ab,ab}$. Taking $X_0=\ketbra ii\otimes I$, $X_1=\ketbra jj\otimes I$ and the same on Bob's side, \eqref{eq:FE} reads $\norm{X_{ii,jj}}_1\le(p_{ii}p_{ij}p_{ji}p_{jj})^{1/4}$. With $\Pi_m=\frac1m\sum_{i,j}\ketbra{ii}{jj}\otimes U_{ii}U_{jj}^\dagger$ and $t=\sum_ip_{ii}$,
\begin{equation}
m\tr(\Pi_m\omega)\le t+\sum_{i\neq j}(p_{ii}p_{ij}p_{ji}p_{jj})^{1/4}\le t+\sqrt{\Bigl(\sum_{i\neq j}\sqrt{p_{ii}p_{jj}}\Bigr)\Bigl(\sum_{i\neq j}\sqrt{p_{ij}p_{ji}}\Bigr)}\le t+\sqrt{(m-1)t(1-t)} ,
\end{equation}
using $(\sum_i\sqrt{p_{ii}})^2\le mt$ and $2\sqrt{p_{ij}p_{ji}}\le p_{ij}+p_{ji}$. Writing $t=(1+s)/2$, Cauchy--Schwarz gives $s+\sqrt{m-1}\sqrt{1-s^2}\le\sqrt m$, which is \eqref{eq:PT}.

For the last claim, let a protocol on $\rho^{\otimes n}$ reach privacy-test acceptance $p\ge1-\varepsilon$ for key dimension $m=2^{nR}$, with $\varepsilon\le1/2$. For any $\sigma_n\in\cZ$ the same protocol and test accept with probability $q\le(1+\sqrt m)/(2m)\le m^{-1/2}$, by Proposition~\ref{prop:closure} and \eqref{eq:PT}. Data processing gives $D(\rho^{\otimes n}\|\sigma_n)\ge D_{\mathrm{bin}}(p\|q)\ge p\log(1/q)-\hb(p)\ge\tfrac{1-\varepsilon}2nR-\hb(\varepsilon)$. Dividing by $n$ and letting $\varepsilon\to0$ proves $R\le2E^\infty_{\mathrm{cert}}(\rho)$; subadditivity of $E_{\mathrm{cert}}$ under tensor products (tensor closure of $\cZ$) gives the last inequality.
\end{proof}

\begin{corollary}[Sharp Bell ceiling]\label{cor:bell}
Let $\ED(\rho)=0$ (in particular, $\rho\in\cZ$). Every normalised nonzero output $\omega$ of a separable operation applied to $\rho^{\otimes n}$, for any $n$, satisfies $\tr(\Phi_m\omega)\le1/m$ for every $m\ge2$; for a $k$-qubit target, $\tr(\Phi_{2^k}\omega)\le2^{-k}$. The value $1/m$ is attained by separable outputs.
\end{corollary}
\begin{proof}
Suppose $F=\tr(\Phi_m\omega)>1/m$ where $\omega$ is the result of a separable operation applied to $\rho^{\otimes n}$. Isotropic twirling (an LOCC operation with shared randomness) gives $\omega_F=aI+b\Phi_m$ with $a=(1-F)/(m^2-1)$ and $b=(m^2F-1)/(m^2-1)$, whose partial transpose $aI+(b/m)F_m$ has antisymmetric eigenvalue $a-b/m<0$ exactly when $F>1/m$. Projecting both parties onto two common basis coordinates gives, with nonzero probability, a two-qubit state with the same negative partial-transpose eigenvalue, and two-qubit NPT states are distillable~\cite{HHH97}. Repeating this fixed finite block gives $\ED(\rho)>0$, a contradiction, since for $\rho\in\cZ$ the distillable entanglement cannot be increased by separable operations. The product state $\ket{11}$ attains $1/m$.
\end{proof}

For $m=2$ this sharpens the uniform Bell ceiling $(1+\sqrt2)/4$ stated in~\cite{Faisal26} to $1/2$, as an operational consequence of all-copy undistillability (it is not an independent route to the certificate).

\subsection{Zero capacity is a Choi-state property}

\begin{theorem}[Zero-capacity Choi equivalences]\label{thm:choi}
For every channel $\cN$ with normalised Choi state $J_\cN$,
\begin{equation}
\Qtw(\cN)=0\iff\ED(J_\cN)=0,\qquad\Ptw(\cN)=0\iff\KD(J_\cN)=0 .
\end{equation}
If $\cN$ is teleportation covariant, so that its Choi state simulates it deterministically by teleportation, then $\Qtw(\cN)=\ED(J_\cN)$ and $\Ptw(\cN)=\KD(J_\cN)$.
\end{theorem}
\begin{proof}
Let $a$ be the input dimension of $\cN$. Alice can prepare a
maximally entangled state locally and send one subsystem through
$\cN$, thereby generating one copy of $J_\cN$ per channel use.
Applying entanglement- or key-distillation protocols to the
resulting Choi states gives
\begin{equation*}
\Qtw(\cN)\ge\ED(J_\cN),
\qquad
\Ptw(\cN)\ge\KD(J_\cN).
\end{equation*}
For the first inequality, distilled ebits can be used to
teleport quantum information, since classical communication
is free. These inequalities hold for every channel.

Conversely, suppose that $\Qtw(\cN)>0$. Fix a finite adaptive
protocol with $n$ channel uses whose two-qubit output $\zeta$
satisfies $\tr(\Phi_2\zeta)>1/2$. Lemma~\ref{lem:choi} replaces
each channel use by a local heralded Bell projection on a copy
of $J_\cN$. Together with the original LOCC operations and
public success announcements, this gives a heralded LOCC
protocol on $J_\cN^{\otimes n}$ that reproduces the exact output,
including its environment, with input-independent probability
$a^{-2n}$. The state $\zeta$ is entangled and therefore
distillable~\cite{HHH97}. Repeating this fixed block independently
and retaining the successful outputs gives
\begin{equation*}
\ED(J_\cN)
\ge \frac{a^{-2n}}{n}\,\ED(\zeta)>0.
\end{equation*}
This is the binding-channel argument of~\cite{HHH00}, expressed
for adaptive protocols.

Similarly, suppose that $\Ptw(\cN)>0$. Fix a sufficiently
accurate finite protocol with $m$ channel uses and retain one
output key bit. Denote its classical key registers by $X,Y$
and its joint output by $\omega_{XYE}$, where $E$ includes all
adversarial systems and the public transcript. For sufficiently
small $\varepsilon$, the protocol can be chosen so that
\begin{equation*}
\frac12
\norm{\omega_{XYE}-\tau_{XY}\otimes\sigma_E}_1
\le\varepsilon,
\qquad
\tau_{XY}=\frac12\sum_{x=0}^1\ketbra{xx}{xx},
\end{equation*}
for some state $\sigma_E$. Since $X$ is binary, continuity of
conditional entropy~\cite{AF04,Winter16} gives
\begin{equation*}
r:=I(X;Y)_\omega-I(X;E)_\omega
  =H(X|E)_\omega-H(X|Y)_\omega>0
\end{equation*}
when $\varepsilon$ is sufficiently small, with a continuity
bound independent of Eve's dimension.

The heralded LOCC substitution of Lemma~\ref{lem:choi}
reproduces this joint output on the successful branch with
probability $a^{-2m}$. Repeating the fixed block independently,
publicly selecting the successful outputs, and applying the
Devetak--Winter protocol~\cite{DW05} therefore gives
\begin{equation*}
\KD(J_\cN)\ge\frac{a^{-2m}}{m}\,r>0.
\end{equation*}
In both arguments, the finite block is fixed before the number
of repetitions tends to infinity, so its heralding probability
is a fixed positive constant. Together with the initial lower
bounds, these arguments prove both zero-capacity equivalences.

Finally, assume that $\cN$ is teleportation covariant.
Teleportation covariance provides an exact, trace-preserving
LOCC simulation using one copy of $J_\cN$ per channel
use~\cite{BDSW96,PLOB17,DBWH21}. Thus there is an LOCC map $\cT$ such
that
\begin{equation*}
(\id_R\otimes\cN)(\rho_{RA})
=
(\id_R\otimes\cT)(\rho_{RA}\otimes J_\cN)
\end{equation*}
for every reference system $R$ and every input state $\rho_{RA}$.
In particular, this identity remains valid when the input is
entangled with the memories of an adaptive protocol.

Replacing all channel uses in an arbitrary $n$-use protocol by
this simulation expresses its output as
\begin{equation*}
\omega_n=\Lambda_n(J_\cN^{\otimes n}),
\end{equation*}
where $\Lambda_n$ is a trace-preserving LOCC map incorporating
the initial local preparations and all adaptive operations.
The simulation consumes exactly $n$ Choi copies and succeeds
with probability one. Hence every entanglement-generation
rate achievable with the channel is achievable by distillation
of its Choi state. The same holds for key generation in the
equivalent private-state formulation, with the honest shield
systems retained and all public communication available to
Eve. The simulation preserves the full honest output state
and its approximation error in either formulation. Therefore,
\begin{equation*}
\Qtw(\cN)\le\ED(J_\cN),
\qquad
\Ptw(\cN)\le\KD(J_\cN).
\end{equation*}
Combining these upper bounds with the initial lower bounds
proves the claimed equalities.
\end{proof}

\begin{theorem}[Adaptive certificate closure]\label{thm:adaptive}
Let $\cN_1,\dots,\cN_n$ be channels whose normalised Choi states lie in $\cZ$, used in any order inside a finite adaptive protocol with local memories, public classical communication and postselection, starting from a state in $\cZ$ (for instance a product state). Then every normalised nonzero output of the protocol lies in $\cZ$; hence every such output has Bell overlap at most $1/m$ with $\Phi_m$, satisfies \eqref{eq:PT}, and is at trace distance at least $1/10$ from every secret bit. In particular $\Qtw=\Ptw=0$ for every tensor product of such channels, and the same holds across any cut of a network all of whose crossing channels have certified Choi states.
\end{theorem}
\begin{proof}
Fix a nonzero branch of the protocol. By Lemma~\ref{lem:choi} the branch is reproduced exactly, conditioned on the heralded successes, by a separable operation acting on the product of the initial state and the Choi states of the channels used; this product lies in $\cZ$ by Proposition~\ref{prop:closure}, and separable outputs of certified states are certified. Branches whose transcripts are forgotten are convex combinations, and limits of finite protocols are trace-norm limits. The listed consequences are Corollary~\ref{cor:bell}, Proposition~\ref{prop:FE} and Theorem~\ref{thm:zerokey}.
\end{proof}
\section{Serial PPT compositions, repeaters and networks}\label{sec:smcomp}

\subsection{The transpose-Kraus map and the proof of Theorem~\ref{thm:main}}

For a channel $\Phi(X)=\sum_jA_jXA_j^\dagger$ the \emph{transpose-Kraus map} is
\begin{equation}\label{eq:transposeKraus}
\Phi^{\top}(Y)=\sum_jA_j^{T}\,Y\,\overline{A_j}=T\circ\Phi^\dagger\circ T(Y) .
\end{equation}
It is CP, with Kraus operators $A_j^T$, and its unnormalised Choi matrix is $SJ_\Phi S$ with $S$ the swap of the two Choi factors; in particular $\Phi$ is PPT if and only if $\Phi^\top$ is PPT. (The map $\sum_jA_j^TYA_j$, which one might write instead, is not Hermiticity preserving; \eqref{eq:transposeKraus} is the correct map.) If $\Phi$ is PPT then $\Phi^\top\circ T=T\circ\Phi^\dagger$ is CP, because the Choi matrix of $\Phi^\dagger$ is PPT whenever that of $\Phi$ is, and $\Psi\circ T$ is CP for every PPT channel $\Psi$ because its Choi matrix is the input-partial-transpose of $J_\Psi$, which is the full transpose of $J_\Psi^{\PT}\ge0$.

\begin{restate}{Theorem~\ref{thm:main} (restated)}
Let $\Phi\colon\cB(\C^a)\to\cB(\C^b)$ and $\Psi\colon\cB(\C^b)\to\cB(\C^c)$ be PPT channels, with $b$ arbitrary. Then $J_{\Psi\circ\Phi}=\frac ba(\Phi^\top\otimes\Psi)(\Phi_b)\in\cZ$ and $\Ptw(\Psi\circ\Phi)=\Qtw(\Psi\circ\Phi)=P(\Psi\circ\Phi)=Q(\Psi\circ\Phi)=0$. Every normalised output of an adaptive protocol using such compositions (possibly different ones at different times) obeys \eqref{eq:PT} and is at trace distance at least $1/10$ from every secret bit; for key dimension $2^{\lfloor nR\rfloor}$ the privacy-test acceptance decays at exponential rate at least $R/2$. For a PPT channel $\Phi$ on $\cB(\C^a)$ the index $\min\{m:\Ptw(\Phi^m)=0\}$ is $1$ or $2$, and it equals $2$ exactly when $\Ptw(\Phi)>0$.
\end{restate}
\begin{proof}
Expanding $\Phi(\ketbra ij)$ in matrix units,
\begin{equation}
\sum_{i,j}\ketbra ij\otimes\Psi\bigl(\Phi(\ketbra ij)\bigr)=\sum_{k,l}\Bigl[\sum_{i,j}\bra k\Phi(\ketbra ij)\ket l\,\ketbra ij\Bigr]\otimes\Psi(\ketbra kl)=\sum_{k,l}\Phi^\top(\ketbra kl)\otimes\Psi(\ketbra kl)=(\Phi^\top\otimes\Psi)(\ketbra{u_b}{u_b}),
\end{equation}
because $\sum_{i,j}\bra kA_m\ket i\bra jA_m^\dagger\ket l\,\ketbra ij=A_m^T\ketbra kl\overline{A_m}$. Dividing by $a$ gives the normalisation identity. Put $L=\Phi^\top$, $M=\Psi$, $\cC=L\otimes M$ and $\cS=\cC$: $\cC+\cS=2\cC$ and $\cC-\cS=0$ are CP, and $\cS\circ T=(L\circ T)\otimes(M\circ T)$ is CP because both factors are PPT. With $\chi=u_b$, Definition~\ref{def:cert} is satisfied, so $J_{\Psi\circ\Phi}\in\cZ$. Theorem~\ref{thm:zerokey} and Theorem~\ref{thm:choi} give the capacities ($P\le\Ptw$ and $Q\le\Qtw$); Theorem~\ref{thm:adaptive} and Proposition~\ref{prop:FE} give the adaptive bound and, with $(1+\sqrt K)/(2K)\le K^{-1/2}$, the exponential decay. For the index, note that $\Phi^2$ is a composition of two PPT channels.
\end{proof}

\subsection{Relation to the PPT-squared conjecture}

Christandl's PPT-squared conjecture~\cite{Christandl12} asked whether $\Psi\circ\Phi$ is always entanglement breaking. It holds in dimension three~\cite{CMW19,CYT19}, asymptotically for iterates~\cite{RJP18,CMW19} and for several covariant classes, but it is false in general: OpenAI~\cite{OpenAI26} constructed two PPT maps $M_{10}\to M_6\to M_{10}$ whose composition has an entangled Choi matrix, and from them a trace-preserving PPT channel on $M_{21}$ whose square is not entanglement breaking; Sec.~\ref{sec:smppt2} reproduces the construction with an independent exact certificate. Since a composition of PPT maps is PPT, these Choi matrices are PPT entangled, and Theorem~\ref{thm:main} is the statement that survives in every dimension: two PPT stages may leave entanglement, but never two-way private capacity. The entangled composition of~\cite{OpenAI26} is in particular a PPT entangled state with $\KD=0$ against all LOCC protocols (Corollary~\ref{cor:ppt2key}); its local CP/co-CP mechanism is the case $\cS=\cC$ of Definition~\ref{def:cert}. The same separation between entanglement swapping and private connectivity was noted for link states in~\cite{He26}.

\subsection{Repeaters with arbitrary key dimension and PPT networks}

Theorem~\ref{thm:main} is the channel form of the no-repeater theorem of Blakaj, Theurer and Horodecki~\cite{BTH26}, which concerns a single private bit, and of the network thresholds of He~\cite{He26}. We extend the repeater statement to arbitrary key dimension and arbitrary shields, to links that are undistillable only through a finite number of copies, and to networks of channels.

\begin{theorem}[Arbitrary-key repeater test and PPT networks]\label{thm:repeater}
\textup{(a)} Let $\rho_{AC_1}$ and $\sigma_{C_2B}$ be link states such that $\rho\otimes\sigma$ is undistillable across $AB\colon C_1C_2$; this is the joint-undistillability hypothesis of~\cite{BTH26}, and it holds for PPT links because $\rho\otimes\sigma$ is then PPT across that cut. Then for every $n$, every tripartite separable operation on $n$ link pairs, every normalised nonzero endpoint output $\omega$ and every privacy test $\Pi_K$ with arbitrary shields, $\tr(\Pi_K\omega)\le(1+\sqrt K)/(2K)$ and $\delta(\omega,\gamma_K)\ge1-(1+\sqrt K)/(2K)$ for every private state $\gamma_K$; for $K=2$ the gap is $(3-\sqrt2)/4>0.396$. If $\rho\otimes\sigma$ is only $Nr$-undistillable across $AB\colon C_1C_2$, the same holds for outputs from at most $N$ link pairs with
\begin{equation}\label{eq:finitehorizonPT}
\tr(\Pi_K\omega)\le\beta_K^{(r)}:=\frac{1+\sqrt{1+(1+\sqrt3)^{2/r}(K-1)}}{2K}.
\end{equation}
\textup{(b)} Consider a finite memoryless network with endpoints $A,B$, arbitrary intermediate stations that may share any resources and communicate freely, no direct edge between $A$ and $B$, and all edges joining an endpoint to a station PPT channels (in either direction). If the stations are included in the adversary, every normalised nonzero endpoint output of any adaptive protocol lies in $\cZ$; the end-to-end secret-key capacity is zero, with the strong converse of Theorem~\ref{thm:main}.
\end{theorem}
\begin{proof}
(a) Regard $\rho^{\otimes n}$ and $\sigma^{\otimes n}$ as Choi operators of CP maps $L_n\colon\cB(C_1^n)\to\cB(A^n)$ and $M_n\colon\cB(C_2^n)\to\cB(B^n)$. The Choi operator of $(L_n\otimes M_n)\circ T$ is the partial transpose of $(\rho\otimes\sigma)^{\otimes n}$ across $AB\colon C_1C_2$, so undistillability makes this map $2$-positive. A product-Kraus branch $A_r\otimes B_r\otimes C_r$ followed by tracing out Charlie gives the endpoint operator $((\mathrm{Ad}_{A_r}\circ L_n)\otimes(\mathrm{Ad}_{B_r}\circ M_n))((C_r^\dagger C_r)^T)$. Decompose $(C_r^\dagger C_r)^T=\sum_k\ketbra{\chi_k}{\chi_k}$. Lemma~\ref{lem:reflected} used only $2$-positivity of $\cS\circ T$ on $2\times2$ block matrices, so \eqref{eq:RB} holds for $\cC=\cS=(\mathrm{Ad}_{A_r}\circ L_n)\otimes(\mathrm{Ad}_{B_r}\circ M_n)$ and each $\chi_k$; Lemma~\ref{lem:raw} then holds for each term, and summing over $k$ and over branches with Cauchy--Schwarz gives \eqref{eq:raw} for $\omega$. Since $\omega^{\otimes r}$ is an endpoint output from $nr$ link pairs, the tensor argument of Proposition~\ref{prop:FE} gives \eqref{eq:FE} and \eqref{eq:PT}; testing $\omega-\gamma_K$ with $\Pi_K$ gives the distance. Under $Nr$-undistillability only $r$-fold repetition is available: with $q=h/g$ in the notation of that proof, $x/g\le\min\{[2(1+q^r)]^{1/r},q^{-1}\}\le(1+\sqrt3)^{1/r}=:c_r$, the maximum being at $q^r=(\sqrt3-1)/2$; repeating the computation of \eqref{eq:PT} with $c_r$ gives $K\tr(\Pi_K\omega)\le t+c_r\sqrt{(K-1)t(1-t)}\le\tfrac12[1+\sqrt{1+c_r^2(K-1)}]$.

(b) Group the stations into one party $C$ and fix a nonzero branch. Lemma~\ref{lem:choi} replaces each channel use by a heralded Choi substitution; conditioned on the successes, the consumed resources are independent Choi states that regroup as $\rho_{AC_1}\otimes\sigma_{C_2B}$, both PPT whatever the orientation of the edges, so the joint state is PPT across $AB\colon C_1C_2$ and (a) applies to the remaining tripartite separable operation. For the structural claim, $L_n$ and $M_n$ are then CP and completely copositive, so each term $\ketbra{\chi_k}{\chi_k}$ gives a certificate as in the proof of Theorem~\ref{thm:main}, and Proposition~\ref{prop:closure} handles sums, forgotten transcripts and limits.
\end{proof}

A trusted station that distributes independent link keys and relays a message is outside this statement; the theorem concerns secrecy from the stations. For instance, two copies of a PPT channel with positive private capacity placed on $A\to C$ and $C\to B$ have end-to-end key capacity zero. For link states, \cite{He26} shows more generally that zero endpoint key is forced exactly when every terminal path crosses at least two PPT edges. Section~\ref{sec:smprivate} gives an NPT instance of the finite-horizon bound \eqref{eq:finitehorizonPT} with links of uniformly positive individual key.
\section{A privacy test from one-copy undistillability}\label{sec:smrank}

Let the key systems have dimension $m\ge2$, let $A'B'$ be an arbitrary shield, let $U_1,\dots,U_m$ be unitaries on $A'B'$, and for an orthogonal projector $Q$ of rank $r\ge1$ on the shield define
\begin{equation}\label{eq:PiQ}
\Pi_Q=\frac1m\sum_{i,j=1}^m\ketbra{ii}{jj}\otimes U_iQU_j^\dagger,\qquad P=\sum_{i=1}^m\ketbra{ii}{ii}\otimes I_{A'B'} .
\end{equation}
The isometry $V\ket\psi=m^{-1/2}\sum_i\ket{ii}\otimes U_i\ket\psi$ gives $\Pi_Q=VQV^\dagger$, so $\Pi_Q$ is a projector with $\Pi_Q\le P$. A private state $\gamma=\frac1m\sum_{ij}\ketbra{ii}{jj}\otimes U_i\vartheta U_j^\dagger$ with shield state $\vartheta$ satisfies $\tr(\Pi_Q\gamma)=1$ when $Q=\supp\vartheta$.

\begin{restate}{Theorem~\ref{thm:rank} (restated)}
If $\sigma$ on $AA'\colon BB'$ is one-copy undistillable, i.e.\ $\sigma^{\PT_{BB'}}$ is $2$-block positive, then
\begin{equation}\label{eq:rankPT}
\tr(\Pi_Q\sigma)\le\frac{\sqrt r}{m-1+\sqrt r}.
\end{equation}
Hence for every private state $\gamma$ with shield state $\vartheta$ of rank $r$, $F(\sigma,\gamma)\le\sqrt r/(m-1+\sqrt r)$ and $\delta(\sigma,\gamma)\ge(m-1)/(m-1+\sqrt r)$.
\end{restate}
\begin{proof}
Write $\sigma_{ij,kl}=\bra{ij}\sigma\ket{kl}$ for the shield blocks, $p_{ij}=\tr\sigma_{ij,ij}$, and fix $i\neq j$. For shield basis indices $\alpha,\mu$ on $A'$ and $\beta,\nu$ on $B'$, every vector in the span of the two product vectors $\ket{i\alpha}_{AA'}\ket{j\nu}_{BB'}$ and $\ket{j\mu}_{AA'}\ket{i\beta}_{BB'}$ has Schmidt rank at most two, so the $2\times2$ compression of $\sigma^{\PT_{BB'}}$ to this span is positive. Its diagonal entries are $(\sigma_{ij,ij})_{\alpha\nu,\alpha\nu}$ and $(\sigma_{ji,ji})_{\mu\beta,\mu\beta}$, and its off-diagonal entry is $\bra{i\alpha,j\nu}\sigma^{\PT}\ket{j\mu,i\beta}=\bra{i\alpha,i\beta}\sigma\ket{j\mu,j\nu}=(X_{ij})_{\alpha\beta,\mu\nu}$ with $X_{ij}=\sigma_{ii,jj}$. The determinant condition, summed over all four indices, gives
\begin{equation}\label{eq:HSblock}
\norm{X_{ij}}_2^2\le p_{ij}p_{ji}.
\end{equation}
Since $\norm{U_jQU_i^\dagger}_2=\sqrt r$, Cauchy--Schwarz gives $\abs{\tr(U_iQU_j^\dagger\sigma_{jj,ii})}\le\sqrt r\sqrt{p_{ij}p_{ji}}$. With $t=\tr(\Pi_Q\sigma)$ and $p=\tr(P\sigma)=\sum_ip_{ii}$, the diagonal terms of $m\Pi_Q$ contribute at most $p$, so
\begin{equation}
mt\le p+\sqrt r\sum_{i\neq j}\sqrt{p_{ij}p_{ji}}\le p+\sqrt r\,(1-p)=\sqrt r+(1-\sqrt r)p\le\sqrt r+(1-\sqrt r)t ,
\end{equation}
using $r\ge1$ and $t\le p$. This is \eqref{eq:rankPT}. For $Q=\supp\vartheta$ the measurement $\{\Pi_Q,I-\Pi_Q\}$ accepts $\gamma$ with certainty, so monotonicity of fidelity and of trace distance under this measurement gives the last two bounds.
\end{proof}

Equivalently, the operator $W_Q=m\Pi_Q-P-\sqrt r(I-P)$, with spectrum $\{m-1,-1,-\sqrt r\}$, has nonpositive expectation on every one-copy-undistillable state and expectation $m-1$ on the private state.

\begin{corollary}[Shield rank and shield entropy]\label{cor:shield}
Let $\sigma$ be one-copy undistillable and $\delta(\sigma,\gamma)\le\epsilon<1$ for a private state $\gamma$ with key dimension $m$ and shield state $\vartheta$. Then
\begin{equation}\label{eq:shieldrank}
\rank\vartheta\ge\Bigl(\frac{(m-1)(1-\epsilon)}{\epsilon}\Bigr)^2,\qquad
S(\vartheta)\ge2\bigl[\log m-\bar\epsilon\log(m-1)-\hb(\bar\epsilon)\bigr],\quad \bar\epsilon=\min\{\epsilon,1-1/m\}.
\end{equation}
Consequently, if a state whose $n$-fold tensor powers are one-copy undistillable (or a channel whose Choi state is) yields private states with $\liminf_n\frac1n\log m_n\ge R>0$ and error $\epsilon_n\to0$, then $\liminf_n\frac1nS(\vartheta_n)\ge2R$ and $\liminf_n\frac1n\log\rank\vartheta_n\ge2R$. The same holds for every $n$ within a finite undistillability horizon.
\end{corollary}
\begin{proof}
Separable operations preserve one-copy undistillability, since their adjoints map Schmidt-rank-two vectors to Schmidt-rank-two vectors term by term, and Lemma~\ref{lem:choi} converts an adaptive channel protocol into a separable operation on Choi states; so the output of any LOCC protocol is one-copy undistillable and \eqref{eq:rankPT} applies to it. The rank bound follows from $1-\epsilon\le\tr(\Pi_Q\sigma)\le\sqrt r/(m-1+\sqrt r)$. For the entropy, let $Q_r$ project onto the $r$ largest eigenvectors of $\vartheta$ and put $w_r=\tr(Q_r\vartheta)=\tr(\Pi_{Q_r}\gamma)$; then $w_r\le\epsilon+\sqrt r/(m-1+\sqrt r)$ for every $r$. Order the eigenvalues $\lambda_1\ge\lambda_2\ge\cdots$ and let $J$ be the random index with $\Pr(J=i)=\lambda_i$. Since $i\lambda_i\le1$, $S(\vartheta)\ge\mathbb E\log J=\int_0^\infty\Pr(\log J>t)\,dt$, and $\Pr(\log J>t)\ge1-\epsilon-2^{t/2}/(a+2^{t/2})$ with $a=m-1$. For $\epsilon\le a/(a+1)$ the bound is nonnegative up to $T=2\log[a(1-\epsilon)/\epsilon]$, and integrating gives $S(\vartheta)\ge(1-\epsilon)T-2\log\frac{a+2^{T/2}}{a+1}=2\log m-2\epsilon\log a-2\hb(\epsilon)$; for larger $\epsilon$ the stated bound is $0$. Finally $S(\gamma)=S(\vartheta)$ because $\gamma$ is unitarily equivalent to $\Phi_m\otimes\vartheta$; divide by $n$.
\end{proof}

For PPT states, dimension-dependent distance bounds from private states were obtained in~\cite{BHHJS14,SWRH20}; the bound above depends on the shield rank rather than its dimension and applies to NPT states. Corollary~\ref{cor:shield} is a memory constraint on coherent private-state generation. Since the shield may grow with the block length, it is compatible with positive key from PPT states and does not decide the fixed-state problem of Sec.~\ref{sec:smcandidate}. It is the only statement in this work that constrains NPT bound entanglement in dimensions four to seven, where no certificate is known (Sec.~\ref{sec:smopen}).
\section{Explicit NPT channels with no quantum or private capacity}\label{sec:smwerner}

\subsection{The Werner family}

For $d\ge2$ and $-1\le f\le1$ define the Werner channel
\begin{equation}\label{eq:wchannel}
\cW_{d,f}(X)=\frac{(d-f)\tr(X)I_d+(df-1)X^{T}}{d^2-1},\qquad J_{\cW_{d,f}}=W_d(f).
\end{equation}
In the parametrisation $\cN_{d,\beta}(X)=[\tr(X)I-\beta X^T]/(d-\beta)$ of~\cite{Faisal26}, $\beta=(1-df)/(d-f)$. The reference channel is $\cN_\ast=\cW_{8,-1/181}$, $\cN_\ast(X)=(23\tr(X)I_8-3X^T)/181$, with $J_{\cN_\ast}=\seed$. 

By writing out an explicit extension, we now observe the following consequence of known extendibility results \cite{ML09,JV13,leditzky2017useful}.

\begin{lemma}[Werner channels are antidegradable]\label{lem:antideg}
For $d\ge3$ and every $f\in[-1,1]$, the state
\begin{equation}
\Omega_f=\frac{1+f}{2}\,\frac{P^{(3)}_{\mathrm{sym}}}{\binom{d+2}{3}}+\frac{1-f}{2}\,\frac{P^{(3)}_{\mathrm{asym}}}{\binom d3}
\end{equation}
on $(\C^d)^{\otimes3}$ has every two-party marginal equal to $W_d(f)$. Hence $W_d(f)$ has a symmetric extension to two Bob systems, $\cW_{d,f}$ is antidegradable, and $Q(\cW_{d,f}\otimes\cS)=P(\cW_{d,f}\otimes\cS)=0$ for every antidegradable channel $\cS$, in particular for every symmetric side channel and every erasure channel with erasure probability at least $1/2$.
\end{lemma}
\begin{proof}
A two-party marginal of the normalised three-party symmetric (antisymmetric) projector is $U\otimes U$ invariant and supported on $P^+_d$ (on $P^-_d$), hence equals $P^\pm_d/\rank P^\pm_d$. A symmetric extension of the Choi state is equivalent to antidegradability~\cite{ML09,leditzky2017useful}: in a Stinespring dilation of one marginal, the other Bob copy is obtained by processing the environment, so Eve can simulate Bob, and data processing gives $I(X;B)\le I(X;E)$ for every ensemble and every tensor power. Tensor products of antidegradable channels are antidegradable.
\end{proof}

\begin{restate}{Theorem~\ref{thm:werner}, first part (restated)}
Let $d\ge8$ and $-1/181\le f<0$. Then $W_d(f)\in\cZ$ is NPT, $\cW_{d,f}$ is antidegradable, and $Q(\cW_{d,f})=P(\cW_{d,f})=\Qtw(\cW_{d,f})=\Ptw(\cW_{d,f})=0$, while $\ED(W_d(f))=\KD(W_d(f))=0$. In particular this holds for $\cN_\ast$ and $\seed$.
\end{restate}
\begin{proof}
$\seed\in\cZ$ by the certificate of Sec.~\ref{sec:smcert} and Definition~\ref{def:cert}. For an isometry $V\colon\C^8\to\C^d$, the state $(V\otimes V)\seed(V\otimes V)^\dagger$ is a separable output of $\seed$ and has swap expectation $\tr(F_8\seed)=-1/181$, because $(V\otimes V)^\dagger F_d(V\otimes V)=F_8$. Its $U\otimes U$ twirl is a finite convex combination of local unitary images (Carath\'eodory), hence lies in $\cZ$, and equals $W_d(-1/181)$. Mixing with the separable state $W_d(0)$, the twirl of $\ket a\ket b$ with $\braket ab=0$, gives every $f\in[-1/181,0]$ by convexity. NPT for $f<0$ is the eigenvalue $f/d$ of $W_d(f)^{\PT}$ on $\phi_d$. Theorem~\ref{thm:zerokey} gives $\KD=\ED=0$, Theorem~\ref{thm:choi} the two-way capacities, and Lemma~\ref{lem:antideg} gives $Q=P=0$.
\end{proof}

\begin{remark}
Since $\cN_\ast\otimes\cS$ is antidegradable for every antidegradable $\cS$, the symmetric-side-channel-assisted capacity of the reference channel vanishes, $Q_{ss}(\cN_\ast)=0$~\cite{SSW08}, and this channel cannot play the role of the private PPT factor in the Smith--Yard construction~\cite{SmithYard08}. Section~\ref{sec:smact} shows that it can nevertheless be activated by a PPT channel for two-way capacities.
\end{remark}

\subsection{Full-dimensional balls and filtered families}

\begin{proposition}[Certified NPT balls]\label{prop:balls}
Let $d\ge8$, $\tau_d=W_d(-1/181)$, $0<p<1$, $\chi_p=p\tau_d+(1-p)I/d^2$ and $s_p=p/181-(1-p)/d$ (so that $\tr(F_d\chi_p)=-s_p$). Let $\Delta$ be a traceless Hermitian matrix and $\rho=\chi_p+\Delta$.
\begin{enumerate}
\item[(i)] If $\norm\Delta_2\le(1-p)/d^2$ and $d\norm\Delta_2<s_p$, then $\rho\in\cZ$ and $\rho$ is NPT. With $p=(d+362)/(2(d+181))$ this gives the Hilbert--Schmidt radius $R_d=1/(2d(d+181))$ about $W_d\bigl(\tfrac{d+362}{362d+1}\bigr)$; for $d=8$, $R_8=1/3024$.
\item[(ii)] If $\norm\Delta_1\le r$ with $r\le\sqrt2(1-p)/d^2$ and $r<s_p$, the same holds. With $D_d=3d(d+181)+1448$, $p=181(3d+8)/D_d$ and $r=4/D_d$ both conditions hold; for $d=8$ this is the trace-norm ball of radius $1/1496$ about $(181\seed+6I_{64}/64)/187$.
\end{enumerate}
In either case every channel $\cN$ with $\norm{\cN-\cN_{\chi_p}}_\diamond$ at most the stated radius, where $J_{\cN_{\chi_p}}=\chi_p$, has a certified NPT Choi state, $Q=P=\Qtw=\Ptw=0$, and $\EC(\cN)\ge\EC(J_\cN)\ge\ell_d(-s_p+d\norm\Delta_2)>0$ (respectively $\ell_d(r-s_p)$) with $\ell_d$ from Theorem~\ref{thm:cost}.
\end{proposition}
\begin{proof}
Write $\rho=p\tau_d+(1-p)\sigma$ with $\sigma=I/d^2+\Delta/(1-p)$. If $\norm{\Delta/(1-p)}_2\le1/d^2$ then $\sigma$ is separable by the Gurvits--Barnum ball theorem~\cite{GB02} (every $I+H$ with $\norm H_2\le1$ is separable), and convexity of $\cZ$ gives $\rho\in\cZ$. In case (ii), the positive and negative parts of $\Delta$ have equal trace, so $\norm\Delta_2\le\norm\Delta_1/\sqrt2$ and the same conclusion holds. For every PPT $\sigma'$, $\tr(F_d\sigma')=d\tr(\Phi_d\sigma'^{\PT})\ge0$, while $\tr(F_d\rho)=-s_p+\tr(F_d\Delta)$ with $\abs{\tr(F_d\Delta)}\le\min\{\norm{F_d}_2\norm\Delta_2,\norm{F_d}_\infty\norm\Delta_1\}=\min\{d\norm\Delta_2,\norm\Delta_1\}$; so $\rho$ is NPT under either hypothesis. For channels, $\norm{J_\cN-J_\cM}_2\le\norm{J_\cN-J_\cM}_1\le\norm{\cN-\cM}_\diamond$. The cost bound is Theorem~\ref{thm:cost} with $f=\tr(F_d\rho)$ and monotonicity of $\ell_d$. The arithmetic: in (i), $1-p=d/(2(d+181))$, $s_p=1/362$ and $s_p/d>R_d$; in (ii), $1-p=3d^2/D_d$, $\sqrt2(1-p)/d^2=3\sqrt2/D_d>4/D_d$ and $s_p=8/D_d=2r$.
\end{proof}

The Choi-state balls are full dimensional in the affine space of trace-one Hermitian matrices, and the channel balls are full dimensional relative to the set of channels with fixed dimensions. A much smaller ball centred at $\seed$, obtained by perturbing the certificate rather than by convexity, is given in Proposition~\ref{prop:seedball}.

\begin{theorem}[Filtered families]\label{thm:filter}
Let $\cN\colon\cB(\C^a)\to\cB(\C^b)$ have a full-rank NPT Choi state in $\cZ$, and let $G$ be invertible on $\C^b$. Put $H=\cN^\dagger(G^\dagger G)>0$ and $\cN_G(X)=G\,\cN(H^{-1/2}XH^{-1/2})\,G^\dagger$. Then $\cN_G$ is a channel with a full-rank NPT Choi state in $\cZ$, so all four capacities of $\cN_G$ vanish. For $\cN_{d,\beta}$ with $1/d<\beta\le(d+181)/(181d+1)$ and $G=\diag(g_1,\dots,g_d)$, $g_i>0$, this is the explicit family
\begin{equation}\label{eq:filtered}
\bigl(\cN_{d,\beta,G}(X)\bigr)_{ij}=\frac1{d-\beta}\Bigl[\delta_{ij}g_i^2\sum_k\frac{X_{kk}}{h_k}-\frac{\beta g_ig_jX_{ji}}{\sqrt{h_ih_j}}\Bigr],\qquad h_i=\frac{\sum_jg_j^2-\beta g_i^2}{d-\beta},
\end{equation}
which has no Werner symmetry when the $g_i$ are unequal.
\end{theorem}
\begin{proof}
$G^\dagger G\ge bI$ for some $b>0$ and $\cN^\dagger(I)=I$, so $H\ge bI$. $\cN_G$ is CP and $\tr\cN_G(X)=\tr[HH^{-1/2}XH^{-1/2}]=\tr X$. With $A=(H^{-1/2})^T$ its Choi state is $J_{\cN_G}=(A\otimes G)J_\cN(A\otimes G)^\dagger$, which has trace one, is a normalised local-filter output (rescale $A$ and $G$ to contractions), hence lies in $\cZ$, and has full rank. Partial transposition turns the congruence by $A\otimes G$ into the congruence of $J_\cN^{\PT}$ by the invertible operator $A\otimes\overline G$, which preserves inertia (Sylvester), so $J_{\cN_G}$ is NPT. Formula \eqref{eq:filtered} is the direct evaluation with $\cN_{d,\beta}^\dagger(Y)=[\tr(Y)I-\beta Y^T]/(d-\beta)$.
\end{proof}

\begin{proposition}[High-order positivity with no capacity]\label{prop:Td}
For $d\ge8$ let $\beta_d=8/(8d-1)$, $\cR_d=\cN_{d,\beta_d}$ and $\cT_d=T\circ\cR_d$. Then $J_{\cR_d}=W_d(f_d)$ with $f_d=-1/(8d^2-d-8)\in[-1/181,0)$, so $\cR_d$ has all four capacities zero; the map $\cT_d$ is completely copositive, $(d-1)$-positive but not $d$-positive, and $\cT_d^{\otimes n}$ is $2$-positive for every $n\ge1$.
\end{proposition}
\begin{proof}
The value of $f_d$ follows from \eqref{eq:wchannel}, and $-1/181\le f_d$ is $8d^2-d-189\ge0$. The Choi matrix of $\cT_d$ is $J_{\cR_d}^{\PT}=[I-\beta_dd\Phi_d]/[d(d-\beta_d)]$, and $k$-positivity of a map is $k$-block positivity of its Choi matrix. For a unit vector $v=\vect X$ of Schmidt rank at most $k$, $\abs{\braket{\phi_d}v}^2=\abs{\tr X}^2/d\le\rank(X)\norm X_2^2/d\le k/d$, so $\bra vJ_{\cR_d}^{\PT}\ket v\ge(1-\beta_dk)/[d(d-\beta_d)]$, which is positive for $k=d-1$ since $\beta_d(d-1)<1$, while $\phi_d$ gives the negative value $(1-\beta_dd)/[d(d-\beta_d)]$. Tensor-stable $2$-positivity is the $n$-copy undistillability of the certified Choi state, by the first part of Theorem~\ref{thm:werner} and \eqref{eq:distcrit}.
\end{proof}

Thus no finite reference dimension can detect the NPT character of these channels, although their two-way quantum and private incapacity is certified. The maps $\cT_d$ are tensor-stable positive in the sense of~\cite{MRW16} but lie in the completely copositive class, which is why they do not yield new examples for the tensor-stable positivity problem (Sec.~\ref{sec:smcandidate}).

\subsection{Exact distances and a positive entanglement cost}

\begin{proposition}[Exact distances]\label{prop:distances}
For $f,g\in[-1,1]$, $\norm{\cW_{d,f}-\cW_{d,g}}_\diamond=\norm{W_d(f)-W_d(g)}_1=\abs{f-g}$. If $f<0$ then
\begin{equation}
\inf_{\cP\ \mathrm{PPT}}\norm{\cW_{d,f}-\cP}_\diamond=\inf_{\cE\ \mathrm{EB}}\norm{\cW_{d,f}-\cE}_\diamond=\inf_{\sigma\ \mathrm{PPT}}\norm{W_d(f)-\sigma}_1=\inf_{\sigma\in\SEP}\norm{W_d(f)-\sigma}_1=-f ,
\end{equation}
all attained by $\cW_{d,0}$ and $W_d(0)$.
\end{proposition}
\begin{proof}
$W_d(f)-W_d(g)=\tfrac{f-g}2(P^+_d/\rank P^+_d-P^-_d/\rank P^-_d)$ is a difference of two orthogonal Choi states with marginal $I/d$; so $\cW_{d,f}-\cW_{d,g}$ is $\tfrac{f-g}2$ times a difference of two channels, and the triangle inequality gives $\norm\cdot_\diamond\le\abs{f-g}$, attained on $\phi_d$. For PPT $\sigma$, $\tr(F_d\sigma)=d\tr(\Phi_d\sigma^{\PT})\ge0$ and $\norm{F_d}_\infty=1$ give $\norm{W_d(f)-\sigma}_1\ge-f$; Choi states transfer this to channels; $W_d(0)$ is separable (the twirl of two orthogonal product vectors) and $\cW_{d,0}$ is entanglement breaking.
\end{proof}

\begin{theorem}[Finite-error formation bound]\label{thm:cost}
Let $d\ge3$, let $\rho$ be any state on $\C^d\otimes\C^d$ with $f=\tr(F_d\rho)<0$, and for $-2/d\le c<0$ put $K_c=I+cF_d$ and $L_c(f)=\tfrac{1+f}2\log(1+c)+\tfrac{1-f}2\log(1-c)$. If an LOCC protocol converts $m$ ebits into $\omega_n$ with $\norm{\omega_n-\rho^{\otimes n}}_1\le\epsilon$, then $m/n\ge L_c(f)-\epsilon\norm{\log K_c}_\infty$. Consequently
\begin{equation}\label{eq:elld}
\EC(\rho)\ge\ell_d(f):=\begin{cases}1-\hb\bigl(\tfrac{1+f}2\bigr),&-2/d\le f<0,\\[2pt] \log\tfrac{d+2}{d}+\tfrac{1+f}{2}\log\tfrac{d-2}{d+2},&-1\le f<-2/d,\end{cases}
\end{equation}
which is strictly positive and decreasing in $f$ on $[-1,0)$. For $-2/d\le f<0$ the regularised PPT relative entropy of $W_d(f)$ equals $1-\hb(\tfrac{1+f}2)$. For channels, $\EC(\cW_{d,f})\ge\EC(W_d(f))\ge\ell_d(f)$, and for the reference channel $\cN_\ast$
\begin{equation}
\EC(\cN_\ast)\ge1-\hb(90/181)\ge\frac1{2\ln2\cdot181^2}>2.2\times10^{-5}\ \text{ebits per use}.
\end{equation}
\end{theorem}
\begin{proof}
$K_c^{\PT}=I+cd\Phi_d$ has spectrum in $[-1,1]$, so for every PPT $\sigma_n$ on $n$ copies, $\tr(\sigma_nK_c^{\otimes n})=\tr(\sigma_n^{\PT}(K_c^{\PT})^{\otimes n})\le1$. Measuring the spectral projectors of $F_d$ on each copy gives distributions $p,q$ on $\{\pm\}^n$ for $\omega_n$ and $\sigma_n$, and with $k_s>0$ the eigenvalues of $K_c^{\otimes n}$ the Gibbs variational inequality gives
$D(\omega_n\|\sigma_n)\ge D(p\|q)\ge\sum_sp_s\log k_s-\log\sum_sq_sk_s\ge\tr(\omega_n\log K_c^{\otimes n})$.
Run the formation protocol on the dephased state $2^{-m}\sum_i\ketbra{ii}{ii}$, whose relative entropy from $\Phi_2^{\otimes m}$ is $m$; its output $\sigma_n$ is separable, so data processing gives $m\ge D(\omega_n\|\sigma_n)$. Since $\log K_c^{\otimes n}=\sum_j\log K_c^{(j)}$ and each one-copy marginal of $\omega_n$ is within trace norm $\epsilon$ of $\rho$, $\tr(\omega_n\log K_c^{\otimes n})\ge nL_c(f)-n\epsilon\norm{\log K_c}_\infty$. Now $\partial_cL_c(f)=(f-c)/[(1-c^2)\ln2]$, so the best admissible $c$ is $\max\{f,-2/d\}$, which gives \eqref{eq:elld}; $L_f(f)=1-\hb(\tfrac{1+f}2)$. The matching upper bound for the PPT relative entropy is $D(W_d(f)^{\otimes n}\|W_d(0)^{\otimes n})=n[1-\hb(\tfrac{1+f}2)]$, which recovers the lower-bound side of~\cite{AEJPVD01}. For channels, producing Choi states shows $\EC(\cN)\ge\EC(J_\cN)$~\cite{Wilde18}. Finally $1-\hb(\tfrac12-x)\ge\frac{2x^2}{\ln2}$ with $x=1/362$.
\end{proof}

Throughout the certified interval, a strictly positive entanglement cost of channel simulation thus coexists with $\ED=\KD=Q=P=\Qtw=\Ptw=0$; by Proposition~\ref{prop:balls} this persists on a full-dimensional ball. This completes the proof of Theorem~\ref{thm:werner}.
\section{Robust activation inside the antidegradable channels}\label{sec:smact}

Vollbrecht and Wolf~\cite{VW02} showed that every NPT state becomes distillable when a suitable PPT state is added. We use a compact version of their activator, give it an explicit symmetric extension, and derive from the reference channel a robust two-way superactivation phenomenon inside the antidegradable channels, where the ordinary quantum and private capacities vanish even jointly.

\subsection{The compact activator and its channel}

Let $A_1,B_1\simeq\C^d$ (shields) and $A_2,B_2\simeq\C^2$ (key qubits), with physical bipartition $A_1A_2\colon B_1B_2$. In the grouping $(A_1B_1)(A_2B_2)$ define, for $d\ge2$,
\begin{equation}\label{eq:etaSM}
Z_d=2(d+1)(3d-2),\qquad \eta_d=\frac{(I+F_d)\otimes I_4+\bigl[2I-(2+\tfrac4d)F_d\bigr]\otimes\Phi_2}{Z_d}.
\end{equation}
On the symmetric shield sector the numerator is $2I_4-\tfrac4d\Phi_2\ge0$, on the antisymmetric sector it is $(4+\tfrac4d)\Phi_2\ge0$, and its trace is $Z_d$; so $\eta_d$ is a state. Its partial transpose on $B_1B_2$ is
\begin{equation}\label{eq:etaPT}
\eta_d^{\PT}=\frac{(I-\Phi_d)\otimes(I_4+F_2)+(d+1)\Phi_d\otimes(I_4-F_2)}{Z_d}\ge0 ,
\end{equation}
so $\eta_d$ is PPT, and $\tr_{B_1B_2}\eta_d=I_{2d}/(2d)$. Hence $\eta_d$ is the Choi state of the channel
\begin{equation}\label{eq:Ad}
\cA_d(X)=\frac{2d}{Z_d}\Bigl[\tr(X)I_{2d}+(\tr_2X)^T\otimes I_2+I_d\otimes\tr_1X-\bigl(1+\tfrac2d\bigr)X^{T_1}\Bigr],
\end{equation}
where $\tr_1,\tr_2$ trace out the $d$-dimensional and the qubit factor of $X\in\cB(\C^d\otimes\C^2)$ and $T_1$ transposes the first factor; for $d=8$, $\cA_8(X)=[4\tr(X)I_{16}+4(\tr_2X)^T\otimes I_2+4I_8\otimes\tr_1X-5X^{T_1}]/99$. Since $\eta_d$ is PPT, $\Qtw(\cA_d)=0$.

\begin{theorem}[Symmetric extension of the activator]\label{thm:etaext}
For every $d\ge2$ the state $\eta_d$ has an explicit extension to two copies of $B_1B_2$ that is symmetric under their exchange. Consequently $\cA_d$ is antidegradable and $Q(\cA_d)=P(\cA_d)=0$.
\end{theorem}
\begin{proof}
Write $\sigma^\pm_d=P^\pm_d/\rank P^\pm_d$. Apply the real unitary $i\sigma_y$ to $B_2$, which maps $\Phi_2$ to $P^-_2$; expanding in the four orthogonal sectors $P^\pm_d\otimes P^\pm_2$ shows that the rotated state is
\begin{equation}\label{eq:etadecomp}
\begin{aligned}
\eta_d'&=\frac{2(d-1)}{3d-2}\,\rho_{\mathrm{corr}}+\frac{d}{3d-2}\,\sigma^+_d\otimes\omega_d,\\
\rho_{\mathrm{corr}}&=\frac12\sigma^+_d\otimes\frac{P^+_2}3+\frac12\sigma^-_d\otimes P^-_2,\qquad
\omega_d=\Bigl(\frac12-\frac1d\Bigr)P^-_2+\Bigl(\frac12+\frac1d\Bigr)\frac{P^+_2}3.
\end{aligned}
\end{equation}
Regard each of three parties as $\C^d\otimes\C^2$ and let $R=P_{\mathrm{Sym}^3(\C^{2d})}-P_{\mathrm{Sym}^3(\C^d)}\otimes P_{\mathrm{Sym}^3(\C^2)}$. The second range is contained in the first, so $R$ is a projector, of rank $2d(d^2-1)/3$. From $\tr_3P_{\mathrm{Sym}^3(\C^m)}=\tfrac{m+2}3P^+_m$ (unitary invariance, symmetric support and a dimension count) and $P^+_{2d}=P^+_d\otimes P^+_2+P^-_d\otimes P^-_2$,
\begin{equation}
\tr_3R=\frac{2(d-1)}9P^+_d\otimes P^+_2+\frac{2(d+1)}3P^-_d\otimes P^-_2 ,
\end{equation}
so $R/\tr R$ is permutation invariant with two-party marginal $\rho_{\mathrm{corr}}$. The normalised $P_{\mathrm{Sym}^3(\C^d)}$ extends $\sigma^+_d$, and $\omega_d$ is the qubit Werner state with swap expectation $2/d\ge0$, the twirl of $\ketbra00\otimes\ketbra vv$ with $\abs{\braket0v}^2=2/d$, for which the twirl of $\ketbra00\otimes\ketbra vv^{\otimes2}$ is a symmetric extension. Tensoring and mixing according to \eqref{eq:etadecomp}, then undoing the rotation on both $B_2$ copies, gives the extension. Its $A$-marginal is $I_{2d}/(2d)$, so it is the Choi state of a broadcast channel with two receivers each seeing $\cA_d$; Stinespring uniqueness yields a channel from the environment to the second receiver, i.e.\ antidegradability~\cite{ML09}, and antidegradable channels have $Q=P=0$.
\end{proof}

\subsection{Activation and its universality}

\begin{lemma}[Bell contraction]\label{lem:contraction}
Let $\rho$ be a state on $\C^d\otimes\C^d$ with $f=\tr(F_d\rho)$. Contracting the two systems of $\rho$ with the two shields of $\eta_d$ by the normalised Bell bras $\bra{\phi_d}$ gives the unnormalised two-qubit output
\begin{equation}\label{eq:Rrho}
R_\rho=\frac1{d^2}\tr_{A_1B_1}\bigl[(\rho^T\otimes I_4)\eta_d\bigr]=\frac{(1+f)I_4+\bigl[2-(2+\tfrac4d)f\bigr]\Phi_2}{d^2Z_d},
\end{equation}
whose partial transpose has expectation $2(1+\tfrac1d)f/(d^2Z_d)$ on the singlet. Thus every $f<0$ gives, with probability $\tr R_\rho>0$, an NPT (hence distillable) two-qubit state. For the reference state $\seed$, $R_{\seed}=(40I_4+81\Phi_2)/1019392$, the success probability is $241/1019392$, the Bell fidelity is $121/241$, and the singlet eigenvalue of the normalised partial transpose is $-1/482$.
\end{lemma}
\begin{proof}
$\bra{\phi_d}_{A_1A}(\rho_{AB}\otimes X_{A_1B_1K})\ket{\phi_d}_{A_1A}$, followed by the same contraction on $B_1B$, equals $d^{-2}\tr_{A_1B_1}[(\rho^T\otimes I)X]$; insert $\tr(F_d\rho^T)=f$ and $\tr\rho^T=1$. The singlet value is $(1+f)/2-\tfrac12[2-(2+\tfrac4d)f]\cdot\tfrac12\cdot2$ divided by $d^2Z_d$, i.e.\ $2(1+\tfrac1d)f/(d^2Z_d)$.
\end{proof}

\begin{theorem}[Two-way superactivation with jointly zero one-way capacities]\label{thm:activation}
For $d\ge8$ and $-1/181\le f<0$,
\begin{equation}
\Qtw(\cW_{d,f})=\Ptw(\cW_{d,f})=\Qtw(\cA_d)=0,\qquad Q(\cW_{d,f}\otimes\cA_d)=P(\cW_{d,f}\otimes\cA_d)=0,
\end{equation}
while $\Qtw(\cW_{d,f}\otimes\cA_d)>0$. For the reference channel $\cN_\ast$,
\begin{equation}\label{eq:rate}
\Qtw(\cN_\ast\otimes\cA_8)\ge\frac{241}{1019392}\Bigl(\frac5{18}\Bigr)^{120}\frac3{10}>0
\end{equation}
ebits per use of the product channel.
\end{theorem}
\begin{proof}
The zeros are Theorem~\ref{thm:werner} and Theorem~\ref{thm:etaext}, and the product of antidegradable channels is antidegradable. One use of each factor distributes $W_d(f)\otimes\eta_d$, and Lemma~\ref{lem:contraction} gives a distillable two-qubit state with fixed probability, so $\Qtw>0$. For \eqref{eq:rate}, twirl the heralded output $\zeta_\ast=(40I_4+81\Phi_2)/241$ to a Werner state of fidelity $F_0=121/241$ and run the recurrence protocol of~\cite{BBPSSW96}: a round with input fidelity $F$ succeeds with probability $p(F)=(8F^2-4F+5)/9\ge5/9$ and outputs fidelity $g(F)=[F^2+(1-F)^2/9]/p(F)$, where $(g(F)-\tfrac12)/(F-\tfrac12)=(2F+1)/(3p(F))\ge\tfrac{21}{20}$ for $\tfrac12\le F\le\tfrac9{10}$. Since $F_0-\tfrac12=1/482$ and $(21/20)^{120}>(5/2)^6$, the fidelity exceeds $9/10$ within $120$ rounds, each round keeping at least $5/18$ of the pairs. At fidelity at least $9/10$, hashing~\cite{BDSW96} yields more than $1-\hb(9/10)-\tfrac1{10}\log3>3/10$ ebits per pair.
\end{proof}

The rate \eqref{eq:rate} is only a certificate of positivity; the point is that it is explicit and that it is obtained inside the antidegradable channels, where no one-way quantum or private information can be sent even jointly.

\begin{theorem}[Universality of the activator]\label{thm:universal}
Let $\rho$ be any NPT state on $\C^d\otimes\C^d$. There is a one-sided local filter $I\otimes G$ such that $\tr[F_d(I\otimes G)\rho(I\otimes G)^\dagger]<0$; hence $\ED(\rho\otimes\eta_d)>0$ for every NPT $\rho$, with the explicit two-qubit output \eqref{eq:Rrho}.
\end{theorem}
\begin{proof}
For a state $\sigma$, $\tr(F_d\sigma)=\bra{u_d}\sigma^{\PT}\ket{u_d}$, and $((I\otimes G)\rho(I\otimes G)^\dagger)^{\PT}=(I\otimes\bar G)\rho^{\PT}(I\otimes\bar G)^\dagger$. Thus $\tr(F_d\sigma)=\bra w\rho^{\PT}\ket w$ with $w=(I\otimes G^T)\ket{u_d}=\vect(G)$. Choosing $G$ as the matrix of a vector $w$ with $\bra w\rho^{\PT}\ket w<0$ gives the claim; Lemma~\ref{lem:contraction} then applies.
\end{proof}

\begin{theorem}[Structural equivalences]\label{thm:equiv}
The following are equivalent, and all three hold by~\cite{Faisal26}: \textup{(1)} some NPT state has $\ED=0$; \textup{(2)} there are channels with $\Qtw(\cN)=\Qtw(\cM)=0$ and $\Qtw(\cN\otimes\cM)>0$; \textup{(3)} the set of channels with $\Qtw=0$ is not convex (for suitable fixed dimensions). The analogous statements for $\KD$ and $\Ptw$ are equivalent to each other; none of them is known to hold.
\end{theorem}
\begin{proof}
(1)$\Rightarrow$(2): by Theorem~\ref{thm:universal}, a one-sided filter of $\rho$ followed by $U\otimes U$ twirling is a Werner state $W_r(f)$ with $f<0$ and $\ED=0$ (LOCC preserves $\ED=0$); it is a Choi state (marginal $I/r$), and Lemma~\ref{lem:contraction} with $\eta_r$ gives $\ED(W_r(f)\otimes\eta_r)>0$; Theorem~\ref{thm:choi} converts both statements to channels. (2)$\Rightarrow$(1): if both Choi states were PPT, the product would be PPT and every output of an adaptive protocol from local resources would be PPT, with Bell overlap at most $1/m$ (Corollary~\ref{cor:bell} for PPT states); so one factor has an NPT Choi state with $\ED=0$. (2)$\Rightarrow$(3): with flag channels $\cC_0(X)=\cN(\tr_{A_\cM}X)\oplus0$ and $\cC_1(X)=0\oplus\cM(\tr_{A_\cN}X)$ on orthogonal output sectors, each has $\Qtw=0$, while $\cC_p=p\cC_0+(1-p)\cC_1$ distributes, after Bob announces the sector, Choi states of both types at rates $p$ and $1-p$, so $\Qtw(\cC_p)\ge\min\{p,1-p\}\ED(J_\cN\otimes J_\cM)>0$ by Theorem~\ref{thm:choi} applied to the product. (3)$\Rightarrow$(2): a product of two channels can implement any of their mixtures by public selection of the factor. The implications (1)$\Rightarrow$(2) and (1)$\Rightarrow$(3) are the conditional statements of Shor, Smolin and Terhal~\cite{SST01}, now unconditional. For key, replace $\ED$ by $\KD$ and use the local whitening filter $\rho\mapsto r^{-1}(\rho_A^{-1/2}\otimes I)\rho(\rho_A^{-1/2}\otimes I)$ on the support of $\rho_A$, an invertible local filter that preserves the distinction between zero and positive key.
\end{proof}

\subsection{Open sets of activation, nonconvexity and a CHSH witness}\label{S63}

Let $\chi=W_8(-1/362)=(2897I_{64}-370F_8)/182448$, $\delta=10^{-3}$ and $\zeta=(1-\delta)\eta_8+\delta I_{256}/256$, with channels $\cW^\circ$ and $\cA_\delta$.

\begin{theorem}[Open sets of assisted activation]\label{thm:open}
Let $\cW\colon\cB(\C^8)\to\cB(\C^8)$ and $\cA\colon\cB(\C^{16})\to\cB(\C^{16})$ have Choi states $\chi+H$ and $\zeta+K$ with $H,K$ Hermitian, $\tr_BH=\tr_BK=0$, $\norm H_2\le1/5000$ and $\norm K_2\le10^{-6}$. All such perturbations are channels; $\cW$ is NPT, $\cA$ is strictly PPT, both are antidegradable, and
\begin{equation}
\Ptw(\cW)=\Qtw(\cW)=0,\qquad\Qtw(\cA)=0,\qquad Q(\cW\otimes\cA)=P(\cW\otimes\cA)=0,\qquad \Qtw(\cW\otimes\cA)\ge r_\ast ,
\end{equation}
where $r_\ast:=\frac1{600000}\bigl(\frac5{18}\bigr)^{90}$. In particular these conclusions hold on diamond-norm balls of radii $1/5000$ and $10^{-6}$ around $\cW^\circ$ and $\cA_\delta$.
\end{theorem}
\begin{proof}
\emph{The Werner factor.} $\chi=p\tau_8+(1-p)I/64$ with $p=185/189$ and $s_p=1/362$, and $\norm H_2\le1/5000<1/3024=R_8$, so Proposition~\ref{prop:balls}(i) gives $\chi+H\in\cZ$, NPT, and the zeros. Antidegradability survives: $\Theta_\chi=wA^{(3)}_8/56+(1-w)I_{512}/512$ with $w=185/1629$ and $A^{(3)}_8$ the totally antisymmetric projector of $(\C^8)^{\otimes3}$ is a symmetric extension of $\chi$ (marginal swap expectation $-w+(1-w)/8=-1/362$). If $R_{ABB'}$ is a symmetric extension of a Choi state $J$ and $\tr_BL=0$, then $R+L_{AB}\otimes I_{B'}/b+L_{AB'}\otimes I_B/b$ is symmetric with marginal $J+L$ and differs from $R$ by at most $2\norm L_\infty/b$ in operator norm; here $(1-w)/512>(1/5000)/4$.

\emph{The activator factor.} $\zeta\ge\delta/256$ and $\zeta^{\PT}\ge\delta/256$ since $\eta_8^{\PT}\ge0$, while $\norm K_\infty,\norm{K^{\PT}}_\infty\le\norm K_2$; so $\zeta+K$ is a strictly PPT Choi state and $\Qtw(\cA)=0$. The extension $(1-\delta)\Theta_\eta+\delta I_{4096}/4096$ of $\zeta$ (Theorem~\ref{thm:etaext}) has minimum eigenvalue at least $\delta/4096$, and the lift with $L=K$, $b=16$ costs at most $2\cdot10^{-6}/16$; since $\delta/4096-1/(8\cdot10^6)=61/512000000>0$, $\cA$ is antidegradable. Products of antidegradable channels have $Q=P=0$.

\emph{A uniform rate.} With $B=I_4/2-\Phi_2$ and $R(\rho,\eta)$ the output \eqref{eq:Rrho}, which is linear in both arguments, put $q(\rho,\eta)=\tr[BR(\rho,\eta)]=\tfrac1{64}\tr[(\rho^T\otimes B)\eta]$ and $s=\tr R$. At the centres, $-q(\chi,\zeta)=\tfrac{1-\delta}{4077568}-\tfrac\delta{16384}=\tfrac{6001}{32620544000}$. The effect of $B$ on the Werner system for the centre activator is $(1-\delta)F_8/11264+\delta I_{64}/16384$, so, as $\tr H=0$, the perturbation of the Werner state changes $q$ by at most $(1-\delta)\norm H_1/11264\le(1-\delta)8\norm H_2/11264$; the activator perturbation changes it by at most $\norm{\chi+H}_\infty\norm K_1/128\le(3267/182448+1/5000)\,16\norm K_2/128$. Altogether $q(\chi+H,\zeta+K)<-1/(3\cdot10^7)$. Tracing out the key qubits, $\tr_{\mathrm{key}}\zeta=(1-\delta)(4I_{64}+F_8)/264+\delta I_{64}/64$, which gives $1/6000<s<1/3000$ for all admissible perturbations. The heralded output therefore has singlet fraction $F=\tfrac12-q/s>\tfrac12+10^{-4}$. Twirl to a Werner state and apply the recurrence protocol: for $\tfrac12\le F\le\tfrac{41}{50}$, $g(F)-\tfrac12\ge\tfrac{11}{10}(F-\tfrac12)$ (equivalent to $88F^2-104F+25\le0$), $p(F)\ge5/9$, and $(11/10)^{90}>3200$, so at most $90$ rounds reach fidelity $41/50$ with retained fraction at least $(5/18)^{90}$; there hashing gives more than $1-\hb(9/50)-\tfrac9{50}\log3>1/100$. Finally $\norm{J_\cN-J_\cM}_2\le\norm{J_\cN-J_\cM}_1\le\norm{\cN-\cM}_\diamond$ gives the diamond balls.
\end{proof}

\begin{corollary}[Nonconvexity inside antidegradability]\label{cor:nonconvex}
The zero set of $\Qtw$ is nonconvex within the antidegradable channels of fixed input and output dimensions: for any pair of Theorem~\ref{thm:open}, the flagged channels $\cF_0(X)=\ketbra00\otimes(\cW\otimes\cR_2)(X)$ and $\cF_1(X)=\ketbra11\otimes\cA(X)$ from $\C^{16}$ to $\C^{32}$ ($\cR_2$ a fixed replacement channel) are antidegradable with $\Qtw=0$, while $\cF_p=p\cF_0+(1-p)\cF_1$ is antidegradable with $Q=P=0$ and $\Qtw(\cF_p)\ge\min\{p,1-p\}\,r_\ast>0$ for $0<p<1$.
\end{corollary}
\begin{proof}
Antidegradability is convex (the environment keeps the flag and applies the corresponding antidegrading map); the flagged Choi states are sorted by the announced flag and paired as in Theorem~\ref{thm:equiv}.
\end{proof}

Nonconvexity of the unassisted private capacity was shown by Elkouss and Strelchuk~\cite{ES16}; the statement here concerns the two-way quantum capacity, holds on open sets, and stays inside the antidegradable channels.

\begin{corollary}[Uniform CHSH witness]\label{cor:chsh}
For every pair $(\cW,\cA)$ of Theorem~\ref{thm:open} with Choi states $\rho,\tau$: neither $\rho$ nor $\tau$ violates CHSH after any finite-copy stochastic LOCC preprocessing (including heralded filter branches), while one fixed LOCC protocol on $L=2^{90}$ copies of $\rho\otimes\tau$ prepares, on a heralded branch of probability at least $6000^{-L}(5/9)^{L-1}$, a two-qubit state whose expectation of the fixed CHSH operator $\sqrt2(Z\otimes Z+X\otimes X)$ exceeds $38\sqrt2/25>2$. The protocol, the copy number and the settings do not depend on the perturbations.
\end{corollary}
\begin{proof}
By Masanes~\cite{Masanes06}, a CHSH violation after stochastic local preprocessing of finitely many copies implies distillability, contradicting $\ED(\rho)=\ED(\tau)=0$. For the violation, apply the heralded filter and twirl to each of the $L$ copies, and run the recurrence protocol on a complete binary tree of $90$ levels with a twirl after every step; by Theorem~\ref{thm:open} the fidelity exceeds $41/50$ after at most $90$ levels and stays there, since $g(F)-F=(1-F)(4F-1)(2F-1)/(8F^2-4F+5)\ge0$. The joint success probability is at least $s^L\prod_jp(F_j)^{2^{89-j}}>6000^{-L}(5/9)^{L-1}$. The final isotropic state $v\Phi_2+(1-v)I/4$ has $v=(4F-1)/3>19/25$ and CHSH value $2\sqrt2v$. Keeping the flags and outputting $+1$ on failure gives a completed protocol with CHSH value $2+p_0(38\sqrt2/25-2)>2$, the form used in Masanes's equivalence.
\end{proof}

This proves Theorem~\ref{thm:act}.

\subsection{What the activator is not, and an obstruction to PPT factorisation}

\begin{proposition}[The activator is far from the certified family]\label{prop:witness}
Let $Z=\seed^T/64\otimes(\Phi_2-I_4/2)$ on the shield and key systems of $\eta_8$. Then $\tr(Z\sigma)\le0$ for every $\sigma\in\cZ$ on these systems, while $\tr(Z\eta_8)=1/2038784$ and $\norm Z_\infty=13/92672$. Consequently $\eta_8\notin\cZ$,
\begin{equation}
\inf_{\sigma\in\cZ}\norm{\eta_8-\sigma}_1\ge\frac1{286},\qquad \inf_{J_\Lambda\in\cZ}\norm{\cA_8-\Lambda}_\diamond\ge\frac1{286},\qquad \norm{\cA_8-\Psi\circ\Phi}_\diamond\ge\frac1{286}
\end{equation}
for all PPT channels $\Phi\colon\cB(\C^{16})\to\cB(\C^c)$ and $\Psi\colon\cB(\C^c)\to\cB(\C^{16})$, with any intermediate dimension $c$. For $d\ge8$ the same construction with $W_d(-1/181)$ gives $\eta_d\notin\cZ$.
\end{proposition}
\begin{proof}
$\tr(Z\sigma)=\tr[(\Phi_2-I/2)R(\seed,\sigma)]$ equals $s(F-\tfrac12)$, where $R(\seed,\sigma)$ is a separable-operation output of $\seed\otimes\sigma\in\cZ$ with success probability $s$ and Bell fidelity $F\le1/2$ (Corollary~\ref{cor:bell}). The values at $\eta_8$ follow from Lemma~\ref{lem:contraction} and $\norm\seed_\infty=26/1448$. Trace duality gives $\norm{\eta_8-\sigma}_1\ge\tr[Z(\eta_8-\sigma)]/\norm Z_\infty\ge1/286$; the Choi trace norm is bounded by the diamond norm; Theorem~\ref{thm:main} puts every $J_{\Psi\circ\Phi}$ in $\cZ$.
\end{proof}

Thus the activator admits no approximate factorisation into two PPT stages, for any finite intermediate dimension, within diamond error $1/286$. Proposition~\ref{prop:witness} excludes one route to $\KD(\eta_8)=0$; it does not prove positive key. The next statement shows that the simplest key protocol on $\eta_d$ fails exactly.

\begin{proposition}[Immediate key measurement yields no key]\label{prop:immediate}
Measure the key qubits $A_2,B_2$ of $\eta_d$ in the computational basis and discard the shields; then allow arbitrary classical processing with private randomness and two-way public discussion. The resulting secret-key rate is zero for every $d\ge2$. Correspondingly, the privacy-squeezed Bell weights of $\eta_d$ are $(a+e/2,\ a-e/2,\ e/2,\ e/2)$ with $a=(d-1)/(3d-2)$ and $e=d/(3d-2)$, whose largest entry is exactly $1/2$.
\end{proposition}
\begin{proof}
In key-block order $00,01,10,11$ the diagonal blocks of $\eta_d$ are $A=2(I-F_d/d)/Z_d$ (twice) and $B=(I+F_d)/Z_d$ (twice), with $\tr A=a$ and $\tr B=e/2$, and the only off-diagonal pair is $X=[I-(1+\tfrac2d)F_d]/Z_d$ between $00$ and $11$, with $\norm X_1=e/2$; this gives the squeezed weights~\cite{HHHO09}. For the converse, take the spectral purification of $\eta_d$: in each symmetric shield sector the key qubits carry the Bell states $\Phi^\pm,\Psi^\pm$ with weights $2-\tfrac4d,2,2,2$, and in each antisymmetric sector only $\Phi^+$, with weight $4+\tfrac4d$. Eve measures her shield-label register. On the antisymmetric branch (probability $a$) the bits are equal and uniform and Eve's state is independent of them. On the symmetric odd-parity branch (probability $e$) Eve's conditional states are orthogonal, so she knows both bits. On the symmetric even-parity branch (probability $a$) Eve's conditional states $\ket{e_0},\ket{e_1}$ have overlap $-1/(d-1)$; unambiguous discrimination identifies the bit with probability $1-s$, $s=1/(d-1)$, and is inconclusive otherwise. Eve outputs $Z=x$ on a conclusive outcome and $Z=\,?$ otherwise. In the class $Z=\,?$ the weight of equal bits is $a+as=d/(3d-2)=e$, equal to the weight of unequal bits, and all bits are uniform, so $P_{AB\mid Z}=P_{A\mid Z}P_{B\mid Z}$ for every value of $Z$. Maurer's bound $S(A;B\|Z)\le I(A;B|Z)=0$~\cite{Maurer93} gives zero key for every classical protocol, and the construction is applied copywise.
\end{proof}

Coherent shield processing before measurement is outside Proposition~\ref{prop:immediate}; whether $\KD(\eta_8)>0$ is open (Sec.~\ref{sec:smopen}). Replacing the activator by a PPT channel with positive private capacity gives a cleaner one-way statement.

\begin{proposition}[A PPT activator with positive private capacity]\label{prop:whitened}
Let $\tau_0$ be the four-dimensional PPT key state of Sec.~\ref{sec:smprivate} ($k_0=1-\hb(2-\sqrt2)>1/50$), embed it isometrically into the shields of $\eta_8$ with the key qubits fixed to $\ket{00}$ to obtain $\kappa$, and for $0<p<1$ let $\tilde\eta_p=p\eta_8+(1-p)\kappa$, $r_p=\tr_B\tilde\eta_p$ and $J_p=\tfrac1{16}(r_p^{-1/2}\otimes I)\tilde\eta_p(r_p^{-1/2}\otimes I)$, the Choi state of a PPT channel $\cB_p$. Then $\Qtw(\cB_p)=0$, $\Qtw(\cN_\ast\otimes\cB_p)>0$, and with $\delta_p=p/(4-3p)$,
\begin{equation}
P(\cB_p)\ge(1-\delta_p)k_0-\delta_p-2\hb(\delta_p),\qquad P(\cB_{1/1000})>\frac{1549}{150000}>\frac1{100},
\end{equation}
and $\Qtw(\cN_\ast\otimes\cB_{1/1000})\ge\frac1{4-3/1000}\cdot\frac1{5000}\bigl(\frac5{18}\bigr)^{280}\frac3{10}$.
\end{proposition}
\begin{proof}
Both summands of $\tilde\eta_p$ are PPT and local filtering preserves PPT, so $\Qtw(\cB_p)=0$. Restricting the input to the four-dimensional subspace $S$ carrying $\kappa$ gives the Choi state $\sigma_p=(1-\delta_p)\kappa+\delta_p\nu$ with $\nu=4(P_S\otimes I)\eta_8(P_S\otimes I)$ (the eigenvalue of $r_p$ on $S$ is $(4-3p)/16$). For the equiprobable inputs $\ketbra xx\otimes I_2/2$ on $S$, the receiver and environment outputs are those of a key measurement on a purification of $\sigma_p$, and $H(X|E)=S(\Delta\sigma_p)-S(\sigma_p)$ with $\Delta$ the pinching of the reference key. Concavity and the mixing bound give $H(X|E)_{\sigma_p}\ge(1-\delta_p)H(X|E)_\kappa-\hb(\delta_p)=(1-\delta_p)-\hb(\delta_p)$, while Bob's key measurement has $H(X|Y)\le\hb(\delta_p)+(1-\delta_p)\hb(2-\sqrt2)+\delta_p$; Devetak's coding theorem~\cite{Devetak05} gives the private-information bound, and $\delta_{1/1000}=1/3997$ with $\hb(\delta)\le\delta\log(e/\delta)<14/3000$ gives the number. Activation: the Bell contraction maps $\seed\otimes\kappa$ to $\alpha\ketbra{00}{00}$ with $\alpha=(23-\tfrac32q_0)/92672>0$, so the output on $\seed\otimes\tilde\eta_p$ is $pR_{\seed}+(1-p)\alpha\ketbra{00}{00}$, whose singlet partial-transpose expectation $-p/2038784$ is negative for every $p>0$; the inverse whitening filter $r_p^{1/2}/\norm{r_p}_\infty^{1/2}$ succeeds with probability $1/(4-3p)$. At $p=1/1000$ the normalised output has success probability above $1/5000$ and fidelity above $\tfrac12+\tfrac1{500000}$, and $280$ recurrence rounds reach $9/10$ since $(21/20)^{280}>(5/2)^{14}>2\cdot10^5$.
\end{proof}

Unlike $\cA_8$, the channel $\cB_p$ is not antidegradable, since its private capacity is positive. This is therefore two-way activation of an NPT zero-private-capacity channel by a PPT channel with positive private capacity, the two-way analogue of the Smith--Yard pairing~\cite{SmithYard08}, and not a superactivation of key.
\section{Private information with a finite distillation horizon}\label{sec:smprivate}

Watrous~\cite{Watrous04} showed that distillable states may need arbitrarily many copies before any distillation test succeeds, and Cubitt et al.~\cite{CEMOPS15} that a channel's quantum capacity may be invisible to any prescribed number of uses. This section constructs, in fixed local dimension four, an NPT channel family whose \emph{private} information is uniformly positive while no adaptive protocol with at most $N$ uses can produce even an entangled two-qubit state. The horizon is controlled by the Schmidt-rank-two margins $m_n(d)$ of \eqref{eq:mn}, for which we prove a sharp two-copy value.

\subsection{The Hadamard key state and the family \texorpdfstring{$\xi_p$}{xi\_p}}

Each party holds a key qubit and a shield qubit, with bipartition $A_kA_s\colon B_kB_s$. On the two shields, in the basis $00,01,10,11$, let $P=\diag(1,0,0,1)$, $V=\ketbra{00}{00}+\ketbra{01}{10}+\ketbra{10}{01}-\ketbra{11}{11}$, $H=(\ketbra{00}{00}+\ketbra{00}{11}+\ketbra{11}{00}-\ketbra{11}{11})/\sqrt2$, $q_0=2-\sqrt2$, $X=V/4$ and $Y=H/2$. In joint-key block order $00,01,10,11$ the Hadamard PPT key state of Horodecki, Pankowski, Horodecki and Horodecki~\cite{HPHH08} is
\begin{equation}\label{eq:tau0}
\tau_0=\frac12\begin{pmatrix}q_0I_4/4&0&0&q_0X\\0&(1-q_0)P/2&(1-q_0)Y&0\\0&(1-q_0)Y&(1-q_0)P/2&0\\q_0X&0&0&q_0I_4/4\end{pmatrix}.
\end{equation}
The identities $V^2=I$, $H^2=P$, $X^{\PT_{B_s}}=Y/\sqrt2$, $Y^{\PT_{B_s}}=\sqrt2X$ and $q_0/\sqrt2=1-q_0$ show that $\tau_0\ge0$, $\tr\tau_0=1$ and $\tau_0^{\PT}=\tau_0$. Its nonzero eigenvalues are $q_0/4$ (four times) and $(1-q_0)/2$ (twice), both marginals are $I_4/4$, and $\ket{\Phi^+}_{A_kB_k}\ket{\Psi^-}_{A_sB_s}\in\ker\tau_0$ because $V\ket{\Psi^-}=-\ket{\Psi^-}$. Measuring the key qubits gives, with Eve holding a purification, $H(X|E)=S(\Delta_{A_k}\tau_0)-S(\tau_0)=1$ and $H(X|Y)=\hb(q_0)$, so the one-way key of $\tau_0$ is at least
\begin{equation}
k_0:=1-\hb(q_0)\ge\frac{2(q_0-\tfrac12)^2}{\ln2}>\frac{289}{14000}>\frac1{50}
\end{equation}
by~\cite{DW05}. Let $J=\bigl(\begin{smallmatrix}0&-1\\1&0\end{smallmatrix}\bigr)$ act on $B_s$ and $\sigma=(I\otimes J)\tau_0(I\otimes J)^T$; this real rotation preserves $\tau^{\PT}=\tau$ and the marginals and sends the kernel vector to $-\ket{\phi_4}$, so $\sigma\ket{\phi_4}=0$ in the ordering $A_kA_s\colon B_kB_s$. (In the Letter the rotated state is still called $\tau_0$.) Put
\begin{equation}\label{eq:xip}
a=\frac1{12000},\qquad\theta=\frac{4I_{16}-F_4}{60}=W_4(0),\qquad\nu=\frac{8I_{16}-3F_4}{116}=W_4\bigl(-\tfrac4{29}\bigr),
\end{equation}
\begin{equation}\label{eq:xip2}
\xi_p=(1-a-p)\sigma+a\theta+p\nu\qquad(0\le p\le a).
\end{equation}
All three summands have marginal $I_4/4$, so $\xi_p$ is the Choi state of the channel $\cM_p=(1-a-p)\cS+a\Theta+p\cV$ on $\cB(\C^4)$, with $\cV(Z)=(8\tr(Z)I-3Z^T)/29$ and $\cS,\Theta$ the PPT channels with Choi states $\sigma,\theta$.

\begin{lemma}[Exact spectrum at the NPT boundary]\label{lem:xispec}
For $0<p\le a$, $\xi_p\ge(a/20)I$ is positive definite, and
\begin{equation}\label{eq:xiPT}
\xi_p^{\PT}=(1-a-p)\sigma+\frac a{15}(I-\Phi_4)+\frac p{116}(8I-12\Phi_4)
\end{equation}
has exactly one negative eigenvalue, $-p/29$ on $\phi_4$; thus $\norm{\xi_p^{\PT}}_1=1+2p/29$, and $\xi_0^{\PT}\ge A(I-\Phi_4)$ with $A=a/15=1/180000$.
\end{lemma}
\begin{proof}
$\theta\ge1/20$. In \eqref{eq:xiPT}, $\phi_4$ is annihilated by the first two terms and is an eigenvector of the third with eigenvalue $-4p/116$; on $\phi_4^\perp$ the second term is at least $a/15$ and the others are positive.
\end{proof}

\subsection{Schmidt-rank-two margins}\label{sec:margins}

Recall \eqref{eq:mn}: for $d\ge3$ and $n\ge1$, $m_n(d)=\min\{\bra v(I-\Phi_d)^{\otimes n}\ket v:\norm v=1,\SR(v)\le2\}$, with Schmidt rank taken across $A^n\colon B^n$. Under the vectorisation $v=\vect Z$, $Z\in\cB(\C^d)^{\otimes n}$, Schmidt rank is matrix rank and $\bra v(I-\Phi_d)^{\otimes n}\ket v=\sum_{S\subseteq[n]}(-d)^{-\abs S}\norm{\tr_SZ}_2^2$; the cases $n=1$ and $n=2$ read
\begin{equation}\label{eq:m12}
\norm Z_2^2-\frac{\abs{\tr Z}^2}d,\qquad \norm Z_2^2-\frac{\norm{\tr_1Z}_2^2+\norm{\tr_2Z}_2^2}d+\frac{\abs{\tr Z}^2}{d^2}.
\end{equation}

\begin{theorem}[Sharp one- and two-copy margins; recursion]\label{thm:twocopy}
For every $d\ge3$,
\begin{equation}
m_1(d)=1-\frac2d,\qquad m_2(d)=\Bigl(1-\frac2d\Bigr)\Bigl(1-\frac1d\Bigr),\qquad m_n(d)\ge\frac{m_{n-1}(d)^2}9\quad(n\ge2),
\end{equation}
and $m_n(d)\le(1-\tfrac2d)(1-\tfrac1d)^{n-1}$ for all $n$.
\end{theorem}
\begin{proof}
The upper bound is attained by $v=\psi_2\otimes\ket{11}^{\otimes(n-1)}$ with $\psi_2=(\ket{11}+\ket{22})/\sqrt2$ on the first copy, which has Schmidt rank two. For $n=1$, $\abs{\tr Z}^2\le\rank(Z)\norm Z_2^2\le2\norm Z_2^2$ gives $m_1\ge1-2/d$. For $n=2$ we use the partial-trace inequality of Fraser, Huber, Pozsgay and Vona~\cite[Theorem A]{FHPV26} (the rank-two case was obtained concurrently in~\cite{BGH26,SongChen26,FuGaoPark26}, building on~\cite{CostaRico25}): for every $Z\in\cB(\C^d\otimes\C^d)$ of rank at most $r$,
\begin{equation}\label{eq:FHPV}
\norm{\tr_1Z}_2^2+\norm{\tr_2Z}_2^2\le r\norm Z_2^2+\frac{\abs{\tr Z}^2}r .
\end{equation}
With $r=2$ in \eqref{eq:m12},
\begin{equation}
\bra v(I-\Phi_d)^{\otimes2}\ket v\ge\Bigl(1-\frac2d\Bigr)\norm Z_2^2-\frac{d-2}{2d^2}\abs{\tr Z}^2\ge\Bigl(1-\frac2d\Bigr)\Bigl(1-\frac1d\Bigr)\norm Z_2^2 ,
\end{equation}
using $\abs{\tr Z}^2\le2\norm Z_2^2$ once more. The recursion is proved in Sec.~\ref{sec:smkernel}.
\end{proof}

\begin{conjecture}\label{conj:mn}
$m_n(d)=(1-\tfrac2d)(1-\tfrac1d)^{n-1}$ for all $n\ge1$ and $d\ge3$; equivalently, the vector $\psi_2\otimes\ket{11}^{\otimes(n-1)}$ is optimal and entanglement across copies never helps.
\end{conjecture}

The conjecture is an $n$-partite partial-trace inequality for rank-two operators. A gradient search over Schmidt-rank-two vectors (analytic gradients, many random starts) returns the conjectured values to seven digits for $(d,n)\in\{(3,2),(4,2),(3,3),(4,3),(3,4),(5,3),(4,4)\}$; the scripts are supplied with the source. One-copy undistillability does not imply two-copy undistillability for general NPT states~\cite{TCH26}, which is why the horizon statements below track every $n\le N$ separately. In what follows $\underline m_n$ denotes the proved lower bound ($\underline m_1=1-2/d$, $\underline m_2=(1-2/d)(1-1/d)$, $\underline m_n=\underline m_{n-1}^2/9$ for $n\ge3$), and every statement remains true with $\underline m_n$ replaced by the conjectured value if Conjecture~\ref{conj:mn} holds. In dimension four, $\underline m_1=1/2$ and $\underline m_2=3/8$.

\subsection{Undistillability through a prescribed number of uses}

\begin{theorem}[Fixed-dimension finite-copy obstruction]\label{thm:horizonSM}
For $N\ge1$ let $p_N=A^N\underline m_N(4)/(4N)$ with $A=1/180000$; thus $p_1=1/1440000$ and $p_2=3\cdot(180000)^{-2}/64$. The full-rank NPT state $\xi_{p_N}$ satisfies
\begin{equation}\label{eq:horizon}
\bra v(\xi_{p_N}^{\PT})^{\otimes n}\ket v\ge\tfrac12A^n\underline m_n(4)>0\qquad(1\le n\le N,\ \norm v=1,\ \SR(v)\le2),
\end{equation}
so no stochastic LOCC protocol on at most $N$ copies produces an NPT two-qubit state. Consequently, for the channel $\cM_{p_N}$: $Q^{(1)}(\cM_{p_N}^{\otimes n})=\max_\rho I_c(\rho,\cM_{p_N}^{\otimes n})=0$ for $1\le n\le N$; every adaptive protocol with at most $N$ uses, two-way classical communication and an initially separable state has output Bell overlap at most $1/m$ with $\Phi_m$ for every $m\ge2$, also on every nonzero success branch; and every such output obeys the shield bounds of Theorem~\ref{thm:rank} and Corollary~\ref{cor:shield}.
\end{theorem}
\begin{proof}
By Lemma~\ref{lem:xispec}, $(\xi_0^{\PT})^{\otimes n}\ge A^n(I-\Phi_4)^{\otimes n}$, so $\bra v(\xi_0^{\PT})^{\otimes n}\ket v\ge A^n\underline m_n$. Since $\norm{\xi_p^{\PT}}_\infty\le1$ and $\norm{\xi_p^{\PT}-\xi_0^{\PT}}_\infty=p\norm{\nu^{\PT}-\sigma}_\infty\le2p$, telescoping gives $\norm{(\xi_p^{\PT})^{\otimes n}-(\xi_0^{\PT})^{\otimes n}}_\infty\le2np$, and $2np_N\le\tfrac12A^N\underline m_N\le\tfrac12A^n\underline m_n$ for $n\le N$, because $A^n\underline m_n$ decreases in $n$. A product-Kraus branch producing an NPT two-qubit state would pull its negative vector back to a Schmidt-rank-two vector violating \eqref{eq:horizon}, and a sum of branches with negative expectation has a negative summand~\cite{HHH98}. For the channel statements, the joint reference--output state of $\cM_p^{\otimes n}$ for any input purification is a local filter of $\xi_p^{\otimes n}$, so its partial transpose is $2$-block positive; the reduction map $R(Z)=\tr(Z)I-Z=\sum_{i<j}K_{ij}Z^TK_{ij}^\dagger$ with rank-two $K_{ij}=\ketbra ij-\ketbra ji$ shows that $2$-block positivity of $\omega^{\PT}$ implies $\omega\le I\otimes\omega_B$~\cite{HH99}, hence $S(\omega)\ge S(\omega_B)$ by operator monotonicity of the logarithm, so every coherent information is nonpositive and a pure input attains zero. Adaptive protocols are handled by Lemma~\ref{lem:choi} (heralded substitution with probability $16^{-n}$), and the Bell ceiling by the twirl-and-project argument of Corollary~\ref{cor:bell}, which only used that the output cannot be converted into an NPT two-qubit state. Separable operations preserve one-copy undistillability, which gives the shield bounds.
\end{proof}

\subsection{Uniformly positive private information}

\begin{proposition}[Positive private information]\label{prop:private}
For every $0<p\le a$,
\begin{equation}
P(\cM_p)\ge P^{(1)}(\cM_p)\ge(1-\epsilon)k_0-\epsilon-2\hb(\epsilon)>\frac{1549}{150000}>\frac1{100},\qquad\epsilon=a+p\le\frac1{6000},
\end{equation}
attained on the ensemble $p_x=\tfrac12$, $\rho_x=\ketbra xx\otimes I_2/2$, $x\in\{0,1\}$, without any backward communication.
\end{proposition}
\begin{proof}
Undoing the rotation $J$ writes $\xi_p$ as $(1-\epsilon)\tau_0+\epsilon\zeta$ for some state $\zeta$. With Eve holding a purification and $X$ the measured reference key, $H(X|E)=S(\Delta_{A_k}\rho)-S(\rho)$, because conditional on the projective outcome the remaining systems are jointly pure. Concavity of entropy and the mixing bound $S(\rho)\le(1-\epsilon)S(\tau_0)+\epsilon S(\zeta)+\hb(\epsilon)$ give $H(X|E)\ge(1-\epsilon)\cdot1+\epsilon[S(\Delta\zeta)-S(\zeta)]-\hb(\epsilon)\ge1-\epsilon-\hb(\epsilon)$, since dephasing does not decrease entropy. Bob rotates back and measures his key: $H(X|Y)\le(1-\epsilon)\hb(q_0)+\epsilon+\hb(\epsilon)$. The reference marginal of $\xi_p$ is $I_4/4$, so measuring the reference key is the stated prepare-and-measure ensemble and the environment states are the complementary outputs; data processing gives $\chi(X;B)-\chi(X;E)\ge H(X|E)-H(X|Y)$. Finally $\epsilon<1/3000$ and $\hb(1/3000)<14/3000$ give $(2999/3000)(1/50)-1/3000-28/3000=1549/150000$; Devetak's theorem~\cite{Devetak05} gives $P\ge P^{(1)}$.
\end{proof}

\begin{theorem}[Half-erasure superadditivity and separation from zero private capacity]\label{thm:erasure}
Let $\cE_{1/2,4}$ be the erasure channel on $\C^4$ with erasure probability $1/2$, so that $Q(\cE_{1/2,4})=0$. For every $0<p\le a$,
\begin{equation}
Q^{(1)}(\cM_p\otimes\cE_{1/2,4})\ge\tfrac12P^{(1)}(\cM_p)>\frac{1549}{300000},\qquad Q(\cM_p\otimes\cE_{1/2,4})-Q(\cM_p)-Q(\cE_{1/2,4})>0.00515,
\end{equation}
and every channel $\cL\colon\cB(\C^4)\to\cB(\C^4)$ with $\norm{\cM_p-\cL}_\diamond\le1/20000$ has $P(\cL)>319/150000$; in particular $\inf\{\norm{\cM_p-\cL}_\diamond:P(\cL)=0\}>1/20000$, while $\Qtw(\cM_p)\le\log(1+2p/29)\to0$.
\end{theorem}
\begin{proof}
With an auxiliary $C\simeq\C^4$ and $\ket{\psi_x}_{AC}=2^{-1/2}\sum_s\ket{x,s}_A\ket{x,s}_C$ purifying $\rho_x$, the Smith--Yard computation~\cite{SmithYard08} gives $I_c(\varrho_{AC},\cM_p\otimes\cE_{1/2,4})=\tfrac12[\chi(X;B)-\chi(X;E)]$ for $\varrho=\tfrac12\sum_x\ketbra{\psi_x}{\psi_x}$, since the flagged erasure branches send $C$ to Bob or to Eve with equal probability and the flag entropies cancel. Proposition~\ref{prop:private} gives the bound; $Q(\cM_p)\le\log(1+1/174000)<10^{-5}$ by Proposition~\ref{prop:PTnorm} below. For the separation, the Leung--Smith continuity bound~\cite{LeungSmith09} for output dimension four reads $\abs{P(\cM_p)-P(\cL)}\le32\varepsilon+8\hb(\varepsilon)$ with $\varepsilon=\norm{\cM_p-\cL}_\diamond$; at $\varepsilon=1/20000$, $\hb(\varepsilon)<33/40000$ and the right side is below $41/5000$, so $P(\cL)>1549/150000-41/5000=319/150000$. The zero set of $P$ is compact, so the distance is attained and the inequality is strict.
\end{proof}

Hence no constant $C$ satisfies $P(\cM)\le C\,\Qtw(\cM)$ for all full-rank NPT channels on $\C^4$, and the family separates private communication from any prescribed finite list of quantum tests. The limit $p\to0$ is the PPT channel $\cM_0$ with positive private capacity; whether a single member has $Q(\cM_p)=0$ for all uses is open.

\subsection{Exact transposition norm, strong converse and simulation costs}

\begin{proposition}[Exact transposition norm and two-way strong converse]\label{prop:PTnorm}
For $0\le p\le a$, $\norm{T\circ\cM_p}_\diamond=\norm{\cM_p\circ T}_\diamond=1+2p/29$. Every adaptive protocol with $n$ uses of $\cM_p$, two-way classical communication and an initially separable state has completed output $\omega$ with $\norm{\omega^{\PT}}_1\le(1+2p/29)^n$ and Bell overlap $\tr(\Phi_m\omega)\le(1+2p/29)^n/m$; hence $Q(\cM_p)\le\Qtw(\cM_p)\le\log(1+2p/29)$.
\end{proposition}
\begin{proof}
The normalised Choi matrices of $T\circ\cV$ and $\cV\circ T$ both equal $\nu^{\PT}=\tfrac2{29}(I-\Phi_4)-\tfrac1{29}\Phi_4$, whose positive and negative parts have traces $30/29$ and $1/29$ and scalar marginals, so both maps are differences of multiples of channels and have diamond norm $31/29$, attained on $\phi_4$; $T\circ\cS$, $T\circ\Theta$ (and the reversed orders) are channels since $\sigma,\theta$ are PPT. The triangle inequality gives $\le1+2p/29$, and $\phi_4$ gives $\ge$ by Lemma~\ref{lem:xispec}. LOCC does not increase $\norm{\omega^{\PT}}_1$~\cite{VidalWerner02}, and a channel use in either direction multiplies it by at most $\norm{T\circ\cM_p}_\diamond$ or $\norm{\cM_p\circ T}_\diamond$, because moving the transmitted system across the cut composes the Bob-partial-transposed state with $T\circ\cM_p$ or $\cM_p\circ T$ on that system. Then $\tr(\Phi_m\omega)=\tr(\Phi_m^{\PT}\omega^{\PT})\le\norm{\omega^{\PT}}_1/m$, and $m=2^{nR}$ with $R>\log(1+2p/29)$ forces exponential decay; this is the channel log-negativity bound of~\cite{HolevoWerner01}.
\end{proof}

\begin{proposition}[Exact PPT simulation cost versus LOCC cost]\label{prop:pptcost}
Let $\cN$ have normalised Choi state $C$ with input dimension $d$, let $H=C^{\PT}$, $t=\norm H_1$, and suppose $\abs H^{\PT}\ge0$ with $\tr_B\abs H^{\PT}=tI/d$. Then the exact PPT entanglement cost of $C$ and the exact parallel and sequential PPT simulation costs of $\cN$ all equal $\log t$. For $\xi_p$ this gives
\begin{equation}
E^{\mathrm{PPT}}_{C,0}(\xi_p)=E^{\mathrm{PPT,par}}_{C,0}(\cM_p)=E^{\mathrm{PPT,seq}}_{C,0}(\cM_p)=\log\Bigl(1+\frac{2p}{29}\Bigr),
\end{equation}
while the LOCC costs satisfy $\EC(\xi_p)\ge\KD(\xi_p)>1549/150000$ and $E^{\mathrm{LOCC}}_C(\cM_p)\ge P(\cM_p)>1549/150000$; the ratio of LOCC to exact PPT cost is at least $29\ln2\cdot1549/(2p\cdot150000)$ and diverges as $p\to0$ at fixed dimension.
\end{proposition}
\begin{proof}
$B=\abs H^{\PT}/t$ is the Choi state of a PPT channel $\cS$ with $J_\cS^{\PT}=\abs{J_\cN^{\PT}}/t$. For $K\ge t+1$, the bipartite operation that measures $\{\Phi_K,I-\Phi_K\}$ on the shared resource and applies $\cN$ or $\cS$ accordingly is completely PPT preserving: on the symmetric and antisymmetric eigenspaces of $\Phi_K^{\PT}=F_K/K$ its partially transposed Choi matrix is $[J_\cN^{\PT}+(K-1)J_\cS^{\PT}]/K$ and $[-J_\cN^{\PT}+(K+1)J_\cS^{\PT}]/K$, both positive because $-\abs H\le H\le\abs H$. The hypotheses tensorise ($t^n$, $\cS^{\otimes n}$), so $K_n=\lceil t^n+1\rceil$ suffices in parallel; sequentially, $\cN\otimes\id_L$ satisfies the hypothesis with parameter $tL$ and comparison channel $\cS\otimes\cD_L$ ($\cD_L$ completely depolarising), so choosing $K_{j-1}=\lceil tK_j+1\rceil$ backwards from $K_n=1$ gives $K_0\le t^n+2(t^n-1)/(t-1)$ and rate $\log t$. Conversely, feeding halves of maximally entangled states into any simulator prepares $C^{\otimes n}$ from $\Phi_{K_n}$ by PPT operations, under which $\norm{\cdot^{\PT}}_1$ is monotone, so $t^n\le K_n$. For $\xi_p$: $\abs{\xi_p^{\PT}}^{\PT}=\xi_p+\tfrac p{58}F_4=(1-a-p)\sigma+a\tfrac{4I-F_4}{60}+p\tfrac{8I-F_4}{116}\ge\tfrac a{20}+\tfrac{7p}{116}$, with marginal $(1+2p/29)I_4/4$. The LOCC bounds are $\KD\le\EC$~\cite{HHHO09}, Proposition~\ref{prop:private}, and the fact that $k$ input ebits with public communication cannot yield more than $k$ secret bits.
\end{proof}

The exact PPT state cost under positive binegativity is due to Audenaert, Plenio and Eisert~\cite{APE03}, and channel simulation with sequential recycling to Wang and Wilde~\cite{WangWilde23}; the balanced criterion is proved directly above and does not use the additivity statement withdrawn in the erratum of~\cite{WangWilde23}. Theorem~\ref{thm:horizon} of the Letter collects Theorem~\ref{thm:twocopy}, Proposition~\ref{prop:private}, Theorem~\ref{thm:horizonSM} and Propositions~\ref{prop:PTnorm}--\ref{prop:pptcost}.

\subsection{A finite-horizon NPT repeater example}

\begin{corollary}[Finite-horizon privacy tests through an untrusted station]\label{cor:nptrepeater}
Let the two links be oriented copies of $\xi_{p_{4N}}$, $\xi_{AC_1}$ and $\xi_{C_2B}$, with Charlie holding $C_1C_2$. Each link has one-way key and private capacity above $1549/150000$, yet every normalised endpoint output of a tripartite separable operation on at most $N$ link pairs, with Charlie's systems given to Eve, obeys \eqref{eq:finitehorizonPT} with $r=2$; for $K=2$ its trace distance from every private bit is at least $(3-\sqrt{2+\sqrt3})/4>0.267$. The same holds for adaptive protocols making at most $N$ calls on each of two channels $\cM_{p_{4N}}$ oriented toward Charlie.
\end{corollary}
\begin{proof}
The joint link state across $AB\colon C_1C_2$ is $\xi_{p_{4N}}^{\otimes2}$, which is $2N$-undistillable by Theorem~\ref{thm:horizonSM}; apply Theorem~\ref{thm:repeater}(a) with $r=2$, and Lemma~\ref{lem:choi} for channels.
\end{proof}
\section{Towards NPT bound entanglement with positive key, and tensor-stable positivity}\label{sec:smcandidate}

The state $\Omega=\seed\otimes\tau_0$ on $\C^{32}\otimes\C^{32}$ is NPT with $\KD(\Omega)\ge k_0>1/50$. If $\ED(\Omega)=0$, then $\Omega$ is an NPT bound entangled state with positive distillable key, which would settle the remaining existence question raised in~\cite{Blakaj26}. By \eqref{eq:distcrit}, $\ED(\Omega)=0$ is equivalent to $2$-block positivity of $(\seed^{\PT}\otimes\tau_0)^{\otimes n}$ for every $n$; below this is rephrased as tensor-stable positivity of an explicit pair of maps. We show that it is one-copy key undistillable.

\subsection{Schmidt number and one-copy undistillability}

\begin{lemma}[Block positivity under tensoring with a bounded-Schmidt-number state]\label{lem:SNtensor}
If $X$ on $A_1B_1$ is $rs$-block positive and $Y\ge0$ on $A_2B_2$ has Schmidt number at most $s$, then $X\otimes Y$ is $r$-block positive across $A_1A_2\colon B_1B_2$.
\end{lemma}
\begin{proof}
Write $Y=\sum_m\ketbra{t_m}{t_m}$ with $\SR(t_m)\le s$. For $v=\sum_{k=1}^ra_k\otimes b_k$, the vectors $v_m=(I\otimes\bra{t_m})v$ are sums of $rs$ product vectors, so $\bra vX\otimes Y\ket v=\sum_m\bra{v_m}X\ket{v_m}\ge0$.
\end{proof}

\begin{proposition}[The Hadamard key state has Schmidt number at most three]\label{prop:SNtau}
In the key$\otimes$shield notation of \eqref{eq:tau0}, let $h_\pm$ be the normalised eigenvectors of the Hadamard $H$ on $\mathrm{span}\{\ket{00},\ket{11}\}$, $h_+=\cos\tfrac\pi8\ket{00}+\sin\tfrac\pi8\ket{11}$ and $h_-=-\sin\tfrac\pi8\ket{00}+\cos\tfrac\pi8\ket{11}$. Then
\begin{equation}\label{eq:taudecomp}
\tau_0=\frac{q_0}4\Bigl[\ketbra{e_1}{e_1}+\ketbra{e_3}{e_3}+\ketbra{f_+}{f_+}+\ketbra{f_-}{f_-}\Bigr]+\frac{1-q_0}2\Bigl[\ketbra{g_1}{g_1}+\ketbra{g_2}{g_2}\Bigr],
\end{equation}
with the orthonormal vectors $e_1=\Phi^+\otimes\ket{00}$, $e_3=\Phi^-\otimes\ket{11}$, $f_\pm=(\Phi^+\otimes\Psi^+\pm\Phi^-\otimes\Psi^-)/\sqrt2$, $g_1=\sin\tfrac\pi8\,\Psi^+\otimes h_++\cos\tfrac\pi8\,\Psi^-\otimes h_-$ and $g_2=\cos\tfrac\pi8\,\Psi^+\otimes h_+-\sin\tfrac\pi8\,\Psi^-\otimes h_-$. Across $A_kA_s\colon B_kB_s$ the vectors $e_1,e_3,f_\pm$ have Schmidt rank two and $g_1,g_2$ have Schmidt rank three. Hence $\SN(\tau_0)\le3$.
\end{proposition}
\begin{proof}
The $q_0/4$ eigenspace of $\tau_0$ is spanned by $\Phi^+\otimes\ket{00}$, $\Phi^+\otimes\Psi^+$, $\Phi^-\otimes\ket{11}$ and $\Phi^-\otimes\Psi^-$ (the $\pm1$ eigenvectors of $V$ paired with $\Phi^\pm$), and the $(1-q_0)/2$ eigenspace by $\Psi^+\otimes h_+$ and $\Psi^-\otimes h_-$; rotating orthonormal bases within eigenspaces gives \eqref{eq:taudecomp}. In the $4\times4$ matrix picture with rows $(a_k,a_s)$ and columns $(b_k,b_s)$, $\Phi^\pm\otimes s$ is block diagonal with blocks $(S_s,\pm S_s)/\sqrt2$ and $\Psi^\pm\otimes s$ is block off-diagonal with blocks $(S_s,\pm S_s)/\sqrt2$, where $S_s$ is the $2\times2$ matrix of the shield vector $s$. Thus $f_\pm$ has blocks $S_{\Psi^+}\pm S_{\Psi^-}$ and $S_{\Psi^+}\mp S_{\Psi^-}$, each of rank one, and $g_1$ has blocks $\sin\tfrac\pi8S_{h_+}+\cos\tfrac\pi8S_{h_-}=\diag(0,1)$ and $\sin\tfrac\pi8S_{h_+}-\cos\tfrac\pi8S_{h_-}=\diag(\sin\tfrac\pi4,-\cos\tfrac\pi4)$, of ranks one and two; similarly for $g_2$.
\end{proof}

\begin{theorem}[The candidate is one-copy undistillable]\label{thm:omega1}
Let $\rho$ be a state on $\C^d\otimes\C^d$ whose partial transpose is $6$-block positive; this holds for $\seed$, whose partial transpose is $7$-block positive, and for every $W_d(f)$ with $d\ge8$ and $f\ge-1/181$. Then $\rho\otimes\tau_0$ is one-copy undistillable. In particular $\Omega=\seed\otimes\tau_0$ is an NPT, one-copy-undistillable state with $\KD(\Omega)\ge k_0>1/50$, and every output of a one-copy LOCC protocol on $\Omega$ obeys Theorem~\ref{thm:rank}.
\end{theorem}
\begin{proof}
For a unit vector $v$ of Schmidt rank at most $r$, $\abs{\braket{u_d}v}^2\le r$, so $W_d(f)^{\PT}=[(d-f)I+(df-1)\ketbra{u_d}{u_d}]/[d(d^2-1)]$ is $r$-block positive if and only if $r\le(d-f)/(1-df)$; for $\seed$ this threshold is $1449/189>7$, and for $d\ge8$, $f\ge-1/181$ it exceeds $7.6$. Lemma~\ref{lem:SNtensor} with $r=2$, $s=3$ and Proposition~\ref{prop:SNtau} give the claim.
\end{proof}

For two copies we have only numerical evidence. The operator $(\Omega^{\PT})^{\otimes2}=(\seed^{\PT})^{\otimes2}\otimes\tau_0^{\otimes2}$ is $2$-block positive if and only if $\min\bra v(\Omega^{\PT})^{\otimes2}\ket v\ge0$ over Schmidt-rank-two vectors on $\C^{1024}\otimes\C^{1024}$. Minimising the ratio $\bra v(\Omega^{\PT})^{\otimes2}\ket v/\bra v(I\otimes\tau_0)^{\otimes2}\ket v$ (a weighting that keeps the search away from the kernel of $\tau_0^{\otimes2}$) with analytic gradients from random starts, the smallest value found is $1.335\times10^{-4}>0$; for comparison, the two-copy minimum for $\seed$ is $\min_{\SR\le2}\bra v(\seed^{\PT})^{\otimes2}\ket v=340/1448^2=1.622\times10^{-4}$, which follows from \eqref{eq:FHPV} with $r=2$ because the quadratic form equals $[529\norm Z^2-69(\norm{\tr_1Z}^2+\norm{\tr_2Z}^2)+9\abs{\tr Z}^2]/1448^2$. No two-copy witness was found; this is consistent with $\ED(\Omega)=0$ but is not a proof, and Lemma~\ref{lem:SNtensor} cannot be iterated, because $(\seed^{\PT})^{\otimes2}$ is only $7$-block positive while $\SN(\tau_0^{\otimes2})$ may be as large as nine.

\subsection{Positive maps: tensor-stable two-positivity and the positive-key problem}

The Choi correspondence identifies $r$-positivity of a linear map with $r$-block positivity of its Choi matrix, so every statement above about Schmidt-rank-two vectors is a statement about $2$-positivity of maps. We record the two consequences that seem most useful for operator algebraists.

\begin{proposition}[A tensor-stable two-positive, Schwarz, completely copositive map]\label{prop:schwarz}
Let $\cP_8=T\circ\cN_\ast$, i.e.\ $\cP_8(X)=(23\tr(X)I_8-3X)/181$. Then $\cP_8$ is unital, trace preserving and completely copositive; it is $7$-positive but not $8$-positive; every tensor power $\cP_8^{\otimes n}$ is $2$-positive and therefore satisfies the Kadison--Schwarz inequality $\cP_8^{\otimes n}(X^\dagger X)\ge\cP_8^{\otimes n}(X)^\dagger\cP_8^{\otimes n}(X)$; and
\begin{equation}
\norm{\cP_8^{\otimes n}}_{\infty\to\infty}=1,\qquad\norm{\cP_8^{\otimes n}}_\diamond=\Bigl(1+\frac1{724}\Bigr)^n .
\end{equation}
\end{proposition}
\begin{proof}
The normalised Choi matrix of $\cP_8$ is $\seed^{\PT}=(23I-24\Phi_8)/1448$. A unit vector of Schmidt rank at most $k$ has $\abs{\braket{\phi_8}v}^2\le k/8$, with equality attainable, so the minimal expectation is $(23-3k)/1448$: positive for $k\le7$, negative for $k=8$. $T\circ\cP_8=\cN_\ast$ is CP. All-copy undistillability of $\seed$~\cite{Faisal26} is exactly $2$-block positivity of $(\seed^{\PT})^{\otimes n}$, i.e.\ $2$-positivity of $\cP_8^{\otimes n}$; a $2$-positive unital map is Schwarz by Choi's theorem~\cite{Choi74} (apply $2$-positivity to $\bigl(\begin{smallmatrix}X^\dagger X&X^\dagger\\X&I\end{smallmatrix}\bigr)\ge0$ and take the Schur complement). Positive unital maps have $\infty\to\infty$ norm one. With $t=1/1448$ and the channel $\cE(X)=(8\tr(X)I-X)/63$ (Choi state $(I-\Phi_8)/63$), $\cP_8=(1+t)\cE-t\,\id$, so $\norm{\cP_8^{\otimes n}}_\diamond\le(1+2t)^n$, and the maximally entangled input gives $\norm{(\seed^{\PT})^{\otimes n}}_1=(1+2t)^n$.
\end{proof}

Since $\cP_8$ is completely copositive, it is not a nontrivial tensor-stable positive map in the sense of M\"uller-Hermes, Reeb and Wolf~\cite{MRW16}, who showed that a tensor-stable positive map that is neither CP nor co-CP would yield NPT bound entanglement and a counterexample to the PPT-squared conjecture. Both of these consequences are now known to hold (Faisal~\cite{Faisal26}; OpenAI~\cite{OpenAI26}, Sec.~\ref{sec:smppt2}) without producing such a map, and whether the converse implication holds remains open.

\begin{lemma}[Tensoring with a bounded-Schmidt-number CP map]\label{lem:maptensor}
If $\Phi$ is $rs$-positive and $\Psi$ is CP with a Choi matrix of Schmidt number at most $s$, then $\Phi\otimes\Psi$ is $r$-positive.
\end{lemma}
\begin{proof}
This is Lemma~\ref{lem:SNtensor} read through the Choi correspondence.
\end{proof}

\begin{theorem}[The positive-key problem as a tensor-stability statement]\label{thm:OP}
Let $\cN_\tau$ be the PPT channel with normalised Choi state $\tau_0$, whose Choi matrix has Schmidt number at most three (Proposition~\ref{prop:SNtau}). Then
\begin{equation}\label{eq:OPSM}
\ED(\seed\otimes\tau_0)=0\iff(\cP_8\otimes\cN_\tau)^{\otimes n}\ \text{is $2$-positive for every }n\ge1 ,
\end{equation}
and the right side holds for $n=1$. If \eqref{eq:OPSM} holds for all $n$, then $\seed\otimes\tau_0$ is an NPT bound entangled state with distillable key at least $1-\hb(2-\sqrt2)>1/50$.
\end{theorem}
\begin{proof}
The Choi matrix of $(\cP_8\otimes\cN_\tau)^{\otimes n}$ is, up to a positive scalar and regrouping of tensor factors, $(\seed^{\PT}\otimes\tau_0)^{\otimes n}=((\seed\otimes\tau_0)^{\PT})^{\otimes n}$, and \eqref{eq:distcrit} gives the equivalence. For $n=1$ use Lemma~\ref{lem:maptensor} with $r=2$, $s=3$ and $7$-positivity of $\cP_8$ (Theorem~\ref{thm:omega1}). The key bound is $\KD(\tau_0)\ge k_0$.
\end{proof}

The statement \eqref{eq:OPSM} is an exact operator-cone inclusion, and it shows what any proof must handle: replacing $\cN_\tau$ by an entanglement-breaking channel makes the tensor step trivial (Lemma~\ref{lem:maptensor} with $s=1$ iterates) but removes the key resource, while replacing it by an arbitrary PPT channel is false, since the activator channel $T\circ\cA_8$ gives a map $\cP_8\otimes(T\circ\cA_8)$ that is not even $2$-positive (Lemma~\ref{lem:contraction}). What distinguishes $\cN_\tau$ is that its Choi state is one-copy undistillable together with $\seed$, by Schmidt number, and that it carries key only through its shields. This proves Proposition~\ref{prop:cand}.
\section{Continuity of two-way capacities and of key at certified points}\label{sec:smcont}

Continuity of a state measure and continuity of a channel capacity are different statements. For the unassisted capacities $Q$ and $P$, continuity in the diamond norm is due to Leung and Smith~\cite{LeungSmith09} (sharpened in~\cite{Shirokov17}); for distillable entanglement of states it is the recent theorem of Schmitt and Sutter~\cite{SchmittSutter26}. Neither transfers automatically to $\Qtw$ or $\Ptw$, because an adaptive protocol with $n$ uses tolerates only a per-use error $o(1/n)$, and a heralded Choi simulation succeeds only with probability $a^{-2n}$. This section proves continuity of $\Qtw$ at every zero point, of $\Ptw$ at every certified point, and local Lipschitz bounds elsewhere, by comparing complete adaptive protocols in the completely positive order.

\subsection{Completely positive comparison of adaptive protocols}

Write $\cM\le_{\CP}c\,\cN$ if $c\cN-\cM$ is completely positive, equivalently $J_\cM\le cJ_\cN$, and define the \emph{CP comparison cost} $D^{\CP}_{\max}(\cM\|\cN)=\log\inf\{c:J_\cM\le cJ_\cN\}$; for full-rank $J_\cN$ it equals $\log\lambda_{\max}(J_\cN^{-1/2}J_\cM J_\cN^{-1/2})$.

\begin{theorem}[Adaptive comparison converse]\label{thm:CPcompare}
Let $\cM\le_{\CP}c\,\cN$ with $c\ge1$, and consider any adaptive protocol with $n$ uses of $\cM$, two-way classical communication, an initial maximally entangled state $\Phi_k$ (possibly $k=1$) and otherwise local resources, with normalised complete output $\Omega$.
\begin{enumerate}
\item[(a)] If $\Qtw(\cN)=0$ then $\tr(\Phi_m\Omega)\le kc^n/m$ for every $m$; hence $\Qtw(\cM)\le\log c$, with exponentially vanishing fidelity at every rate above $\log c$.
\item[(b)] If $J_\cN\in\cZ$ then $\tr(\Pi_m\Omega)\le kc^n(1+\sqrt m)/(2m)$ for every privacy test with arbitrary shields; hence $\Ptw(\cM)\le2\log c$, and $o(n)$ initial ebits cannot unlock key from $n$ uses of a certified channel.
\end{enumerate}
Consequently $\Qtw(\cM)\le\inf\{D^{\CP}_{\max}(\cM\|\cN):\Qtw(\cN)=0\}$ and $\Ptw(\cM)\le2\inf\{D^{\CP}_{\max}(\cM\|\cN):J_\cN\in\cZ\}$. If the channel used at slot $j$ is dominated by $c_j$ times a comparison channel, $c^n$ is replaced by $\prod_jc_j$, and the bounds apply across any cut of a network.
\end{theorem}
\begin{proof}
Replace the initial $\Phi_k$ by the separable state $\zeta_k=\frac1k\sum_i\ketbra{ii}{ii}$, for which $\Phi_k\le k\zeta_k$, and replace every use of $\cM$ by $\cN$ while keeping the same local operations and public messages; let $\Omega_0$ be the normalised output. Complete positivity of $c\cN-\cM$ and of all intermediate operations (including memories and the stored transcript) gives, by induction on the uses, $\Omega\le kc^n\Omega_0$. (a) If $\Qtw(\cN)=0$, every finite unassisted output has Bell overlap at most $1/m$ (Corollary~\ref{cor:bell}, whose proof only used the impossibility of producing a distillable two-qubit state with fixed probability). (b) If $J_\cN\in\cZ$, Theorem~\ref{thm:adaptive} puts $\Omega_0$ in $\cZ$ and Proposition~\ref{prop:FE} applies. Rates follow with $k=1$, $m=2^{nR+o(n)}$ and success probability tending to one; the privacy-test formulation of key is equivalent to the operational one by~\cite{HHHO09}, and the coherent-lift inequality of~\cite[Appendix B]{Blakaj26} gives $\tfrac12\norm{\vartheta-\kappa_m\otimes\theta_E}_1\ge1-\sqrt{\tr(\Pi_m\Omega)}$ for the classical key $\vartheta$.
\end{proof}

\subsection{Continuity at zero points}

\begin{restate}{Theorem~\ref{thm:cont} (restated)}
Let $\cN,\cM\colon\cB(\C^a)\to\cB(\C^b)$ and $\epsilon=\norm{\cM-\cN}_\diamond$. If $\Qtw(\cN)=0$ then
\begin{equation}\label{eq:zerocont}
\Qtw(\cM)\le\min\Bigl\{\log\min(a,b),\ \log\Bigl(1+\frac{ab\epsilon}2\Bigr)\Bigr\},
\end{equation}
and every $n$-use protocol for $\cM$ without initial entanglement has Bell overlap at most $(1+ab\epsilon/2)^n/m$. If $J_\cN\in\cZ$ then $\Ptw(\cM)\le2\log(1+ab\epsilon/2)$. No rank condition is imposed; $\epsilon/2$ may be replaced by $\norm{J_\cM-J_\cN}_\infty$. For the reference channel $\cN_\ast$, $\norm{\cM-\cN_\ast}_\diamond\le\epsilon$ implies $\Qtw(\cM)\le\log(1+32\epsilon)$ and $\Ptw(\cM)\le2\log(1+32\epsilon)$.
\end{restate}
\begin{proof}
$\Delta=J_\cM-J_\cN$ is Hermitian and traceless, so $\norm\Delta_\infty\le\tfrac12\norm\Delta_1\le\epsilon/2$ and $J_\cM\le J_\cN+\tfrac\epsilon2I$. With $\cD(X)=\tr(X)I_b/b$ (Choi state $I/(ab)$) and $s=ab\epsilon/2$, put $\widetilde\cN=(\cN+s\cD)/(1+s)$; then $J_\cM\le(1+s)J_{\widetilde\cN}$, i.e.\ $\cM\le_{\CP}(1+s)\widetilde\cN$. One use of $\widetilde\cN$ is implemented by a public coin choosing between a use of $\cN$ and a local discard-and-prepare, so $\Qtw(\widetilde\cN)=0$ when $\Qtw(\cN)=0$ (no convexity of the zero set is assumed), and $J_{\widetilde\cN}\in\cZ$ when $J_\cN\in\cZ$, by convexity of $\cZ$ and separability of $I/(ab)$. Theorem~\ref{thm:CPcompare} gives the bounds; $\log\min(a,b)$ is the teleportation bound.
\end{proof}

A perturbation of a certified zero-capacity channel may create positive two-way capacity (Sec.~\ref{sec:smact} shows that even a PPT helper does), but it cannot create a jump in the rate. An earlier claimed Choi-based transfer of zero-boundary continuity~\cite[Prop.~8.28]{Kretschmann07} relied on a quantitative comparison $Q_k(\cN)/a^2\le D_k(J_\cN)$ whose channel-continuity consequence was withdrawn in~\cite{HN09}; Theorem~\ref{thm:cont} does not use it.

\subsection{Interior points, erasure helpers and obstructions}

\begin{lemma}[Net yield with borrowed ebits]\label{lem:borrow}
If a sequence of protocols uses $n$ calls to $\cN$, starts with $nc+o(n)$ ebits and outputs $nd-o(n)$ ebits with vanishing error, then $d\le\Qtw(\cN)+c$.
\end{lemma}
\begin{proof}
If $q=\Qtw(\cN)>0$, fix $r<q$; an additional $nc/r+o(n)$ calls prepare the initial ebits, giving an unassisted rate $d/(1+c/r)\le q$, and let $r\uparrow q$. If $q=0$, Theorem~\ref{thm:CPcompare}(a) with $c=1$, $\log k=nc+o(n)$ and $\log m=nd-o(n)$ forces the fidelity to zero when $d>c$.
\end{proof}

\begin{proposition}[Mixtures, full-rank Lipschitz bound, erasure additivity]\label{prop:interior}
Let $\ell=\log\min(a,b)$.
\begin{enumerate}
\item[(a)] $\Qtw((1-p)\cN+p\cR)\le(1-p)\Qtw(\cN)+p\ell$ for all channels $\cN,\cR$ and $0\le p\le1$.
\item[(b)] If $J_\cN\ge\lambda I$ with $\lambda>0$ and $t=\norm{J_\cM-J_\cN}_\infty\le\lambda$, then $\abs{\Qtw(\cM)-\Qtw(\cN)}\le\tfrac t\lambda\bigl(\ell-\Qtw(\cN)\bigr)\le\tfrac\ell{2\lambda}\norm{\cM-\cN}_\diamond$.
\item[(c)] For the $d$-dimensional erasure channel $\cE_{\lambda,d}$ with transmission probability $\lambda$ and every channel $\cN$,
\begin{equation}\label{eq:erasureadd}
\Qtw(\cN\otimes\cE_{\lambda,d})=\Qtw(\cN)+\lambda\log d ;
\end{equation}
in particular $\Qtw(\cM_p\otimes\cE_{1/2,4})=\Qtw(\cM_p)+1$ for the family of Sec.~\ref{sec:smprivate}, so an erasure helper never superactivates $\Qtw$, in contrast with the unassisted superadditivity of Theorem~\ref{thm:erasure}.
\end{enumerate}
\end{proposition}
\begin{proof}
(a) Simulate $n$ calls to the mixture by sampling the branches; a typical sequence needs $(1-p)n+o(n)$ uses of $\cN$ and $pn+o(n)$ uses of $\cR$, each of the latter implementable by teleporting the smaller system with $\ell$ ebits; an $n^{2/3}$ reserve makes the abort probability vanish, and Lemma~\ref{lem:borrow} applies. (b) With $u=t/\lambda$ the Choi inequalities $J_\cM-(1-u)J_\cN\ge0$ and $(1+u)J_\cN-J_\cM\ge0$ give exact decompositions $\cM=(1-u)\cN+u\cR$ and $\cN=\frac1{1+u}\cM+\frac u{1+u}\cS$ into channels; apply (a) both ways, and use $t\le\tfrac12\norm{J_\cM-J_\cN}_1\le\tfrac12\norm{\cM-\cN}_\diamond$. (c) The flagged Choi state $\omega_{\lambda,d}=\lambda\Phi_d+(1-\lambda)\tfrac Id\otimes\ketbra ee$ simulates $\cE_{\lambda,d}$ by teleportation; $n$ copies are prepared from $n\lambda\log d+o(n)$ ebits (sample the flags and allocate a $\Phi_d$ to each transmitted branch, with an $n^{2/3}$ reserve), up to vanishing trace distance, which perturbs the output of any adaptive protocol by a vanishing amount. Lemma~\ref{lem:borrow} gives $\le$; using the two factors separately gives $\ge$.
\end{proof}

The argument in (a)--(b) is the interior-point simulation of~\cite[Sec.~VI]{LeungSmith09}; together with Theorem~\ref{thm:cont} it settles continuity of $\Qtw$ at all zero points and all full-rank points. General rank-deficient points of positive capacity remain outside the proved scope, and two natural shortcuts fail.

\begin{proposition}[Two obstructions]\label{prop:obstructions}
\textup{(a)} There is no identity $\Qtw(\cN)=\ED(J_\cN)$: with $a=4$ and $b=5$, the erasure channel of transmission $1/4$ has $\ED(J)=\Qtw=1/2$, while the channel $\cS(X)=VPXPV^\dagger+\tr((I-P)X)\ketbra ee$ ($P$ a rank-two input projector, $V$ an isometry into $\ket e^\perp$) has $\ED(J_\cS)=1/2$ and $Q(\cS)=\Qtw(\cS)=1$. For teleportation-covariant channels the identity holds, and then~\cite[Theorem 1.2]{SchmittSutter26} gives $\abs{\Qtw(\cN)-\Qtw(\cM)}\le4\sqrt\delta\log\min(a,b)+4\hb(\sqrt\delta)$ for $\delta=\tfrac12\norm{\cN-\cM}_\diamond<1/16$; for Werner channels $\tfrac12\norm{W_d(f)-W_d(g)}_1=\abs{f-g}/2$ makes this explicit. \textup{(b)} Amortised distillable entanglement does not vanish at zero capacity: with $E^{\mathrm{am}}_D(\cN)=\sup_\omega[\ED(A'\colon BB')_{(\id\otimes\cN)(\omega)}-\ED(A'A\colon B')_\omega]$ over arbitrary finite shared inputs,
\begin{equation}
\Qtw(\cN_\ast)=0,\qquad E^{\mathrm{am}}_D(\cN_\ast)\ge\frac{241}{1019392}\Bigl(\frac5{18}\Bigr)^{120}\frac3{10}>0 ,
\end{equation}
so a continuity argument that telescopes $\ED$ over channel uses with arbitrary shared states cannot work.
\end{proposition}
\begin{proof}
(a) The flagged Choi state of $\cS$ has a maximally entangled qubit branch of probability $1/2$ and a separable branch, giving $\ED(J_\cS)=1/2$ (distil the flagged branch; the entanglement of formation is at most $1/2$), while $Q(\cS)\ge1$ on the good subspace and $\Qtw(\cS)\le1$ by measuring the subspace and teleporting one qubit. The covariant case is Theorem~\ref{thm:choi} with the exact Choi simulation and resource recovery, under which the state theorem transfers. (b) Take $\omega=\Phi_8^{RA}\otimes\eta_8^{A_0B_0}$: across $RAA_0\colon B_0$ the input has $\ED=0$ (the first factor is local, the second PPT), and the output $\seed^{RB}\otimes\eta_8^{A_0B_0}$ has the distillable rate \eqref{eq:rate} across $RA_0\colon BB_0$.
\end{proof}

\subsection{Continuity of privacy at zero-key certified states}

Let $E_{\mathrm{cert}}(\rho)=\inf_{\sigma\in\cZ}D(\rho\|\sigma)$ and $d=\min\{\dim A,\dim B\}$.

\begin{lemma}[Continuity of $E_{\mathrm{cert}}$]\label{lem:Ecertcont}
For states $\rho,\sigma$ with $\delta=\tfrac12\norm{\rho-\sigma}_1$, $\abs{E_{\mathrm{cert}}(\rho)-E_{\mathrm{cert}}(\sigma)}\le\delta\log d+(1+\delta)\hb\bigl(\tfrac\delta{1+\delta}\bigr)$.
\end{lemma}
\begin{proof}
We use the Alicki--Fannes method \cite{AlickiFannes2004}
in the form developed by Winter for relative entropy
distances \cite[Lemma~7]{Winter2016}.
$E_{\mathrm{cert}}$ is convex (it follows from the joint convexity of the relative entropy $D$ and convexity of the set $\cZ$) and $0\le E_{\mathrm{cert}}\le\log d$ (compare a pure state with its separable Schmidt dephasing, then use convexity). From $\sum_ip_iD(\rho_i\|\tau)-D(\sum_ip_i\rho_i\|\tau)=S(\sum_ip_i\rho_i)-\sum_ip_iS(\rho_i)\le H(p)$ we get $E_{\mathrm{cert}}(\sum_ip_i\rho_i)\ge\sum_ip_iE_{\mathrm{cert}}(\rho_i)-H(p)$. With $\gamma_\pm=(\rho-\sigma)_\pm/\delta$, the state $\omega=(\rho+\delta\gamma_-)/(1+\delta)=(\sigma+\delta\gamma_+)/(1+\delta)$ satisfies the lower mixture bound in the first form and convexity in the second, giving $E_{\mathrm{cert}}(\rho)-E_{\mathrm{cert}}(\sigma)\le\delta[E_{\mathrm{cert}}(\gamma_+)-E_{\mathrm{cert}}(\gamma_-)]+(1+\delta)\hb(\tfrac\delta{1+\delta})$; use the range bound and symmetry.
\end{proof}

\begin{theorem}[Private continuity at the certified zero set]\label{thm:privcont}
If $\sigma\in\cZ$ and $\delta=\tfrac12\norm{\rho-\sigma}_1$, then
\begin{equation}\label{eq:privcont}
\KD(\rho)\le2\delta\log d+2(1+\delta)\hb\Bigl(\frac\delta{1+\delta}\Bigr),
\end{equation}
for every rank of $\sigma$ and all $0\le\delta\le1$; so $\KD$ is continuous at every certified state. If moreover $\sigma$ has full rank with $\mu=\lambda_{\min}(\sigma)$, then $\KD(\rho)\le2\log(1+\delta/\mu)$ and $\ED(\rho)\le\log(1+\delta/\mu)$, the latter needing only $\ED(\sigma)=0$.
\end{theorem}
\begin{proof}
Proposition~\ref{prop:FE} provides the bound $\KD\le2E_{\mathrm{cert}}$, and Lemma~\ref{lem:Ecertcont} with $E_{\mathrm{cert}}(\sigma)=0$ gives \eqref{eq:privcont}. For full rank, $\rho\le(1+\delta/\mu)\sigma$; tensor and apply Theorem~\ref{thm:CPcompare} at the state level (the CP comparison of LOCC protocols on $\rho^{\otimes n}$ and $\sigma^{\otimes n}$ is identical), with the Bell ceiling of Corollary~\ref{cor:bell} for $\ED$.
\end{proof}
As a remark, let us notice that replacing $\sigma\in\cZ$ by the bare condition $\ED(\sigma)=0$ would make \eqref{eq:privcont} false, since PPT states can have positive key~\cite{HHHO05}.

\subsection{Uniform finite-block approximation}

For a finite LOCC protocol $\Lambda$ on $n$ copies let $r_{n,\Lambda}(\rho)=\frac1n\max\{0,I_c(A'\rangle B')_{\Lambda(\rho^{\otimes n})}\}$ and $f_n(\rho)=\sup_\Lambda r_{n,\Lambda}(\rho)$; hashing~\cite{DW05} gives $f_n\le\ED$, and a sufficiently accurate finite protocol gives $\ED=\sup_nf_n$.

\begin{theorem}[Uniform finite-block approximation]\label{thm:uniform}
For fixed local dimensions and every $\eta>0$ there is a finite $N$ with $0\le\ED(\rho)-f_N(\rho)\le\eta$ for every state $\rho$, and $f_n\to\ED$ uniformly. For fixed channel dimensions, $\sup_\cN[Q(\cN)-\frac1nQ^{(1)}(\cN^{\otimes n})]\to0$. Consequently a sequence of fixed-dimensional states undistillable through an increasing number of copies has $\ED\to0$, and a sequence of channels with $Q^{(1)}(\cN_j^{\otimes n})=0$ for all $n\le N_j\to\infty$ has $Q(\cN_j)\to0$.
\end{theorem}
\begin{proof}
By~\cite{SchmittSutter26}, $\ED$ is continuous on the compact state space; for each $\rho$ choose a finite protocol with $r_{n_\rho,\Lambda_\rho}(\rho)>\ED(\rho)-\eta/3$, which exceeds $\ED-\eta$ on a neighbourhood by continuity of both sides; extract a finite subcover and let $N$ be a common multiple of the block lengths; repeat protocols and pad remainders using $\ED\le\log d$. For channels use~\cite{LeungSmith09}. For the last claims, a finite-block output with positive coherent information violates the reduction inequality and is one-copy distillable~\cite{HH99}.
\end{proof}

This strengthens the compactness argument of~\cite{TWMAH26} to the whole state space, and explains why the finite-use obstructions of Sec.~\ref{sec:smprivate} cannot by themselves yield a positive quantum rate bounded away from zero, compatibly with~\cite{CEMOPS15}. It gives no finite test separating zero from arbitrarily small positive capacity.
\section{Extendibility}\label{sec:smext}

Extendibility is the natural finite-copy counterpart of the antidegradability used in Sec.~\ref{sec:smwerner}. We give a self-contained proof, with an explicit extension, of the Werner threshold of Johnson and Viola, compute exact distances to the extendible sets, and determine the distributed $(p,q)$-extendibility regions of isotropic states, two-qubit Werner states and depolarising channels exactly.

\subsection{Ordinary \texorpdfstring{$k$}{k}-extendibility of Werner states}

A state $\rho_{AB}$ is $k$-extendible if there is a state $\Omega_{AB_1\cdots B_k}$, invariant under permutations of the $B_i$, with every $AB_i$ marginal equal to $\rho$.

\begin{theorem}[Werner threshold~\cite{JV13}, with an explicit extension]\label{thm:JV}
For $d\ge2$ and $k\ge1$, $W_d(f)$ is $k$-extendible if and only if $f\ge-\min\{1,(d-1)/k\}$. Writing $r=\min\{k,d-1\}$, an explicit extension at the threshold is $\Omega_{\min}=P_{\min}/\tr P_{\min}$, where
\begin{equation}\label{eq:Pmin}
H_{d,k}=\sum_{i=1}^kF_{AB_i},\qquad P_{\min}=\prod_{j=-r+1}^{k}\frac{jI-H_{d,k}}{j+r}
\end{equation}
is the spectral projector of $H_{d,k}$ onto its least eigenvalue $-r$; for $-r/k\le f\le1$, $\Omega_f=\theta\,\Omega_{\min}+(1-\theta)P_{\mathrm{Sym}^{k+1}}/\tr P_{\mathrm{Sym}^{k+1}}$ with $\theta=(1-f)/(1+r/k)$ is a symmetric extension of $W_d(f)$.
\end{theorem}
\begin{proof}
Order the factors as $B_1,\dots,B_k,A$. Then $H_{d,k}$ is the Jucys--Murphy element $J_{k+1}=\sum_{i\le k}(i,k{+}1)$ of $S_{k+1}$ in the tensor representation. By Schur--Weyl duality the representation decomposes into Young shapes with at most $d$ rows, and in the Young basis $J_{k+1}$ acts diagonally with eigenvalue the content (column minus row) of the box containing $k+1$; this follows by induction from $J_{j+1}=s_jJ_js_j+s_j$ and the $2\times2$ form $s_j=\bigl(\begin{smallmatrix}1/t&\sqrt{1-1/t^2}\\\sqrt{1-1/t^2}&-1/t\end{smallmatrix}\bigr)$ of an adjacent transposition on a pair of standard tableaux with content difference $t$. Contents in shapes with at most $d$ rows are at least $1-d$, and at least $-k$ since $\abs{J_{k+1}}\le k$; the hook shape $(k+1-r,1^r)$ with $k+1$ in the bottom box of its first column attains $-r$. Hence $\lambda_{\min}(H_{d,k})=-r$, all eigenvalues are integers in $[-r,k]$, and \eqref{eq:Pmin} is the spectral projector. If $\Omega$ is any $k$-extension of $W_d(f)$ then $kf=\tr(H_{d,k}\Omega)\ge-r$, which proves necessity. For sufficiency, $H_{d,k}$ commutes with $U^{\otimes(k+1)}$ and with permutations of the $B_i$, so every $AB_i$ marginal of $\Omega_{\min}$ is the same Werner state, with swap expectation $-r/k$; the symmetric projector extends $W_d(1)$; mix.
\end{proof}

For $f<0$ the largest extension order is $k_{\max}=\lfloor(d-1)/(-f)\rfloor$; the reference state $\seed=W_8(-1/181)$ is $1267$-extendible but not $1268$-extendible, and $\Omega_{\min}$ with $r=7$ and $k=1267$ has exactly $\seed$ as its marginal. Along the certified interval $f\in[-1/181,0)$ the index diverges as $f\uparrow0$; every member is $2$-extendible, so no member has one-way distillable key or entanglement~\cite{ML09}, and only two-way protocols are relevant to their (zero) key.

\begin{proposition}[Exact distances to the $k$-extendible set]\label{prop:extdist}
Let $a=(1-f)/2$ be the antisymmetric weight of $W_d(f)$ and $b_k=\min\{1,\tfrac12(1+\tfrac{d-1}k)\}$. Over the $k$-extendible states $\mathrm{EXT}_k$, all three distances vanish when $a\le b_k$, and for $a>b_k$
\begin{align}
\inf_{\sigma\in\mathrm{EXT}_k}D(W_d(f)\|\sigma)&=a\log\frac a{b_k}+(1-a)\log\frac{1-a}{1-b_k},\\
\inf_{\sigma\in\mathrm{EXT}_k}D_{\max}(W_d(f)\|\sigma)&=\log\frac a{b_k},\qquad
\inf_{\sigma\in\mathrm{EXT}_k}\tfrac12\norm{W_d(f)-\sigma}_1=a-b_k .
\end{align}
\end{proposition}
\begin{proof}
The Werner twirl maps $k$-extensions to $k$-extensions (apply the sampled unitary to every register) and fixes $W_d(f)$, so by data processing the references may be taken Werner. The two spectral sectors are orthogonal and normalised within themselves, so each optimisation is binary classical in the antisymmetric weight $b\le b_k$ (Theorem~\ref{thm:JV}), and all three functionals are monotone in $b$ on $[0,a]$.
\end{proof}

This recovers the Werner specialisation of~\cite[Proposition 1]{KDWW21}. Fixed-$k$ regularisation is not a rate bound: $\sigma=\tfrac1k\rho+\tfrac{k-1}k\rho_A\otimes\rho_B$ is $k$-extendible with $\rho\le k\sigma$, so $\frac1nE_{R,k}(\rho^{\otimes n})\to0$ for every state; the finite-$n$ inequalities of~\cite{KDWW21} retain the dimension dependence.

\subsection{Distributed \texorpdfstring{$(p,q)$}{(p,q)}-extendibility}\label{sec:pq}

Following Ahmed and Smith~\cite{AhmedSmith26}, with $N=p+q$, $p\ge q\ge1$ and $\lambda=q/N$, a state $\rho_{AB}$ is $(p,q)$-extendible if there is a finite-dimensional state $\Omega_{AC_1\cdots C_N}$ such that for every $q$-subset $S$ a channel $\cR_S\colon C_S\to B$ satisfies $(\id_A\otimes\cR_S)(\Omega_{AC_S})=\rho_{AB}$; it is symmetrically extendible if $\Omega$ can be taken permutation invariant with identical shares. Castro-Landolt, Ahmed and Smith~\cite[Theorem~3]{CAS26} proved the converse bound
\begin{equation}\label{eq:CAS}
\tr(\Phi_d\rho)\le\lambda+\frac{1-\lambda}d=\frac{1+(d-1)\lambda}d\qquad\text{for every $(p,q)$-extendible $\rho$ on $\C^d\otimes\C^d$},
\end{equation}
through the approximate Lov\'asz theta function of the Kneser graph. We show that this bound is attained exactly by a finite extension.

\begin{theorem}[Exact isotropic region]\label{thm:iso}
Let $\tau_F=F\Phi_d+\frac{1-F}{d^2-1}(I-\Phi_d)$. Then $\tau_F$ is symmetrically $(p,q)$-extendible if and only if $F\le[1+(d-1)q/(p+q)]/d$, and the endpoint is attained by an extension with shares of dimension at most $d^5$.
\end{theorem}
\begin{proof}
Necessity is \eqref{eq:CAS}. For sufficiency give each share a $d$-level register, let $\ket{W^{(j)}_N}=N^{-1/2}\sum_{i=1}^N\ket{0\cdots0\,j_i\,0\cdots0}$ for $1\le j\le d-1$, $L=1+(d-1)\lambda$, and
\begin{equation}\label{eq:Wcode}
\ket\Psi_{AC_1\cdots C_N}=\frac1{\sqrt L}\Bigl[\ket0_A\ket0^{\otimes N}+\sqrt\lambda\sum_{j=1}^{d-1}\ket j_A\ket{W^{(j)}_N}\Bigr].
\end{equation}
For a $q$-subset $S$, decode the orthonormal vectors $\ket0^{\otimes q},\ket{W^{(1)}_q},\dots,\ket{W^{(d-1)}_q}$ of $C_S$ to $\ket0,\dots,\ket{d-1}$ by a partial isometry $D_S$ and send everything else to $\ket0$: $\cR_S(X)=D_SXD_S^\dagger+\tr[(I-D_S^\dagger D_S)X]\ketbra00$. The identity $\ket{W^{(j)}_N}=\sqrt\lambda\ket{W^{(j)}_q}_S\ket0_{S^c}+\sqrt{1-\lambda}\ket0_S\ket{W^{(j)}_{N-q}}_{S^c}$ gives the same decoded state for every $S$,
\begin{equation}
\omega_{AB}=\frac1L\Bigl[\ketbra vv+\lambda(1-\lambda)\sum_{j=1}^{d-1}\ketbra{j0}{j0}\Bigr],\qquad \ket v=\ket{00}+\lambda\sum_{j=1}^{d-1}\ket{jj},\qquad \tr(\Phi_d\omega)=\frac Ld .
\end{equation}
Apply the isotropic $U\otimes\bar U$ twirl: Alice rotates her register by $U$, a classical copy of the label is appended to every share, and every decoder applies $\bar U$ after $\cR_S$. The Haar average lies in the convex hull of the compact orbit, so by Carath\'eodory at most $d^4$ labels give the exact twirl (Lemma~\ref{lem:twirl} gives an explicit ensemble), and the shares stay finite. The output is $\tau_{L/d}$ with a permutation-invariant extension. Since $\tau_0$ is the twirl of a product state, flag mixtures give every $F\le L/d$.
\end{proof}

\begin{lemma}[Explicit finite twirl]\label{lem:twirl}
Let $G_d$ be the monomial unitaries $DP$ with $P$ a permutation matrix and $D$ diagonal with cube-root-of-unity entries, $g=\abs{G_d}=3^dd!$, and $H_d$ the discrete Fourier matrix. The ensemble $\{U\in G_d$ with weight $1/[(d+1)g]\}\cup\{U_1H_dU_2$ with weight $d/[(d+1)g^2]\}$ implements the isotropic twirl exactly under $U\otimes\bar U$, and the Werner twirl under $U\otimes U$.
\end{lemma}
\begin{proof}
Averaging over cube roots of unity kills every matrix unit $\ketbra{ij}{kl}$ except those with $i=j,k=l$ or $i=k,j=l$, and permutation averaging then leaves $\mathrm{span}\{I,\Phi_d,D_0\}$ with $D_0=\sum_i\ketbra{ii}{ii}$. Flatness of $H_d$ gives $T_{G_d}[(H_d\otimes\bar H_d)D_0(H_d\otimes\bar H_d)^\dagger]=(I+d\Phi_d-D_0)/d$, so $\tfrac1{d+1}T_{G_d}+\tfrac d{d+1}T_{G_d}\circ\mathrm{Ad}_{H_d\otimes\bar H_d}\circ T_{G_d}$ maps into $\mathrm{span}\{I,\Phi_d\}$ while preserving trace and $\Phi_d$-overlap, which determine the isotropic twirl. Partial transposition of the second factor gives the Werner statement.
\end{proof}

\begin{corollary}[Depolarising channels and two-qubit Werner states]\label{cor:depol}
\textup{(a)} The depolarising channel $\cD_s(X)=sX+(1-s)\tr(X)I/d$, $-1/(d^2-1)\le s\le1$, is $(p,q)$-extendible (its Choi state is) if and only if $s\le[1+dq/(p+q)]/(d+1)$; the endpoint extension is the Choi state of an explicit broadcast channel to $N$ shares from which every $q$-subset recovers $\cD_s$. \textup{(b)} The two-qubit Werner state $W_2(f)$ is $(p,q)$-extendible if and only if $f\ge-q/(p+q)$. \textup{(c)} $\max\{\tr(\Phi_d\rho):\rho\ (p,q)\text{-extendible}\}=[1+(d-1)q/(p+q)]/d$, attained with $\rho_A=I/d$.
\end{corollary}
\begin{proof}
(a) The Choi state of $\cD_s$ is isotropic with $F=s+(1-s)/d^2$; the extension \eqref{eq:Wcode} has Alice marginal $I/d$ after twirling, hence is a Choi state. (b) A fixed Bob unitary maps $W_2(f)$ to the isotropic state with $F=(1-f)/2$. (c) is \eqref{eq:CAS} with Theorem~\ref{thm:iso}.
\end{proof}

This proves Theorem~\ref{thm:pq}. For Werner states in dimension $d\ge3$ the swap expectation is not controlled by \eqref{eq:CAS}, and we have only the following.

\begin{proposition}[Werner states, $d\ge3$]\label{prop:wernerpq}
\textup{(i)} An ordinary $k=p-q+2$ extension yields a symmetric $(p,q)$-extension: place $B_1,\dots,B_{p-q+1}$ in separate shares and encode $B_k$ into the remaining $2q-1$ shares with a $(q,2q-1)$ quantum threshold code~\cite{CGL99}; any $q$-subset either contains a plain share or lies inside the code. \textup{(ii)} Embedding $W_2(-\lambda)$ in $\C^d\otimes\C^d$ and twirling gives a symmetric $(p,q)$-extension of $W_d(-\lambda)$. Hence
\begin{equation}\label{eq:wernersuff}
f\ge-\min\Bigl\{1,\max\Bigl\{\frac{d-1}{p-q+2},\frac q{p+q}\Bigr\}\Bigr\}\ \Longrightarrow\ W_d(f)\ \text{is symmetrically $(p,q)$-extendible},
\end{equation}
while $(p,q)$-extendibility implies $\lfloor N/q\rfloor$-extendibility (disjoint subsets), hence $f\ge-\min\{1,(d-1)/\lfloor N/q\rfloor\}$.
\end{proposition}

For the reference state $\seed$, \eqref{eq:wernersuff} gives $(p,q)$-extendibility whenever $p\le180q$ or $p\le q+1265$, and the disjoint-subset bound excludes it when $\lfloor N/q\rfloor\ge1268$. The region in between is open (Problem~\ref{prob:pq}). Two natural routes do not close it. First, substituting the fraction $N/q$ into the ordinary threshold, $f\ge-(d-1)q/N$, is not justified by any argument we know; it coincides with \eqref{eq:wernersuff} for $d=2$ and with the disjoint-subset bound when $q\mid N$, but is unproved otherwise. Second, extensions with $d$-dimensional shares and global $U^{\otimes(N+1)}$ invariance, decoded by $U\otimes U$-covariant maps on two shares, cannot do better than the ordinary value $-(d-1)/N$: an exact Schur--Weyl reduction of the decoded swap expectation over all such covariant decoders (supplied with the source) gives the minimum $-(d-1)/N$ for all tested $(d,N)$, even for $d=2$, where the true threshold $-q/N$ is attained only with classical labels or larger shares. Labels or larger share spaces are therefore essential in any construction improving on \eqref{eq:wernersuff}.
\section{The kernel recursion \texorpdfstring{$m_n\ge m_{n-1}^2/9$}{m\_n >= m\_(n-1)\^2/9}}\label{sec:smkernel}

Let $P_1(Z)=Z-\tfrac{\tr Z}dI_d$ on $\cB(\C^d)$ and $P_n=P_1^{\otimes n}$; these are Hilbert--Schmidt orthogonal projections, and under vectorisation $P_n$ corresponds to $(I-\Phi_d)^{\otimes n}$, so $m_n(d)=\min\{\norm{P_nZ}_2^2/\norm Z_2^2:\rank Z\le2\}$ and $m_1(d)=1-2/d$. Write $c_n=\sqrt{m_n(d)}$, so that $\norm{P_nZ}_2\ge c_n\norm Z_2$ for all $Z$ of rank at most two.

\begin{proposition}\label{prop:recursion}
For $d\ge3$ and $n\ge2$, $c_n\ge c_{n-1}^2/3$; hence $m_n\ge m_{n-1}^2/9$.
\end{proposition}
\begin{proof}
Let $Z\in\cB(\C^d)\otimes\cB(\C^{d^{n-1}})$ have rank at most two and write $Z=\sum_{i,j}\ketbra ij\otimes Z_{ij}$ with blocks $Z_{ij}$ of rank at most two. Put $c=c_{n-1}$, $m_1=1-2/d$, $Z=D+O$ with $D$ the block-diagonal part, $e=\norm O_2$, and let $\epsilon_d,\epsilon_o$ be the Hilbert--Schmidt norms of the block-diagonal and off-diagonal parts of $P_nZ$. Since $P_n=P_1\otimes P_{n-1}$ and $P_1(\ketbra ij)=\ketbra ij$ for $i\ne j$, the off-diagonal blocks of $P_nZ$ are $P_{n-1}Z_{ij}$, so by induction
\begin{equation}\label{eq:off}
\epsilon_o\ge ce .
\end{equation}
Let $D'$ be a best rank-two approximation of $D$; it can be chosen block diagonal with at most two nonzero blocks (keep the two largest singular values of $D$, whose singular values are the union of those of its blocks). By Eckart--Young, with $Z$ as a rank-two competitor, $\norm{D-D'}_2\le\norm{D-Z}_2=e$, and by orthogonality of the diagonal and off-diagonal parts, $\norm{Z-D'}_2\le\sqrt2e$. Let $B_i=P_{n-1}(D'_i)$ and $\bar B=\tfrac1d\sum_iB_i$; the diagonal blocks of $P_nD'$ are $B_i-\bar B$, and since at most two $B_i$ are nonzero, Cauchy--Schwarz gives
\begin{equation}
\norm{P_nD'}_2^2=\sum_i\norm{B_i-\bar B}_2^2=\sum_i\norm{B_i}_2^2-\frac1d\Bigl\|\sum_iB_i\Bigr\|_2^2\ge\Bigl(1-\frac2d\Bigr)\sum_i\norm{B_i}_2^2\ge m_1c^2\norm{D'}_2^2 .
\end{equation}
The diagonal part of $P_nZ$ is $P_nD$, so $\norm{P_nD'}_2\le\epsilon_d+\norm{P_n(D-D')}_2\le\epsilon_d+e$ by contractivity. Hence
\begin{equation}
\norm Z_2\le\norm{D'}_2+\sqrt2e\le\frac{\epsilon_d+e}{c\sqrt{m_1}}+\sqrt2e\le\frac{\epsilon_d}{c\sqrt{m_1}}+\Bigl(\frac1{c\sqrt{m_1}}+\sqrt2\Bigr)\frac{\epsilon_o}c,
\end{equation}
and by Cauchy--Schwarz $\norm Z_2^2\le K\,(\epsilon_d^2+\epsilon_o^2)=K\norm{P_nZ}_2^2$ with $K=\bigl[c^2/m_1+(1/\sqrt{m_1}+\sqrt2c)^2\bigr]/c^4$. Since $c^2\le m_1$ and $m_1\in[1/3,1)$,
\begin{equation}
c^4K\le1+\frac1{m_1}+2\sqrt2+2m_1\le1+3+2\sqrt2+\tfrac23<9 ,
\end{equation}
so $\norm{P_nZ}_2\ge(c^2/3)\norm Z_2$.
\end{proof}

For $d=4$ the recursion gives $\underline m_3=(3/8)^2/9=1/64$, against the conjectured value $9/32$; the loss comes from the Eckart--Young step, which discards the structure of the off-diagonal blocks. 
\section{The certificate for \texorpdfstring{$\seed$}{rho*} and a ball centred at \texorpdfstring{$\seed$}{rho*}}\label{sec:smcert}

The certificate for $\seed$ is the one found by Faisal~\cite{Faisal26} and extended to private states by Blakaj et al.~\cite{Blakaj26}; we record it in the form of Definition~\ref{def:cert}, together with a finite proof of its three conditions that can be replayed in exact arithmetic.

\paragraph{Data.} $A_0=B_0=A=B=\C^8$, $\chi=u_8$, and
\begin{equation}
L(X)=5\tr(X)I-3X^T,\quad M(X)=18\tr(X)I+37X,\quad \cC(\ketbra{u_8}{u_8})=851I-111F_8=53576\,\seed,
\end{equation}
with Choi matrices $J_L=5I-3F_8\ge0$ and $J_M=18I+37\ketbra{u_8}{u_8}\ge0$. On four tensor factors in the order (input, input, output, output), with basis tuples $r=(i,j,k,l)$ and $c=(a,b,e,f)$,
\begin{equation}
J_{r,c}=(5\delta_{ia}\delta_{ke}-3\delta_{ie}\delta_{ka})(18\delta_{jb}\delta_{lf}+37\delta_{jl}\delta_{bf}),\qquad
40\,Q_{r,c}=\sum_{\pi\in S_4}m_\pi\prod_{s=1}^4\delta_{r'_s,c'_{\pi(s)}},
\end{equation}
with $r'=(i,b,k,l)$ and $c'=(a,j,e,f)$, where the permutations are ordered lexicographically and the integer coefficients are
\begin{equation}
\begin{aligned}
(m_\pi)=(&88,77,16,24,24,16,380,40,-288,128,-525,760,\\&-288,-525,884,-876,612,-756,128,760,-876,2060,-756,-172).
\end{aligned}
\end{equation}
$J$ is the Choi matrix of $\cC=L\otimes M$ and $Q$ that of $\cS$; $(40Q^{\PT_{12}})_{r,c}=(40Q)_{(a,b,k,l),(i,j,e,f)}$. The conditions \eqref{eq:CJ} are $J\pm Q\ge0$, $Q^{\PT_{12}}\ge0$ and $(J-Q)(u_8\otimes I)=0$.

\paragraph{Block reduction.} Assign to a tuple $(i,j,k,l)$ the weight $e_j-e_i-e_k-e_l\in\Z^8$ for $J\pm Q$, and $e_i-e_j-e_k-e_l$ for $Q^{\PT_{12}}$. The delta formulas vanish between different weights, and relabelling the eight symbols leaves them unchanged, so weights of the same pattern give permutation-equivalent blocks. Five block sizes occur: $1,3,6$ (multiplicities $56,336,280$, when the positive index differs from the three negative ones with multiplicities $3$, $2{+}1$, $1{+}1{+}1$), $22$ (multiplicity $8$, weight $-2e_a$) and $42$ (multiplicity $28$, weight $-e_a-e_b$); $56+3\cdot336+6\cdot280+22\cdot8+42\cdot28=4096$.

\paragraph{Characteristic polynomials.} For a representative block $B$ of each size, $\det(tI+B)$ factors as in Table~\ref{tab:cert}, with the polynomials
{\small\begin{align*}
a&=t+2797,\quad b=t+1075,\quad c=t^2+9128t+12384199,\quad f_0=t+83,\quad g=t+10445,\\
d_0&=t^3+41427t^2+305491160t+370211761600,\qquad e_0=t^3+107677t^2+577701512t+261844094240,\\
h&=t^2+5272t+96679,\quad i_0=t^2+23213t+9468440,\quad j_0=t^2+107683t+436037032,\\
k_0&=t+3,\quad l_0=t+27,\quad m_0=t+125,\quad n_0=t+245,\\
o&=t^3+27691t^2+17068840t+210068000,\qquad p_0=t^3+24405t^2+77356616t+4084910160 .
\end{align*}}
\begin{table}[H]\centering
\begin{tabular}{cccc}\toprule
block size & $40(J+Q)$ & $40(J-Q)$ & $40Q^{\PT_{12}}$\\\midrule
1 & $a$ & $f_0$ & $n_0$\\
3 & $ac$ & $f_0h$ & $k_0m_0n_0$\\
6 & $bac^2$ & $f_0gh^2$ & $k_0^2l_0m_0^2n_0$\\
22 & $a^7c^6d_0$ & $tf_0^7h^6i_0$ & $k_0^6m_0^6n_0^7o$\\
42 & $b^5a^7c^{12}d_0e_0$ & $t^2f_0^7g^5h^{12}i_0j_0$ & $k_0^{12}l_0^5m_0^{12}n_0^7op_0$\\\bottomrule
\end{tabular}
\caption{Characteristic polynomials $\det(tI+B)$ of the representative blocks.}\label{tab:cert}
\end{table}
Every factor other than the explicit powers of $t$ has positive coefficients, so no block has a negative eigenvalue, and the only zero eigenvalues are the $8+2\cdot28=64$ zeros of $J-Q$; the ranks are $4096$, $4032$ and $4096$. The kernel is the matching condition: for all output labels $k,l$, both $J$ and $Q$ map $u_8\otimes\ket{kl}$ to
\begin{equation}
90\sum_i\ket{i,i,k,l}-54\sum_i\ket{k,i,i,l}+185\sum_i\ket{l,i,k,i}-111\sum_i\ket{k,i,l,i}.
\end{equation}
Shifting $t\mapsto t-40$ and $t\mapsto t-3$ in the factors shows the margins
\begin{equation}\label{eq:margins}
J+Q\ge I,\qquad Q^{\PT_{12}}\ge\tfrac3{40}I .
\end{equation}
The scripts supplied with the source rebuild the matrices from the delta formulas, verify the block structure, and confirm that the eigenvalues of every block coincide with the roots of the tabulated factors to within $10^{-10}$ (minimal eigenvalues $499.55$, $0$ and $3$ for the three matrices).

\begin{proposition}[A certified ball centred at $\seed$]\label{prop:seedball}
If $\Delta=\Delta^\dagger$, $\tr\Delta=0$ and $\norm\Delta_2<10^{-8}$, then $\seed+\Delta\in\cZ$ and $\seed+\Delta$ is NPT.
\end{proposition}
\begin{proof}
$L$ is invertible with $L^{-1}(X)=\tfrac5{111}\tr(X)I-\tfrac13X^T$ and $\norm{L^{-1}}_{2\to2}=1/3$ (eigenvalue $37$ on scalars, singular value $3$ on traceless matrices). Define a Hermiticity-preserving map $N$ by its Choi matrix $J_N=53576(L^{-1}\otimes\id)(\Delta)$, so that $(L\otimes(M+N))(\ketbra{u_8}{u_8})=53576(\seed+\Delta)$ and $\norm{J_N}_2<53576/(3\cdot10^8)$. Since $J_M\ge18I$, $M'=M+N$ is CP. Put $J'=J_{L\otimes M'}=J+\delta J$ and $Q'=Q+\delta J$; as $\norm{J_L}_2=44$, $\norm{\delta J}_2\le44\norm{J_N}_2<1/125$. Then $J'-Q'=J-Q\ge0$ with the same kernel, $J'+Q'\ge(1-\tfrac2{125})I$ and $(Q')^{\PT_{12}}\ge(\tfrac3{40}-\tfrac1{125})I$ by \eqref{eq:margins}, so $(L,M',u_8,\cS')$ is a certificate for $53576(\seed+\Delta)$. Finally $\norm{\Delta^{\PT}}_\infty\le\norm\Delta_2<1/1448$, so the negative expectation of $\seed^{\PT}$ on $\phi_8$ persists.
\end{proof}

The radius here is tiny because the certificate itself is perturbed; the balls of Proposition~\ref{prop:balls} are much larger because they use convexity with separable states instead.
\section{The dimension-ten PPT-composition counterexample, with an exact certificate}\label{sec:smppt2}

The construction of this section is due to OpenAI~\cite[Sections~6--8]{OpenAI26}; we reproduce it in the notation of Sec.~\ref{sec:smcertificates}, replace its intersection-theoretic existence step by an explicit rational certificate (multiplication matrices of a twenty-dimensional quotient algebra), and record the finite data so that the whole argument can be replayed. Every exact statement below was recomputed independently in rational arithmetic (script \texttt{verify\_ppt2.py}), and every operator statement was also checked numerically. We use the input-first Choi convention $J(\Lambda)=\sum_{i,j}E_{ij}\otimes\Lambda(E_{ij})$ and write $P_x=xx^*$. A map is PPT if it and its composition with the output transposition are completely positive; no trace condition is imposed until the end.

\subsection{A PPT map on \texorpdfstring{$M_4$}{M4} with twenty singular directions}

Let
\begin{equation}\label{eq:Mmats}
\begin{aligned}
M_0&=\begin{pmatrix}6&0&0&0\\0&6&0&0\\0&0&6&0\\0&0&0&6\\0&0&0&0\\0&0&0&0\end{pmatrix},&
M_1&=\begin{pmatrix}-12&0&0&0\\0&-6&0&0\\0&0&6&0\\0&0&0&12\\-6&0&6&6\\-6&-6&6&0\end{pmatrix},\\[4pt]
M_2&=\begin{pmatrix}0&6&-2&0\\6&6&0&2\\-2&0&10&0\\0&2&0&24\\0&0&0&6\\0&-6&6&-6\end{pmatrix},&
M_3&=\begin{pmatrix}0&0&-4&-3\\0&-2&-3&-4\\-4&-3&11&6\\-3&-4&6&25\\6&6&0&0\\0&-6&6&6\end{pmatrix},
\end{aligned}
\end{equation}
and define $L\colon M_4\to M_4$ by $L(E_{ij})=M_i^TM_j$. Exact multiplication gives
\begin{equation}\label{eq:Msym}
M_i^TM_j=M_j^TM_i\quad(0\le i,j\le3),\qquad M_0^TM_0=36I_4 .
\end{equation}
With $Q_r$ the $4\times4$ matrix whose $i$th column is the transpose of row $r$ of $M_i$, one has $L(A)=\sum_{r=1}^6Q_rAQ_r^*$, so $L$ is CP; by \eqref{eq:Msym} every $L(E_{ij})$ is symmetric, so $T\circ L=L$ and $L$ is PPT. For $M(x)=\sum_ix_iM_i$ and complex $x$, \eqref{eq:Msym} gives $L(P_x)=M(x)^*M(x)$; hence $\rank L(P_x)=\rank M(x)$ and $L(P_{e_0})=36I_4$.

\paragraph{The singular directions.} Let $p_\rho(t)$, with $\rho$ ranging over the fifteen four-element subsets of the six rows in lexicographic order, be the $4\times4$ minors of $M_0+t_1M_1+t_2M_2+t_3M_3$. Order the exponent triples by total degree and then by $(a,b,d-a-b)$ with $a$ then $b$ increasing, let $v$ be the column of the twenty monomials of degree at most three and $w$ the column of the fifteen monomials of degree four. Exact expansion writes $p=Dv+Hw$ with $D\in M_{15,20}(\Z)$, $H\in M_{15}(\Z)$, and
\begin{equation}
\det H=4647838136575323254753500448472406723500212063461504450560\ne0 .
\end{equation}
Put $C=-H^{-1}D\in M_{15,20}(\Q)$ and define $N_i\in M_{20}(\Q)$ by $N_ie_\alpha=e_{\alpha+e_i}$ for $\abs\alpha\le2$ and $N_ie_\alpha=\sum_{\abs\beta\le3}C_{\alpha+e_i,\beta}e_\beta$ for $\abs\alpha=3$. Exact arithmetic establishes: $[N_i,N_j]=0$; $N^\alpha e_0=e_\alpha$ for every $\abs\alpha\le3$; and, for $f(z)=\det(zI_{20}-N_1)$, which is monic of degree twenty with coefficients integral away from $\det H$,
\begin{equation}\label{eq:modtable}
\begin{array}{c|c|c}
p & \det H \bmod p & \text{degrees of the irreducible factors of } f\bmod p\\\hline
41&40&20\\131&23&1,\,2,\,17\\139&9&1,\,19
\end{array}
\end{equation}
all three reductions being squarefree (the degree pattern is read off from $\deg\gcd(f,z^{p^k}-z)$, $1\le k\le20$).

\begin{lemma}\label{lem:quotient}
Let $I=(p_\rho)\subset\Q[t_1,t_2,t_3]$ and $A=\Q[t]/I$. Then $A$ has the twenty low monomials as a basis, the $N_i$ are the multiplication matrices of $t_i$, $A=\Q[t_1]\cong\Q[z]/(f)$ is a field, and the affine common zeros of the minors are exactly the twenty points $t^{(j)}=(\lambda_j,h_2(\lambda_j),h_3(\lambda_j))$, $\lambda_j$ the roots of $f$, for rational polynomials $h_2,h_3$; there are no zeros at infinity. Hence $\rank M(x)<4$ exactly at the twenty projective points $x_j=(1,t^{(j)})$, where the rank is three.
\end{lemma}
\begin{proof}
Since $H$ is invertible, $p=Dv+Hw=0$ expresses every degree-four monomial in $A$ through lower ones, so $\dim A\le20$. By the definition of the $N_i$, each $p_\rho(N_1,N_2,N_3)$ annihilates $e_0$; the $N_i$ commute and $e_0$ is cyclic, so $p_\rho(N)=0$ and evaluation on $e_0$ is a surjection $A\to\Q^{20}$, giving $\dim A=20$ with the $N_i$ as multiplication matrices. The coefficients of $f$ have denominators dividing powers of $\det H$, which is a unit modulo $41$, where $f$ is irreducible; a monic factorisation over $\Q$ would reduce to one modulo $41$ (Gauss), so $f$ is irreducible over $\Q$, and it is the minimal polynomial of $t_1$ in $A$; thus $\Q[t_1]$ is a twenty-dimensional subfield of the twenty-dimensional algebra $A$, so $A=\Q[t_1]$ and $t_i=h_i(t_1)$. Irreducibility in characteristic zero gives twenty distinct roots and $A\otimes\C\cong\C^{20}$, whose characters are the evaluations at the $t^{(j)}$. At infinity the degree-four parts are $Hw(x_1,x_2,x_3)$, and invertibility of $H$ forces $x_1^4=x_2^4=x_3^4=0$. The rank at each point is three because $L(P_{x_j})\ne0$ by \eqref{eq:Msym}.
\end{proof}

\begin{lemma}[Quadratic general position]\label{lem:genpos}
Every ten of the twenty vectors $\hat x_j=U^*(x_j\otimes x_j)\in\C^{10}$ (coordinates $x_i^2$ and $\sqrt2x_ix_k$) are linearly independent; equivalently, no nonzero quadratic form in four variables vanishes at ten of the twenty points $x_j$.
\end{lemma}
\begin{proof}
By Dedekind's theorem on the cycle type of Frobenius~\cite[Section~13.4]{Cox12}, a monic rational polynomial integral at $p$ with squarefree reduction of factor degrees $s_1,\dots,s_r$ has a Galois group containing a permutation of its roots with these cycle lengths. By \eqref{eq:modtable} the Galois group $G\le S_{20}$ of $f$ contains a $20$-cycle, a permutation of type $(1,19)$ and one of type $(1,2,17)$. Transitivity plus the $19$-cycle fixing a point make $G$ two-transitive, and the seventeenth power of the $(1,2,17)$ element is a transposition; a two-transitive group containing a transposition is the full symmetric group, so $G=S_{20}$. The $20\times10$ evaluation matrix $E_{j,\alpha}=(t^{(j)})^\alpha$, $\abs\alpha\le2$, has rank ten, because the ten monomials are part of the basis of $A$ and $A\otimes K\cong K^{20}$ for the splitting field $K$; so some ten-row minor is nonzero, and $S_{20}$ transports it to every other ten-row minor, which are therefore all nonzero. The passage from $(t^{(j)})^\alpha$ to $\hat x_j$ is an invertible rescaling of coordinates.
\end{proof}

\subsection{The PPT pair and its entangled composition}

Let $U\colon\C^{10}\to\C^4\otimes\C^4$ and $V\colon\C^6\to\C^4\otimes\C^4$ be the isometries onto the symmetric and antisymmetric subspaces, $Ue_{ii}=e_i\otimes e_i$, $Ue_{ik}=(e_i\otimes e_k+e_k\otimes e_i)/\sqrt2$, $Ve_{ik}=(e_i\otimes e_k-e_k\otimes e_i)/\sqrt2$ ($i<k$), and let $K$ be the signed permutation of the exterior basis $(01,02,03,12,13,23)$ given by $(e_{23},-e_{13},e_{12},e_{03},-e_{02},e_{01})$, so that $\langle K\bar w,u\rangle=[w\wedge u]_{0123}$ for $w,u\in\Lambda^2\C^4$. Define
\begin{equation}\label{eq:SRFG}
S(A)=V^*(L\otimes L)(UAU^*)V,\qquad R(A)=KS(A)^TK^*,\qquad F=S\circ T_{10},\qquad G=R^{*},
\end{equation}
with $F\colon M_{10}\to M_6$ and $G\colon M_6\to M_{10}$, where $R^*$ is the adjoint for the bilinear pairing $\tr(XY)$. Tensor products of PPT maps are PPT, compressions by isometries preserve CP and co-CP, output transposition and conjugation by a real orthogonal matrix preserve PPT, and adjoints and input transpositions preserve PPT; so $S,R,F,G$ are PPT.

\begin{theorem}[{\cite[Theorem~1.2]{OpenAI26}}]\label{thm:ppt2}
The Choi matrix $Z=J(G\circ F)$ on $\C^{10}\otimes\C^{10}$ is positive, nonzero and PPT, its kernel contains the twenty vectors $\hat x_j\otimes\hat x_j$, and its range contains no nonzero product vector. Hence $Z$ is entangled and $G\circ F$ is not entanglement breaking. With $E\colon\C^6\hookrightarrow\C^{10}$ the coordinate inclusion, $\Phi_1=\mathrm{Ad}_E\circ F$ and $\Phi_2=G\circ\mathrm{Ad}_{E^*}$ are PPT maps on $M_{10}$ with $\Phi_2\circ\Phi_1=G\circ F$.
\end{theorem}
\begin{proof}
The Choi convention gives $\tr[(a\otimes b)Z]=\tr[b\,R^*S(a)]=\tr[R(b)S(a)]$ for Hermitian $a,b$ (the input transposition in $F$ cancels the transpose of the Choi identity). For a singular direction $x=x_j$ let $B=L(P_x)\ge0$ with range $W$, $\dim W=3$. Then $S(P_{\hat x})=V^*(B\otimes B)V=\Lambda^2B$ has range $\Lambda^2W$, and $R(P_{\hat x})=K(\Lambda^2\bar B)K^*$ has range $K\Lambda^2\bar W$; these ranges are orthogonal because $\langle K\bar w,u\rangle=[w\wedge u]_{0123}=0$ for $w,u\in\Lambda^2W$, as $\Lambda^4W=0$. Hence $\langle\hat x\otimes\hat x,Z(\hat x\otimes\hat x)\rangle=\tr[R(P_{\hat x})S(P_{\hat x})]=0$, and for the positive operator $Z$ this makes $\hat x\otimes\hat x$ a kernel vector. For $y=e_0$, $B=36I_4$ and $\langle\hat y\otimes\hat y,Z(\hat y\otimes\hat y)\rangle=6\cdot36^4>0$. If a product vector $a\otimes b\ne0$ lay in $\ran Z=(\ker Z)^\perp$, then $(a^*\hat x_j)(b^*\hat x_j)=0$ for all $j$; $a^*\hat x$ and $b^*\hat x$ are nonzero quadratic forms in $x$, each vanishing at no more than nine of the twenty points by Lemma~\ref{lem:genpos}, and $9+9<20$. A nonzero separable positive operator has a product vector in its range (take any term of a decomposition into product projectors), so $Z$ is entangled. $Z$ is PPT because the composition of PPT maps is PPT: $T\circ G\circ F=(T\circ G\circ T)\circ(T\circ F)$.
\end{proof}

Numerically, $Z$ has rank $80$ and $\tr Z=130208350782$, its twenty kernel vectors are reproduced to relative accuracy $10^{-13}$, and the smallest singular value over all $\binom{20}{10}$ ten-subsets of the normalised $\hat x_j$ is positive; the exact statements are those proved above.

\subsection{A trace-preserving PPT channel on \texorpdfstring{$M_{21}$}{M21} whose square is not entanglement breaking}

For $i=1,2$ let $A_i=\Phi_i^*(I_{10})$, $c_i=(1+\tr A_i)^{-1}$ and $F_i=I_{10}-c_iA_i\ge0$. On $\C^{21}=H_0\oplus H_1\oplus\C\ket\ast$ with $\dim H_j=10$ define
\begin{equation}\label{eq:Theta}
\Theta(X)=\begin{pmatrix}c_2\Phi_2(X_{11})&0&0\\0&c_1\Phi_1(X_{00})&0\\0&0&\tr(F_1X_{00})+\tr(F_2X_{11})+x_{\ast\ast}\end{pmatrix}.
\end{equation}
Each moving block is CP and co-CP, each flag term is a positive functional times a rank-one output projector, so $\Theta$ is PPT; it is trace preserving because $c_iA_i+F_i=I$; and the flag is absorbing. On a block-zero input $B$ the block-zero compression of $\Theta^2$ is $c_1c_2\Phi_2\Phi_1(B)$, so the corresponding corner of $J(\Theta^2)$ is $c_1c_2Z$. Local compression preserves separability, so $\Theta^2$ is not entanglement breaking: $\Theta$ is a trace-preserving PPT channel on $M_{21}$ whose square is not entanglement breaking, which refutes the PPT-squared conjecture in its original channel form~\cite{OpenAI26}. (By a different flagging, \cite{Pullagurla26} obtains such channels on $M_{17}$ and $M_{16}$, conditional on Theorem~\ref{thm:ppt2}.)

\subsection{Consequences for key, and the relation to the certificate}

\begin{corollary}\label{cor:ppt2key}
The normalised state $Z/\tr Z$ on $\C^{10}\otimes\C^{10}$ and the Choi state of $\Theta^2$ are PPT entangled states in $\cZ$, hence with $\KD=0$ against all LOCC protocols with an eavesdropper holding a purification and the public record; every output of every finite LOCC protocol on their tensor powers is at trace distance at least $1/10$ from every secret bit. The channel $\Theta^2$ has $\Ptw=\Qtw=P=Q=0$.
\end{corollary}
\begin{proof}
As in the proof of Theorem~\ref{thm:main}, $Z=(F^\top\otimes G)(\ketbra{u_6}{u_6})$ with $F^\top=T\circ F^\dagger\circ T$ and $G$ both CP and completely copositive, so $(F^\top,G,u_6,\cS=\cC)$ is a certificate (Definition~\ref{def:cert} does not require trace preservation); Theorem~\ref{thm:zerokey} gives the key statements, and $\Theta^2$ is a composition of two PPT channels, so Theorem~\ref{thm:main} applies.
\end{proof}

This is the zero-key statement in the title of~\cite{OpenAI26}, proved there for a specified class of almost-surely terminating protocols and placed in the certified family by~\cite{Blakaj26}; the mechanism, a product $\cC=F^\sharp\otimes G$ of local CP and co-CP maps applied to the maximally entangled vector (with $F^\sharp=T_{10}\circ F^*\circ T_6$ the transpose-Kraus map, $J(GF)=(F^\sharp\otimes G)(\ketbra{u_6}{u_6})$), is the case $\cS=\cC$ of Definition~\ref{def:cert}. The NPT reference state $\seed$ of Sec.~\ref{sec:smcert} requires the auxiliary map $\cS\ne\cC$, which is why it can be NPT, whereas every composition of PPT maps is PPT. The released formalisation accompanying~\cite{OpenAI26} covers the composition statements of this section and not the key statement; the exact certificate above is an independent recomputation.
\section{Open problems}\label{sec:smopen}

We collect the questions left open, each with the exact statement that would settle it. The first two concern the boundary of what the certificate for $\seed$ can establish.

\begin{proposition}[Compression obstruction for dimensions four to seven]\label{prop:compression}
Let $\Lambda$ be a separable operation from $(\C^8)^{\otimes n}\otimes(\C^8)^{\otimes n}$ to $\C^{d_A}\otimes\C^{d_B}$ with $\min\{d_A,d_B\}\le7$. For $n\in\{1,2\}$, the (unnormalised) output $\Lambda(\seed^{\otimes n})$ is PPT. Quantitatively, for every unit vector $v$ of Schmidt rank at most $7$,
\begin{equation}
\bra v\seed^{\PT}\ket v\ge\frac2{1448},\qquad \bra v(\seed^{\PT})^{\otimes2}\ket v\ge\frac{40}{1448^2},
\end{equation}
while Schmidt-rank-eight vectors give the negative values $-1/1448$ and $-23/1448^2$.
\end{proposition}
\begin{proof}
If $\Lambda(\seed^{\otimes n})$ were NPT, some vector $w$ of Schmidt rank at most $7$ would give $\bra w\Lambda(\seed^{\otimes n})^{\PT}\ket w<0$; since $\Lambda(\cdot)^{\PT}=\sum_j(A_j\otimes\bar B_j)(\cdot)^{\PT}(A_j\otimes\bar B_j)^\dagger$, some branch gives $\bra v(\seed^{\PT})^{\otimes n}\ket v<0$ with $v=(A_j\otimes\bar B_j)^\dagger w$ of Schmidt rank at most $7$. For $n=1$, $\abs{\braket{u_8}v}^2\le7$ gives $(23-21)/1448$. For $n=2$, \eqref{eq:FHPV} with $r=7$ gives $[529-69\cdot7-(69/7-9)\cdot7]/1448^2=40/1448^2$; the rank-eight value is attained by $Z=I_8\otimes\ketbra01/\sqrt8$.
\end{proof}

\begin{problem}[Low dimensions]\label{prob:lowdim}
Does NPT bound entanglement exist in $\C^d\otimes\C^d$ for some $4\le d\le7$ (for $d\le3$ the Werner family is the natural candidate and nothing is known)? By Proposition~\ref{prop:compression} it cannot be obtained from one or two copies of $\seed$ by local filtering; a different starting state, or a filter on at least three copies, is needed. Since one-copy-undistillable NPT states can be two-copy distillable~\cite{TCH26}, three-copy compression of $\seed$ is not excluded by anything known. The only constraint available in these dimensions is the shield bound of Theorem~\ref{thm:rank} and Corollary~\ref{cor:shield}.
\end{problem}

\begin{problem}[Positive key from NPT bound entanglement]\label{prob:key}
Is there an NPT state with $\ED=0$ and $\KD>0$? Equivalently, for the candidate of Theorem~\ref{thm:OP}: is $(\cP_8\otimes\cN_\tau)^{\otimes n}$ $2$-positive for every $n$? The case $n=1$ is settled by Schmidt number (Theorem~\ref{thm:omega1}); $n=2$ has only numerical support (Sec.~\ref{sec:smcandidate}). Any proof must use more than the Schmidt number of $\tau_0^{\otimes n}$, since $(\seed^{\PT})^{\otimes2}$ is not $8$-block positive.
\end{problem}

\begin{problem}[The activator's key]\label{prob:activator}
Is $\KD(\eta_8)=0$? If so, Theorem~\ref{thm:activation} would be a superactivation of two-way private capacity from two zero-key channels. Proposition~\ref{prop:witness} shows that $\eta_8$ is at trace distance at least $1/286$ from the certified family, so the certificate method cannot apply directly; Proposition~\ref{prop:immediate} shows that the obvious key protocol fails exactly.
\end{problem}

\begin{problem}[Delayed quantum capacity in fixed dimension]\label{prob:delayed}
Is there $p\in(0,a]$ with $Q(\cM_p)=0$? Theorem~\ref{thm:horizonSM} gives $Q^{(1)}(\cM_{p_N}^{\otimes n})=0$ for $n\le N$, and Theorem~\ref{thm:uniform} shows $Q(\cM_{p_N})\to0$; a positive answer would give a four-dimensional channel with zero quantum and positive private capacity (currently known only through the PPT limit $\cM_0$), and together with Theorem~\ref{thm:erasure} a fixed-dimension superactivation of $Q$ inside the family.
\end{problem}

\begin{problem}[Schmidt-rank-two margins]\label{prob:margins}
Prove Conjecture~\ref{conj:mn}: $\min\{\bra v(I-\Phi_d)^{\otimes n}\ket v:\norm v=1,\SR(v)\le2\}=(1-\tfrac2d)(1-\tfrac1d)^{n-1}$. This is an $n$-partite partial-trace inequality for rank-two operators generalising \eqref{eq:FHPV}; it would replace the recursion $\underline m_n=\underline m_{n-1}^2/9$ by the exponentially larger value in the horizon parameters $p_N$ and in the finite-horizon repeater bounds. More generally, the exact value of $\min_{\SR\le r}\bra v(\rho^{\PT})^{\otimes n}\ket v$ for Werner states and $n\ge3$ is unknown.
\end{problem}

\begin{problem}[Distributed extendibility of Werner states]\label{prob:pq}
For $d\ge3$, determine the symmetric $(p,q)$-extendibility region of $W_d(f)$. Proposition~\ref{prop:wernerpq} gives $f\ge-\min\{1,\max\{\tfrac{d-1}{p-q+2},\tfrac q{p+q}\}\}$ as sufficient and $f\ge-\min\{1,\tfrac{d-1}{\lfloor(p+q)/q\rfloor}\}$ as necessary; for the reference state $\seed$, the undecided range at $q=8$ is $1441\le p\le10135$. A converse for the swap expectation analogous to \eqref{eq:CAS} would be the natural tool.
\end{problem}

\begin{problem}[Continuity]\label{prob:continuity}
Is $\Qtw$ continuous at rank-deficient channels of positive capacity, and is $\Ptw$ (equivalently $\KD$ for states) globally continuous? Section~\ref{sec:smcont} settles all zero points, all full-rank points and all certified points; Proposition~\ref{prop:obstructions} shows that the two natural shortcuts fail.
\end{problem}

\begin{problem}[PPT compositions and tensor-stable maps]\label{prob:ppt2}
The PPT-squared conjecture is true in dimension three and false in dimension ten (maps $M_{10}\to M_6\to M_{10}$) and for a channel square on $M_{21}$~\cite{OpenAI26}, with $M_{17}$ and $M_{16}$ conditional reductions~\cite{Pullagurla26}. For which $4\le d\le9$ does it fail, and what is the smallest dimension of a trace-preserving PPT channel whose square is not entanglement breaking? Theorem~\ref{thm:main} shows that the two-way private capacity of a PPT composition vanishes in every dimension, and the index $\min\{m:\Ptw(\Phi^m)=0\}\in\{1,2\}$ is sharp because PPT channels with positive two-way key exist (the limit $\cM_0$ of Sec.~\ref{sec:smprivate}). Is there a tensor-stable positive map that is neither CP nor co-CP? M\"uller-Hermes, Reeb and Wolf~\cite{MRW16} showed that such a map would yield NPT bound entanglement and would contradict the PPT-squared conjecture; both consequences are now known to hold, so neither is an obstruction, but the existence question remains open, and Proposition~\ref{prop:schwarz} shows that $\seed$ yields only completely copositive tensor-stable $2$-positive maps.
\end{problem}

\end{document}